\documentclass[%
 reprint,
 amsmath,amssymb,
prb,
]{revtex4-2}

\usepackage{graphicx}
\usepackage[colorlinks=true,
  		pdfborder={0 0 0},
  		linkcolor=green
			]{hyperref}
\usepackage{color}
\usepackage{wasysym}
\usepackage{dcolumn}%
\usepackage{bm}%
\usepackage[utf8]{inputenc}

\usepackage{blindtext} %

\begin{document}
\preprint{APS/123-QED}

\title{Manipulating magnetic phases in FeRh:
 Field-induced rotation of moments vs. ultrafast laser-quenching from first principles}

\author{M. J. Bruckhoff}%
\author{R. Pentcheva}%
\author{M. E. Gruner}%
\email[]{Markus.Gruner@uni-due.de}

\affiliation{Faculty of Physics and Center for Nanointegration (CENIDE) Duisburg-Essen, 
University of Duisburg-Essen, Lotharstr. 1, 47057 Duisburg, Germany}
\date{\today}%

\begin{abstract}
  The binary alloy FeRh exhibits an isostructural first-order phase transition from antiferromagnetic (AFM) to ferromagnetic (FM) order.
  We use static and time-dependent density functional theory to study how the magnetic subsystem responds to external stimuli, such as a static magnetic field or a laser pulse that changes the magnitude and direction of magnetization.
We find that, for the static case, a coherent rotation from the AFM to the FM phase can start if the spins in the AFM phase are perpendicular to the magnetic field.
In turn, a magnetic field (anti-)parallel to the moments in the AFM phase involves quenching the unfavorably oriented Fe moments, which is subject to a substantial energy barrier.
In contrast, infrared or optical excitations address the electronic subsystem directly and can cause substantial ultrafast demagnetization at the Fe sites in both magnetic phases. The effect depends on frequency and intensity, thus a pulse may initiate the transition in domains whose orientation is unfavorable with respect to the external magnetic field.
\end{abstract}
\maketitle

\section{\label{1-intro}Introduction\protect %
}
The B2-ordered binary alloy exhibits an unusual isostructural \cite{Bergevin1961} and metamagnetic first-order phase transition (FOPT) from antiferromagnetic (AFM) to ferromagnetic (FM) order at about $350$ K. This transition, discovered more than eight decades ago \cite{Fallot38,Fallot39} is accompanied by a volume change of about $1\%$ \cite{KouvelHartelius1962,Kouvel1966}.
At low temperatures a collinear G-type AFM spin structure is reported with Fe moments of $3.3 \mu_B$ and vanishing Rh moments \cite{Shirane1964,Kunitomi1971}. In contrast, the FM phase exhibits magnetic moments of $3.2\mu_B$ and $0.9\mu_B$ for Fe and Rh, respectively \cite{Shirane1963}.
The FOPT can be driven thermally \cite{Maat2005,Baldasseroni2012,Uhlíř2016,Keavney2018,Blumenschein2022}, by magnetic fields \cite{Lewis2016} or by ultrafast laser excitations \cite{Thiele04,JuPRL2004,Bergman2006,Radu2010,Kirilyuk2010,Mariager2012,Quirin2012,Uenal2017,Pressacco2018,Pressacco2021,Li2022,Grimes2022,Kang2023}. 
The possibility to trigger the metamagnetic phase transition by external stimuli makes FeRh particularly interesting for several applications, including AFM spintronics \cite{Kimel2004,Kanda2011,Bordel2012,Marti2014,Cherifi2014,Jungwirth2016,Nemec2018,Wang2020,Han2023,Meer2023}, heat-assisted magnetic recording (HAMR) \cite{Thiele2003,Kryder2008,Lewis2016}, and magnetic refrigeration \cite{Annaorazov1996,Sharma2011,Gutfleisch2016,Waske2018,Scheibel2018} due to its large inverse magneto-caloric effect \cite{Nikitin1990,Cooke2012,Yang2016,Tran2022,Sokolovskiy2022,Komlev2023}.

For technological applications, it is important to discern the mechanisms by which quasi-static magnetic fields and optical excitation drive the FOPT to FM order. These mechanisms act on different timescales. While the electronic structure of the FM phase can be altered at femtosecond timescales \cite{Thiele04,JuPRL2004,Pressacco2021,Grimes2022,Li2022,Kang2023}, lattice expansion and nucleation of FM domains is reported at some hundred picoseconds \cite{Bergman2006,Radu2010,Mariager2012,Quirin2012,Uenal2017,Pressacco2018} .

Magnetization dynamics initiated by an ultrafast laser pulse is known to cause ultrafast demagnetization in FM materials \cite{BeaurepaireBigot1996,Bigot2009,Bovensiepen2009,Boeglin2010,Koopmans2010} with changes in spin polarization occurring within a few femtoseconds after laser excitation \cite{Eich2017,Tengdin2018,Gort2018,Andres2020}. %
Simulations based on real-time time-dependent DFT (RT-TDDFT) \cite{OISTR2018,Elliott2016} proposed the optically induced spin transfer (OISTR) as a dominant mechanism in multicomponent magnetic materials during the initial ultrafast demagnetization process. Experiments have since confirmed OISTR in several FM materials \cite{OISTR-Siegrist2019,OISTR-Hofherr2020,OISTR-Möller2023}, Heusler compounds \cite{OISTR-Steil2020,OISTR-Tengdin2020,OISTR-Ryan2023} and also in the case of FeRh \cite{Pressacco2021}.
At longer timescales, thermal fluctuations of the magnetic moments also change the electronic structure and eventually the energetic order between the phases \cite{Polesya2016}.

In this work, we study distinct spin-reorientation mechanisms for the FOPT in AFM and FM FeRh, driven by external magnetic fields and by ultrafast laser excitation.
By non-collinear density functional theory we construct the energy surface $E(M,V)$ by constraining the total spin moment either parallel or perpendicular to the direction of AFM order to compare both spin reorientation pathways for the transition from AFM to FM order.
The small energy barrier along this path %
(14 meV/f.u.\ above the metastable FM minimum)
suggests a coherent in-plane rotation of Fe moments as a likely scenario for the FOPT in a static magnetic field.
The impact of a laser pulse with varying photon energy and intensity on FeRh in both magnetic phases is modeled by  RT-TDDFT.
Here, we find that the magnitude of demagnetization strongly depends on the frequency and fluence of the incident laser pulse. The demagnetization of Fe moments strongly depends on the magnetic phase of FeRh: strong demagnetization is observed at different laser frequencies, with the most pronounced effect observed in the AFM phase.

\section{\label{sec.2}Computational Details}
The calculations were carried out with the ELK code \cite{elk}, which treats ground-state properties in the all-electron, full-potential linearized augmented-plane-wave (FLAPW) scheme and real-time dynamics in RT-TDDFT.
 Non-collinear magnetic arrangements were treated with Kübler's approach \cite{KueblerNonColl1988}. We required a root-mean-square change of $10^{-7}$ a.\,u.\ in the Kohn-Sham potential for all calculations. We used the generalized-gradient approximation (GGA) exchange-correlation (XC) functional of Perdew, Burke, and Enzerhof (PBE \cite{PBE96}) for all calculations.

\subsection{\label{sec.2.A}Constrained DFT: Fixed Spin Moment}
We calculate the total energy surfaces $E(V,M)$ in \ref{sec.3.A} with an additional constraint: a fixed total spin moment vector $\bm{M}_{\rm FSM}$ \cite{KueblerNonColl1988}, which is realized by an artificial, external magnetic field $\bm{B}_{\rm FSM}$ applied to the entire simulation cell. This is updated in each self-consistency cycle for the $i$-th loop as 
\begin{eqnarray}
	\bm{B}_{\rm FSM}^{i+1} &=& \bm{B}_{\rm FSM}^{i} + \delta \left( \bm{M} - \bm{M}_{\rm FSM} \right)\,.
\end{eqnarray}
With $\delta > 0$, the field converges to the target $\bm{M}_{\rm FSM}$ and gives a self-consistent, non-collinear moment arrangement that minimizes the total energy under this constraint.
We vary the value of the FSM magnetization from $M_{\rm FSM} = 0.0 \mu_B/\rm f.u.$ in AFM phase, up to a value of $M_{\rm FSM} = 5.0 \mu_B/\rm f.u.$ in small steps of $0.125 \mu_B/\rm f.u.$, while the direction %
$\bm{M}_{\rm FSM}/M_{\rm FSM}$ is chosen according to the two spin reorientation mechanisms under consideration. 
Additionally, we vary the volume of the unit cell by changing the lattice constant in a range of $\pm 1.2\%$ around the ground state lattice constant of $a_{\mathrm{AFM}} = 4.243 \mathrm{\AA}$ in steps of $0.1\%$.
We keep the muffin-tin (MT) radii fixed at $1.217$ \AA{} (Fe) and $1.312$ \AA{} (Rh),
so the MT spheres do not overlap at the smallest cell volume.
We used a cut-off parameter of $RK_{\mathrm{max}} = 8$ for the plane waves and a maximum angular momentum $l_{\mathrm{max}} = 9$.
The Brillouin zone (BZ) is sampled with a $\bm{k}$-mesh of $8 \times 8 \times 8$ (260 $\bm{k}$-points in the irreducible BZ) and first-order Methfessel-Paxton smearing of $0.054\,\rm eV$.

\subsection{\label{sec.2.B}Real-time time-dependent DFT}
Real-time TDDFT 
as implemented in the ELK code \cite{Krieger-ELK2015,elk} describes the time-dependent Kohn-Sham (KS) orbitals as Pauli spinors in the time-dependent Kohn-Sham (TDKS) equations (in atomic units), with full non-collinear and spin resolution:

\begin{eqnarray}
& i \frac{\partial} {\partial t} \Psi_j(\bm{r} ,t) & = \big[ \frac{1}{2}\left(-i\nabla + \frac{1}{c}\bm{A}_{\rm ext}(t)\right)^2 + \nu_{\rm s}(\bm{r} ,t) + \notag \\ &\frac{1}{2c}\bm{\sigma} \cdot \bm{B}_{\rm s}(\bm{r} ,t) &
  + \frac{1}{4c^2}\bm{\sigma} (\nabla \nu_{\rm s}(\bm{r} ,t)\times -i\nabla)\big]\Psi_j(\bm{r} ,t)\, . \label{TDKS}
\end{eqnarray}
The electric field is $\bm{E}(t) = - \frac{1}{c}\frac{\partial}{\partial t} \bm{A}_{\rm ext}(t)$ and enters the Hamiltonian in the velocity gauge. 
Because the wavelength is much larger than the unit cell, we neglect the spatial dependence of the vector potential. 
 The effective potential $\nu_{\rm s}(\bm{r} ,t) = \nu_{\rm ext}(\bm{r} ,t) + \nu_{\rm H}(\bm{r} ,t) + \nu_{xc}(\bm{r} ,t)$ consists of an external potential, the Hartree part and an (adiabatic) electronic exchange and correlation potential. 
The effective magnetic field $\bm{B}_{\rm s}(\bm{r} ,t) = \bm{B}_{\rm ext}(\bm{r} ,t) + \bm{B}_{\rm xc}(\bm{r} ,t)$ contains the laser field, any additional external field, and the exchange-correlation field. The last term of Eq.~\eqref{TDKS} is the spin-orbit coupling (SOC) term, with $\bm{\sigma}$ representing the spin operator.

Time step sizes of $\Delta t = 1.24 - 2.48 \rm as$ are used for the time-propagation algorithm. For the ground state and time propagation we used a $\bm{k}$-mesh of $9\times 9\times 9$, a plane-wave cut-off of $RK_{\rm max} = 8$, and Fermi-Dirac smearing of width $0.027\rm eV$. The MT radii were $1.234$ \AA{} (Fe) and $1.337$ \AA{} (Rh).

By solving the TDKS equations, we can describe the time-dependent occupation of electronic states of a system by the time-dependent density of states (TDDOS), using the following equation \cite{elk}:
\begin{eqnarray}
 D_{\sigma} (E,t) = \sum \limits_{i=1}^{\infty} \int_{\rm BZ} d^3k \, \delta (E - \epsilon_{i\bm{k}\sigma}) g_{i\bm{k}\sigma} (t)\, , \label{TDDOS}
\end{eqnarray}
where $g_{i\bm{k}\sigma} (t)$ are the time-dependent and spin-resolved occupation numbers, defined as
\begin{eqnarray}
\label{TDOccupation}
g_{i\bm{k}\sigma} (t) &=& \sum \limits_{j} n_{j\bm{k}\sigma} \left| \int d^3r \, \Phi_{j\bm{k}\sigma}^{*} (\bm{r}) \Psi_{j\bm{k}\sigma} (\bm{r},t) \right|^2 \,
\end{eqnarray}
Here $\Phi_{j\bm{k}\sigma}$ is the ground-state KS orbital, so $\Psi_{j\bm{k}\sigma}^{*} (\bm{r},t=0) = \Phi_{j\bm{k}\sigma}^{*} (\bm{r})$.
Integrating $D_{\sigma}(E,t)$ over energy at each time step gives the spin- and site-resolved occupation numbers:
\begin{eqnarray}
	n_{\sigma}(t) &=& \int_{E_{\rm min}}^{E_{\rm max}} dE~ D_{\sigma} (E,t) \, .
\label{NOccupation}
\end{eqnarray}

\section{\label{sec.3}Results and Discussion}
We compare two typical pathways for switching between FM and AFM order. The first is a quasi-static reorientation of site moments in a slowly varying field. We simulate it by fixing the size and direction of the total magnetization along different paths. In contrast, optical stimuli involve ultrafast excitations, which are modeled in terms of a time-dependent, but spatially invariant electric field.
As shown below, the two pathways give different excitation patterns, so they may be combined to design a better transformation path.

\subsection{\label{sec.3.A}Quasistatic reorientation of magnetic moments}
We start from the typical limiting cases of
the field-driven transition. In FM FeRh, all spins couple to the field. If they start parallel to it, they should align promptly in a bulk crystal, because the magnetocrystalline anisotropy is generally small in cubic lattices. The situation differs for a collinear AFM. The field cannot couple to a net unit-cell moment, because the spins cancel -- unless spin fluctuations are present.
For spins perpendicular to the field, small transverse fluctuations render an average moment along the field. If the spins are parallel to the field, transverse fluctuations give only a small field-direction component, so rather longitudinal fluctuations would be needed to initiate the transition.
In the following we will thus characterize the transition pathways for the two limiting cases by calculating the FSM energy surfaces as functions of unit cell volume and total magnetization $E(V,M_{\rm FSM})$.
We start with Fe moments along $z$ in the AFM state and increase the total fixed spin moment either along $y$ (perpendicular to the AFM moments) or along $z$ (parallel/antiparallel to them). The $y$ case gives coherent in-plane rotation of the Fe moments; the $z$ case gives quenching of the collinear Fe moments.

\begin{figure}[!htp]
	\includegraphics[width=0.48\textwidth]{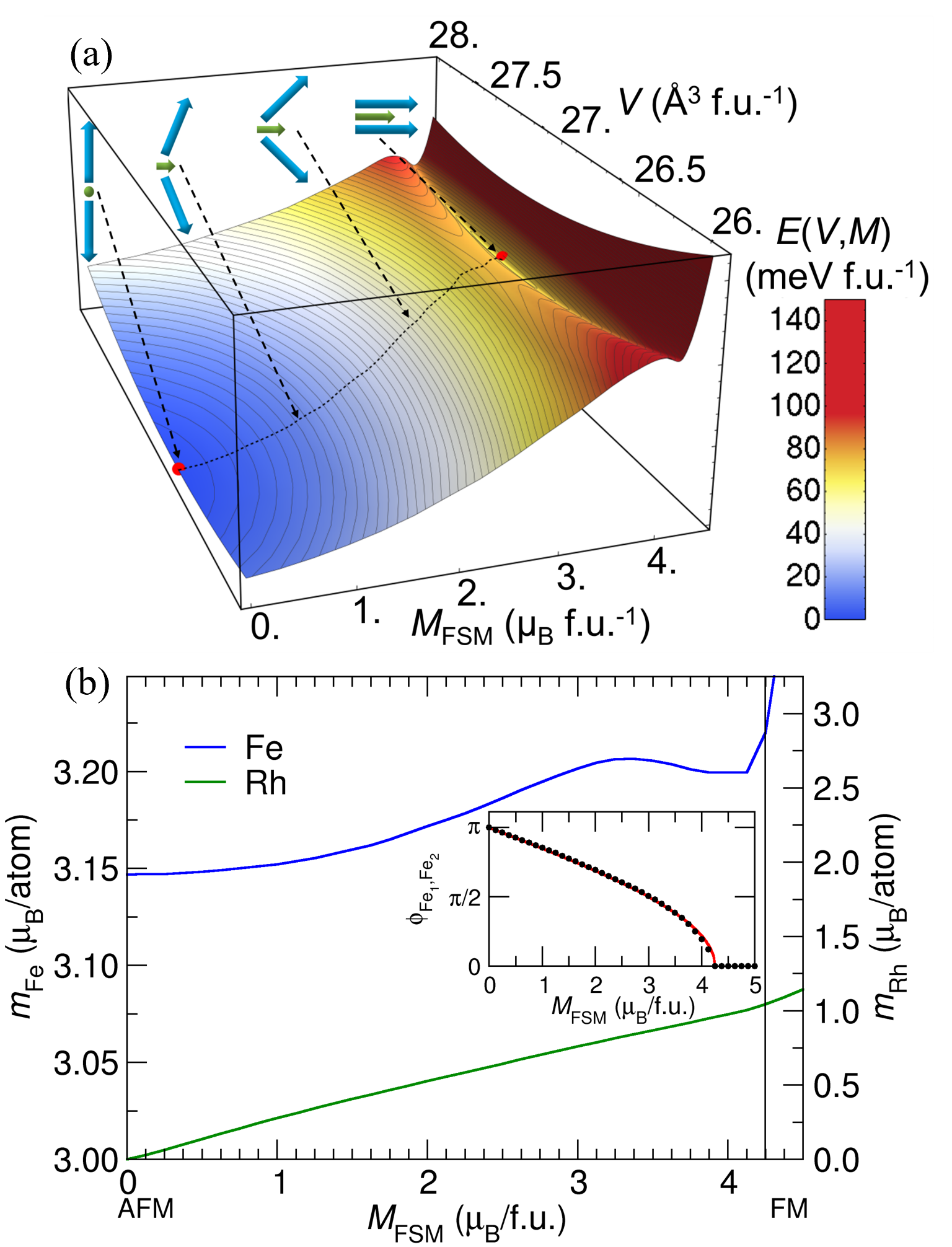}%
\caption{(a) Energy surface $E(V,M)$ versus volume $V$ and constrained magnetization $M_{\rm FSM}$, connecting AFM and FM by non-collinear coherent rotation. Fe moments (blue arrows) rotate in the $z$-$y$ plane; the induced Rh moment (green arrows, enlarged by factor 2 for better visibility) appears in $y$ direction. Contours and color gradient show constant energy; the dashed line is the path of steepest descent from AFM to FM. The barrier along this path is $76\,\rm meV/f.u.$ above the AFM minimum ($14\,\rm meV/f.u.$ above the FM minimum). (b) Fe (blue) and Rh (green) moments along the equilibrium path $V(M_{\rm FSM})$. The Fe moments increase slightly toward the FM phase, while the induced Rh moment grows linearly up to $1.07\,\mu_B$ per Rh atom. The inset of (b) shows the tilt angle $\phi_{\rm Fe_1,Fe_2}$ between both Fe moments. The red line is the functional form given in Eq.\ (\protect\ref{eq:arccos}), cf.\ \protect\cite{SandratskiiMavropoulos2011}.}
\label{fig:energysurfaceAFy}
\end{figure}

\subsubsection{\label{sec.3.A.1}Coherent rotation of Fe moments}
We fit $E(V,M)$ to the Murnaghan equation of state \cite{Murnaghan1944} for each $M_{\rm FSM}$ and minimize to obtain the equilibrium volume $V$. 
The AFM minimum ($V=26.74\,{\rm\AA}^3/{\rm f.u.}$) lies $62\,{\rm meV}/{\rm f.u.}$ below the FM minimum, with an equilibrium volume of $27.19\,{\rm\AA}^3/{\rm f.u.}$. The magnetic spin moments of Fe with $m_{\text{Fe}}^{\text{AFM}} = \pm 3.11\,\mu_{\rm B}$ in AFM phase, $m_{\text{Fe}}^{\text{FM}} = 3.18 \,\mu_{\rm B}$ in FM phase and also the induced Rh moment of $m_{\text{Rh}}^{\text{FM}} = 1.07 \,\mu_{\rm B}$ agree reasonably well with experimental values \cite{Shirane1963,Shirane1964,Kunitomi1971} using the PBE-functional.
Increasing $\bm{M}_{\rm FSM}$ along $y$ gives a smooth and nearly monotonic increase in $E(V,M)$, shown in Fig.~\ref{fig:energysurfaceAFy}(a), where the equilibrium path of steepest descent in $E(V,M)$ is indicated by the black dotted line.

Our results agree qualitatively with Sandratskii and Mavropoulos \cite{SandratskiiMavropoulos2011}, who treated exchange and correlation within the local density approximation. The authors report, however, that the shape of $E(M)$ changes substantially at larger $V$, which we do not see within the investigated volume range.
On the equilibrium pathway we encounter a small energy barrier of only $14\,\rm meV/f.u.$ above the metastable FM minimum (and $76\,\rm meV/f.u.$ above the AFM ground state), which increases moderately when we move away from the equilibrium volume. Beyond the FM state, $E(V,M)$ increases sharply with $M$.
The constraint causes a gradual rotation of the initially antiparallel Fe moments in the $z$-$y$ plane. Their magnitude stays nearly constant, varying only by $0.07\,\mu_{\rm B}$, cf. Fig.~\ref{fig:energysurfaceAFy}(b). 
At the same time a net Rh moment evolves, which is essentially proportional to the total magnetization and the projection of the Fe moments on the $y$-axis. The angle between both Fe sites follows the relation (inset of Fig.~\ref{fig:energysurfaceAFy}(b)):
\begin{equation}
  \phi_{\varangle Fe_1 Fe_2} = 2 \arccos \left( \frac{M_{\rm FSM}}{M_{\rm FM}} \right)\,.\label{eq:arccos}
\end{equation}
This functional form suggests  an induced Rh moment, which is induced by the average exchange field of the surrounding Fe, in the spirit of the Stoner model. However, the Rh site has a spatially nonuniform spin density in the AFM state, arising from the strong hybridization between states of Rh and differently oriented Fe, averaging to zero due to crystal symmetry, which casts doubt on this mechanism \cite{SandratskiiMavropoulos2011}. We discuss the evolution of Rh moments further in Sec.~\ref{sec:DOS}.

\begin{figure}[!htp]
	\includegraphics[width=0.48\textwidth]{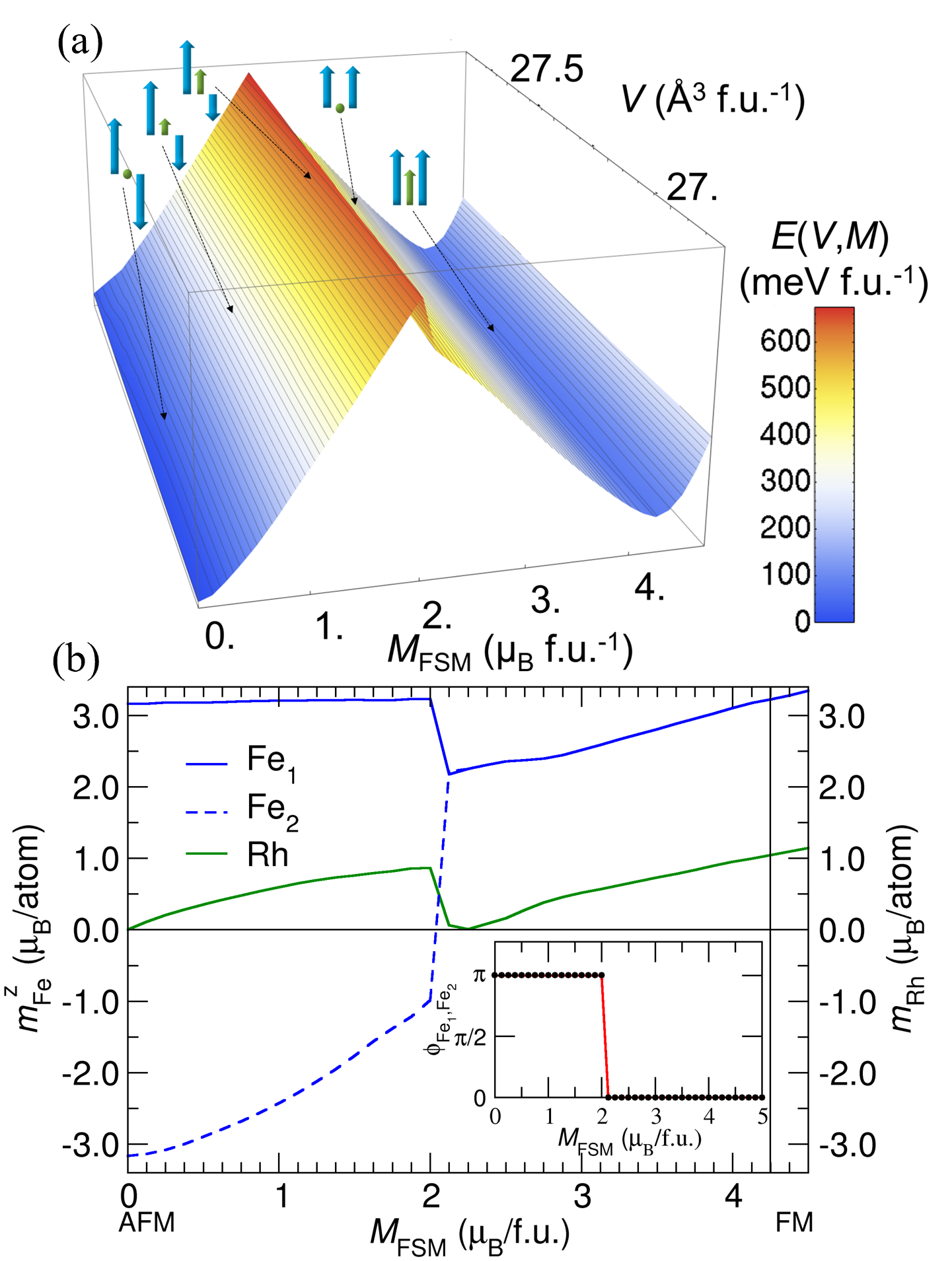}%
\caption{(a) Energy surface $E(V,M)$ as a function of volume $V$ and constrained magnetization $M_{\rm FSM}$ connecting AFM and FM via a collinear quenching of the Fe moments (blue arrows) and formation of an induced Rh moment (green arrow), both along $z$ direction. This process has a significantly larger energy barrier than Fig.~\ref{fig:energysurfaceAFy} and a discontinuity at $M_{\rm crit}=2.12\,\mu_B$/f.u. (b) Changes of magnetic spin moments for Fe and Rh for a transition at constant volume. Fe$_1$ (blue solid line) and Fe$_2$ (blue dashed line) denote the $z$-components of both initially antiparallel Fe moments, while the green line is the Rh moment (the same for both Rh sites). The inset in (b) visualizes the step-like behavior of the tilt angle $\phi_{\rm Fe_1,Fe_2}$ between both Fe moments.}
\label{fig:energysurfaceAFz}
\end{figure}

\subsubsection{\label{sec.3.A.2}Longitudinal variation of Fe moments}
If the total FSM magnetization vector is enforced to stay parallel to the $z$-direction, all moments stay collinear and we observe only changes in their magnitude. 
However, the variation in the energy surface in Fig.~\ref{fig:energysurfaceAFz}(a) is about ten times larger in energy than in Fig.~\ref{fig:energysurfaceAFy}(a). Close to the AFM, $E(V,M)$ rises steeply with $M$, which suppresses longitudinal spin fluctuations in this phase. Around a total magnetization of $M_{\rm crit}= 2.12 \mu_B/\rm f.u.$, we observe a discontinuity, followed by an equally steep decrease into the local energy minimum of the FM state as $M$ increases further. 
Fig.~\ref{fig:energysurfaceAFz}(b) shows the variation of Rh and Fe moments in both sublattices.
Up to $M_{\rm crit}$, the antiparallel Fe$_2$ moment is quenched in the first part of the transition to about half of its initial value, while Fe$_1$ remains constant. The Rh moment increases non-linearly up to nearly $1\,\mu_{\rm B}$.
Above $M_{\rm crit}$, the Rh moment disappears. Both Fe moments drop to $2.1\,\mu_{\rm B}$ and order ferromagnetically after a spontaneous reorientation, see the inset of Fig.~\ref{fig:energysurfaceAFz}(b). From there, the Fe and Rh moments increase in proportion to $M_{\rm FSM}$, approaching the FM state. 
The discontinuous and non-monotonic variation of the moments with $M$ shows that the Fe moments cannot be treated as ideally localized and the Rh moment is not a Stoner-like induced moment.
However, the energies required to achieve this are about ten times larger than for the continuous rotation. 
So an unfavorably aligned AFM domain is more likely to rotate in plane, before or during the transition, provided a large enough magnetization component couples to the field to overcome anisotropy. 

\begin{figure}[!htp]
	\includegraphics[width=0.48\textwidth]{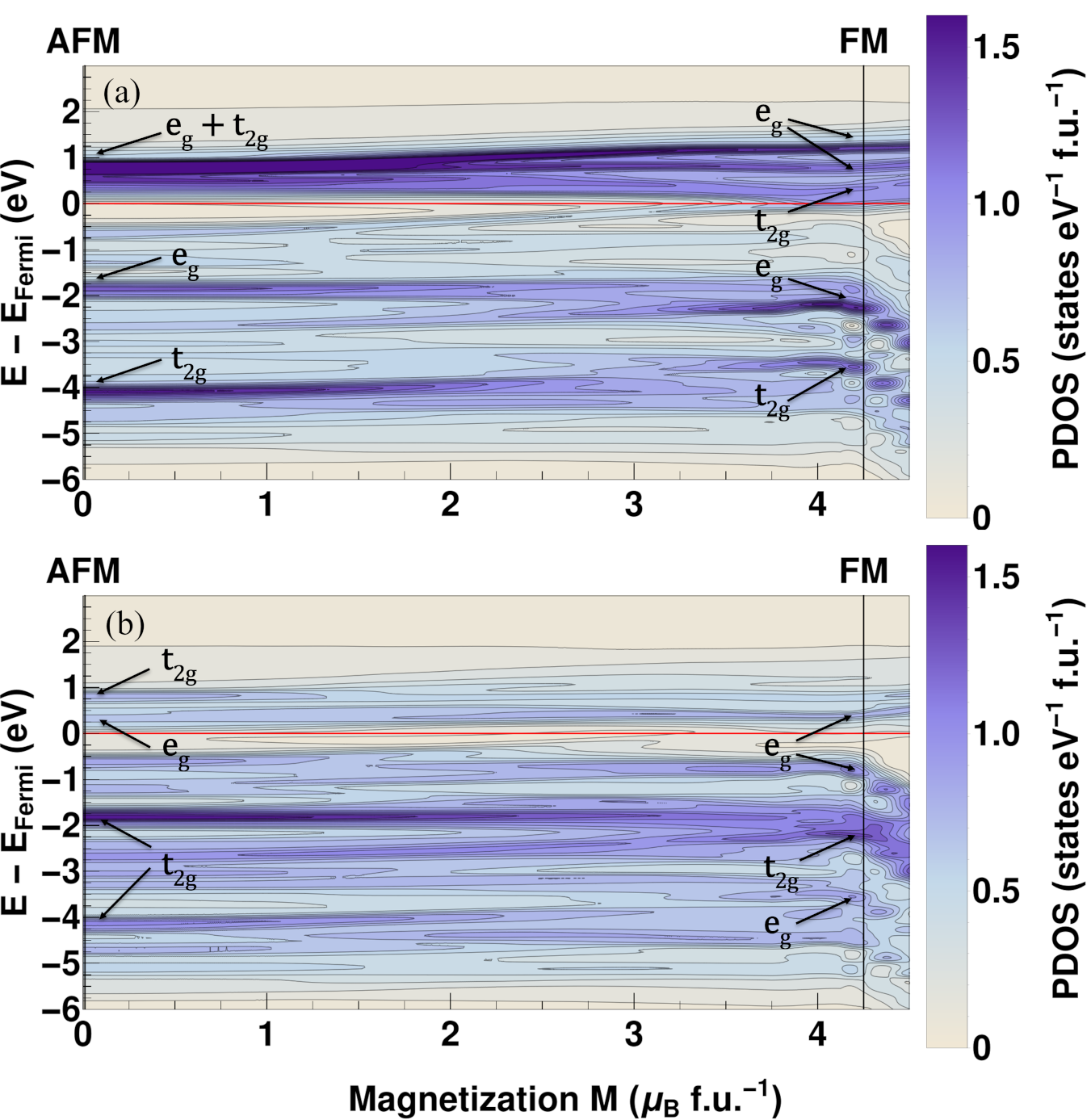}%
\caption{Spin-total projected DOS along the equilibrium (steepest-descent) path from AFM to FM: (a) Fe, (b) Rh. The horizontal axis is the constrained magnetization $M_{\rm FSM}$, the vertical line marks the FM state. The red line represents the Fermi level. The labels denote the predominant orbital character of selected features.}
\label{fig:DOS3D-surface}
\end{figure}

\subsubsection{\label{sec:DOS}Electronic structure along the transformation path}
A continuous path is not obvious for a first-order metamagnetic transition and it allows us follow how features of the electronic density of states evolve, by element and orbital symmetry character. 
Both phases are cubic, so the $d$ orbitals split into threefold-degenerate $t_{2g}$ and twofold-degenerate $e_g$ subsets. We obtained these contributions by transforming the spin- and element-resolved $(l,m)$ projections into their irreducible representations.

If the Fe moments only rotated, keeping fixed magnitude, the spin-total DOS would not change during this process. The spin-symmetric DOS of both channels in the AFM should evolve continuously into a (fully occupied) majority channel and a partially occupied minority channel in the FM without a significant shift of the eigenvalues. In turn, the evolution of an itinerant Rh moment induced by the rotation of Fe moments would result in a splitting of the DOS into a (more-or-less rigidly) downward-shifted majority and upward-shifted minority channel, which could be easily identified in the spin-total DOS as well. The element-resolved spin-total DOS in Fig.~\ref{fig:DOS3D-surface} fits neither case, for either element (spin-resolved data is supplied in Fig.~S1 of the Supplemental Material).
The AFM DOS of both elements is characterized by a pronounced $t_{2g}$ peak at $-4\,{\rm eV}$,
as well as DOS with both $t_{2g}$ and $e_g$ character at $-1.8\,{\rm eV}$ and in the range between $+0.4\,{\rm eV}$ and $+0.8\,{\rm eV}$. The projected DOS looks rather similar for both elements. This indicates a substantial hybridization of their $d$-orbitals in the AFM, as pointed out earlier \cite{SandratskiiMavropoulos2011}.
Applying the moment constraint, the Rh $t_{2g}$ %
peak at $-4\,{\rm eV}$ splits up as expected for a Stoner-like system, while the corresponding Fe feature moves to higher energies in both spin channels . Around $M=3.0\,\mu_{\rm B}/{\rm f.u.}$ the hybridization between the elements apparently weakens and the low-energy $t_{2g}$ %
features rearrange. In contrast, the features at $-1.8\,{\rm eV}$ remain in place up to $M=3.0\,\mu_{\rm B}/{\rm f.u.}$ and move suddenly to slightly lower energies $-2.2\,{\rm eV}$ in the FM phase. Above the Fermi level, in particular the minority $t_{2g}$ and 
$e_g$ contributions move upwards to $+1.2\,{\rm eV}$, which does not occur for Rh. In the %
majority channel the peaks continuously diminish and reappear as features at $-0.8\,{\rm eV}$ for Fe $e_g$ and Rh, while the Fe $t_{2g}$ states relocate to $-2.2\,{\rm eV}$. This leaves the characteristic pseudo-gap-like minimum below the Fermi level intact across the transition, except for some Fe $t_{2g}$ %
states, which move linearly from $-0.6\,{\rm eV}$ in the AFM to $+0.2\,{\rm eV}$ in the FM. These, however, apparently do not hybridize with Rh $d$ states.

Overall, the redistribution of electronic eigenvalues lowers the band and kinetic energy in the FM, but the associated charge redistribution raises the electrostatic energy. In turn, the Fe $t_{2g}$ states crossing of the Fermi level might contribute to the small energy barrier separating the AFM and FM minima. The substantial changes in the DOS around $M=3.0\,\mu_{\rm B}/{\rm f.u.}$ suggest that this region of the transition path is important and might thus be particularly sensitive to additional stimuli. This suggests that the balance between charge distribution and hybridization may be deliberately changed, e.\,g., by thermal fluctuations, strain or electromagnetic fields which affect the electronic structure and/or the occupation of orbitals.

\subsection{\label{sec.3.B}Altering magnetic properties by ultrafast optical excitations}
In fact, previous studies have shown that on short time scales, the phase transition from the AFM to the FM phase can be induced by electromagnetic waves. %
A possible mechanism is laser-induced heating and subsequent heat transport into the material \cite{Mattern2024-2,Mattern2024-3}. Joule heating can drive the transition on a timescale of a few hundred nanoseconds \cite{Blumenschein2022}.
Pressacco \textit{et al.} showed that laser absorption with a wavelength of 800\,nm also involves specific changes in the electronic structure \cite{Pressacco2021}. Ultrafast x-ray diffraction finds FM-domain
nucleation on an 8 ps timescale under direct photoexcitation, versus
50 ps when FeRh is heated indirectly by heat diffusion, identifying
non-thermal electrons -- rather than hot, thermalized electrons --
as the driver of the non-equilibrium pathway \cite{Mattern2024-1}. This can open a different pathway for the transition, which might involve transient lattice states \cite{Grimes2022}. Other studies also point to various processes on different timescales \cite{Li2022}. Further recent experiments with optical and THz irradiation demonstrate the generation of spin currents in the AFM and the FM phase \cite{Kang2023,Hamara2024}. Together, these results show that optical and microwave excitations strongly affect the magnetic subsystem in both phases.

We systematically study ultrafast monochromatic optical pulses and their impact on electronic structure and magnetism of AFM and FM FeRh. The finite length of the pulse is imposed by convolving the electromagnetic field with a Gaussian envelope with a full width at half maximum (FWHM) of $\tau_p = 5.8$ fs and $\tau_p = 14.9$ fs. The peak power density $S_{\rm peak} = 1.0\,\rm TW/cm^2$ is the same for all pulses, reached around $12$ fs (short pulse) and $30$ fs (long pulse).

This results in laser fluences of $6.2\,\rm mJ/cm^2$ and $15.9\,\rm mJ/cm^2$, which depend only on the pulse duration and are in the range used in typical experiments.

\begin{figure}[!htp]
	\includegraphics[width=\columnwidth]{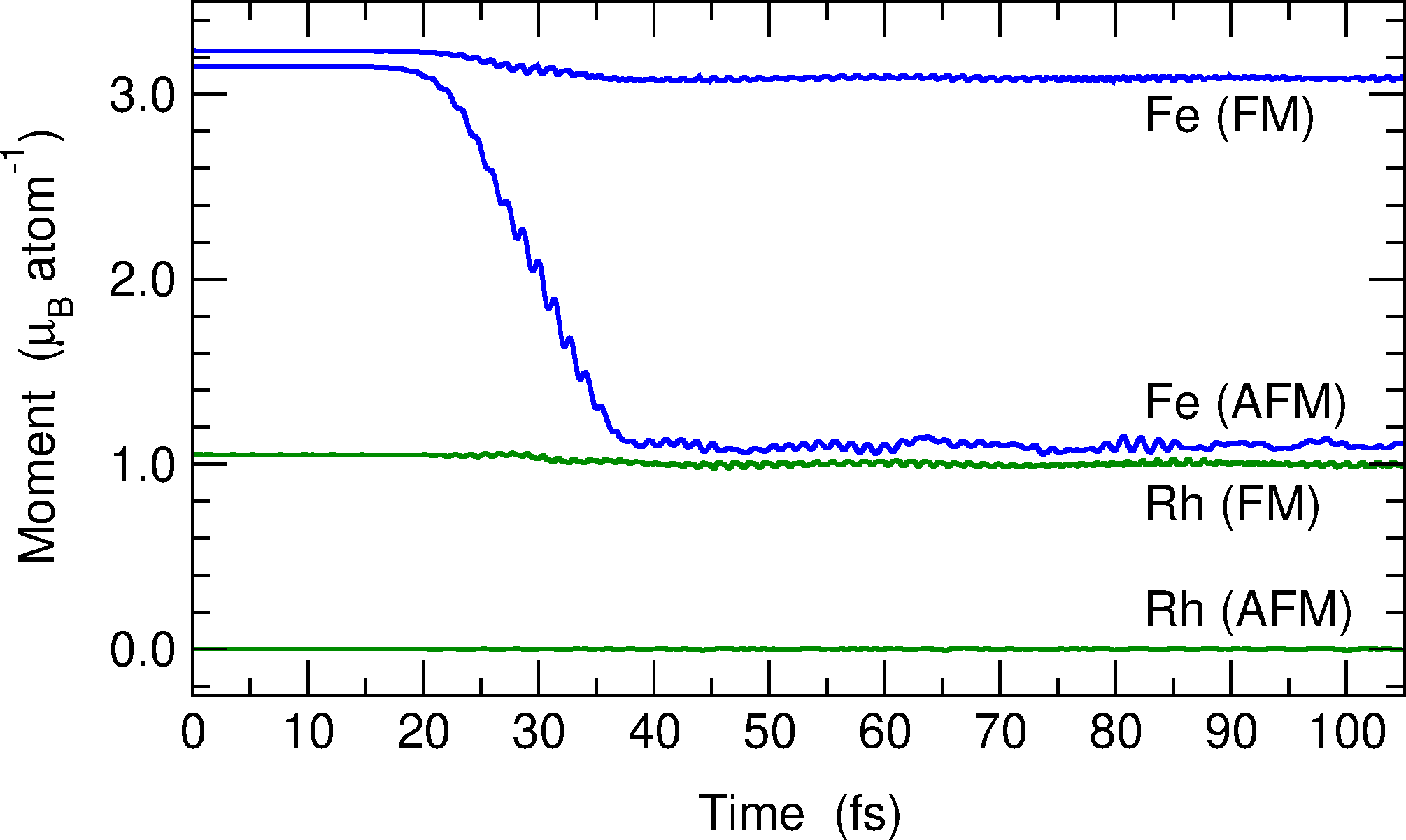}%
\caption{Time evolution of the local spin moments of Fe and Rh in AFM and FM FeRh during and after excitation with a 1.55\,eV (800\,nm) pulse, $\tau_p=14.9$\,fs (FWHM), $S_{\rm peak}=1.0$ TW/cm$^2$.}
\label{fig:TDMoment}
\end{figure}
\subsubsection{\label{sec.3.B.2}Optically induced transfer of excitations and charge}
First, we concentrate on laser light with a wavelength of $\lambda = 800$ nm (photon energy $h\nu = 1.55$ eV), as employed in recent experiments and calculations \cite{Pressacco2021}, and a pulse width of $\tau_p = 14.9$ fs. The illumination leads to excitation patterns that differ between the AFM and FM phases, as shown in Fig.~\ref{fig:TDMoment}. In the AFM phase, Fe moments are strongly quenched to $1.1\,\mu_{\rm B}$ per Fe atom, while the collinear AFM order is retained. At the Rh sites the spin moments remain zero. In contrast, the impact on the Fe moments in the FM phase is significantly smaller. Here the Fe moments decrease by only $0.15\,\mu_{\rm B}$, and the Rh moments decrease by $0.05\,\mu_{\rm B}$.
Indeed, terahertz-probe experiments on 15 nm FeRh
films pumped at 800 nm report a transient paramagnetic-like,
spin-disordered state on a longer timescale, i.\,e.,
within the first picoseconds, before lattice expansion and long-range FM ordering set in \cite{Kim2026}. 
In the comparatively small time window and simulation of our RT-TDDFT approach a collinear
AFM order is retained.

We relate the longitudinal changes in magnetic moments to features of the electronic structure using the spin- and element-projected time-dependent density of states $D_{\sigma}(E,t)$, which is obtained from the projection of the time-propagated orbitals onto the ground-state Kohn-Sham orbitals at $t=0$. This defines time-dependent and spin-resolved occupation numbers, which are labelled by the energies of the respective orbitals in the ground state. Projections are made onto orbital-decomposed orbitals associated with the lattice sites; the interstitial contribution is the difference between the total DOS and the sum of site projections.
Note that eigenvalues can change in time, especially in strong fields, so differences between emerging features in $D_{\sigma}(E,t)$ do not necessarily correspond to real excitation energies.
During the light pulse, the strong electromagnetic field causes notable transient changes of the occupation numbers. They partially recede with the decay of the pulse and stay essentially constant after the field has vanished. Therefore, we discuss the changes to the occupation numbers at a representative point in time after the pulse, $t^{\ast} = 50\,$fs. %
The pulse induces relatively small modifications with respect to the state at $t = 0$, in particular a reduction below the Fermi level $E_{\rm F}$ and excitations into the previously unoccupied states above $E_{\rm F}$. Therefore, we discuss the difference $\Delta D_{\sigma}(E)=D_{\sigma}(E,t^{\ast})-D_{\sigma}(E,0)$.

\begin{figure}[!htp]
\includegraphics[width=\columnwidth]{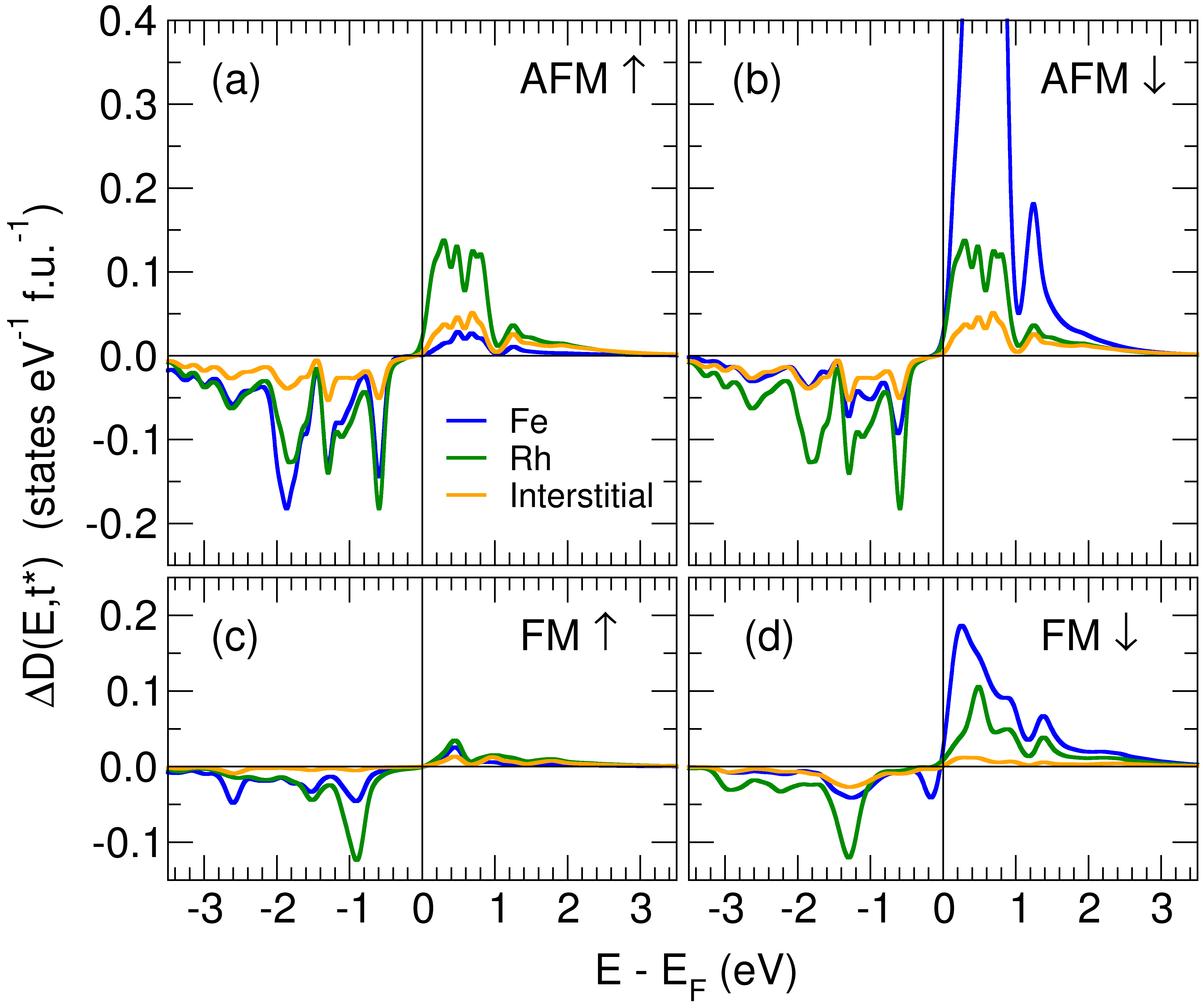}%
\caption{Spin-resolved, differential and time-dependent projected density of states (TDDOS) $\Delta D(E,t^{*})$ of Fe (blue), Rh (green) and carriers in the interstitial region (orange) for the AFM (a,b) and the FM phase (c,d) of FeRh at $t^{*}=50\,\rm fs$, after the decay of the pulse with $h\nu=1.55$ eV and $\tau_p = 14.9$ fs. Panels (a) and (c) refer to majority states, (b) and (d) to minority states. In the AFM panels only Fe$_1$ is shown (Fe$_2$ has majority and minority channel exchanged). The negative (positive) values below (above) the Fermi energy $E_{\rm F}$ indicate a depletion (accumulation) of occupation with respect to the initial DOS. The AFM and FM rows use different $y$-scales.}
\label{fig:TDDOS}
\end{figure}
Figure 5 shows $\Delta D_{\sigma}(E)$ of the spin-resolved projections related to Fe, Rh and in addition the interstitial region for both, the AFM (Fig.~\ref{fig:TDDOS}(a,b)) and the FM phase (Figs.~\ref{fig:TDDOS}(c,d)). In Fig.~\ref{fig:TDDOS}(a,b) only the contribution of Fe$_1$, i.e., one of the two distinct Fe sublattices, is shown. For Fe$_2$, majority and minority spin channels are exchanged, so the net magnetization remains zero.

The pattern in $\Delta D(E,t^{*})$ can be interpreted in terms of a direct dipole excitation involving a redistribution of occupation from occupied initial states below the Fermi level to unoccupied final states above within an energy window of $\pm h\nu$ around $E_{\rm F}$. There are notable exceptions, however, in particular for the AFM around -1.8\,$eV$ and below. We attribute them to further excitation into previously emptied states below $E_{\rm F}$ or to a shift of the effective energy levels through electronic correlations with excited electrons. Electronic eigenvalues may therefore change in time, too. Both effects would vanish with decreasing fluence, which can be controlled by the intensity and the duration of the laser pulse.

Rh has no spin polarization in the AFM state, so we encounter similar excitation patterns in both spin projections for Rh, while the interstitial undergoes a fairly balanced redistribution across the Fermi level. For the spin-polarized Fe, the result differs qualitatively for the two spin directions shown in Fig.~\ref{fig:TDDOS}(a) and Fig.~\ref{fig:TDDOS}(b): while the main depletion below $E_{\rm F}$ occurs in the (local) majority channel, predominantly minority electrons accumulate in empty states above. This explains the strong quenching of the Fe moment in Fig.~\ref{fig:TDMoment}. Panels (a,b) show one Fe site; the second site has the same pattern with minority and majority channels exchanged, so all changes cancel in the total DOS.

In the FM phase, the states are redistributed to a significant extent. The majority spin $d$-channels of both Fe and Rh are almost filled and only limited final states exist above $E_{\rm F}$. Therefore, the laser pulse results in a larger depletion below the Fermi level than only a few new occupations above, see Fig.~\ref{fig:TDDOS}(c). In turn, the minority channel shown in Fig.~\ref{fig:TDDOS}(d) experiences a similar depletion below $E_{\rm F}$ but the occupation of empty states is much more pronounced in particular for Fe. The resulting net shift of weight from the majority to the minority channel again results in a (comparatively small) reduction of local spin moments for both elements, again consistent with Fig.~\ref{fig:TDMoment}.

\begin{figure}[!htp]
\includegraphics[width=\columnwidth]{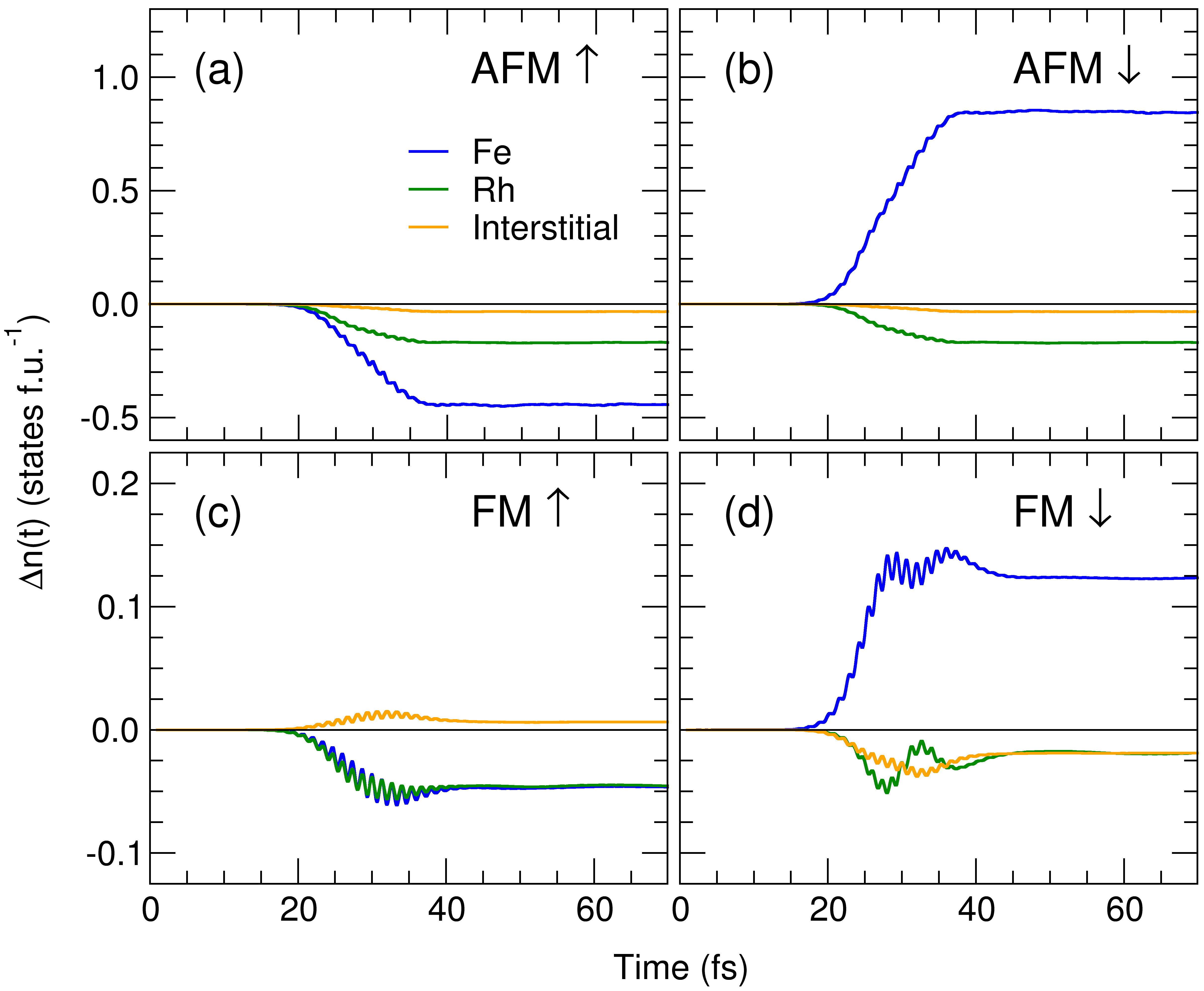}%
\caption{Spin-resolved transient occupations $\Delta n(t)$ for majority/minority spin channel in the AFM phase (a,b) and FM phase (c,d) of Fe (blue), Rh (green) and interstitial carriers (orange) during and after application of a laser pulse with $h\nu=1.55$\,eV and $\tau_p = 14.9$\,fs. Panels (a) and (c) refer to majority states, (b) and (d) to minority states. $\Delta n(t)$ is obtained by energy integration of $\Delta D(E,t)$ (Fig.~\ref{fig:TDDOS}) for all times $t$. At later times all partial $n(t)$ reach an essentially stationary value. According to the availability of empty states above $E_{\rm F}$ we observe an increase in minority spin occupation of Fe, while the nearly filled majority spin channel of Fe and both spin channels of Rh exhibit a net depletion.}
\label{fig:TDOcc}
\end{figure}

Figure 6 shows $\Delta n_{\sigma}(t)$, the energy integral over $\Delta D_{\sigma}(E,t)$, in Fig.~\ref{fig:TDOcc}(a-d), which gives an account on the site-resolved population changes in both phases. Excitations build up in a window of width $\tau_p$ around $30$\,fs, which corresponds to the maximum intensity of the electric field. Afterwards $\Delta n(t)$ remains essentially constant until the end of the simulation time, since relaxation processes on longer timescales are not included in the adiabatic exchange-correlation functional employed in our TDDFT calculations. For both phases, majority occupation decreases at the Fe and Rh sites, whereas in the minority channel the number of occupied states again decreases for Rh but strongly increases for Fe. The interstitial region contributes only a small amount.

The decrease in $\Delta n_{\sigma}(t)$ in both spin channels of Rh thus corresponds to an effective transfer of charge from Rh to Fe in both phases. As anticipated from Fig.~\ref{fig:TDDOS}, the effects are substantially larger in the AFM compared to the FM.

The strong Fe-Rh orbital hybridization in both phases, which is also behind the metamagnetic transition, may account for such a transfer of spin-polarized charge between the constituents. This is discussed as optical-induced inter-site spin transfer (OISTR) \cite{OISTR2018}, proposed in theory to describe the ultrafast spin transfer between different atomic and spin sites in systems driven by femtosecond laser pulses and since experimentally verified for many materials \cite{OISTR-Siegrist2019,OISTR-Hofherr2020,OISTR-Tengdin2020,OISTR-Willems2020,OISTR-Steil2020,OISTR-Ryan2023,OISTR-Möller2023}. Consequently, the ultrafast demagnetization of Fe moments after laser excitation in the AFM phase of FeRh has been attributed to OISTR in combination with a net Rh-to-Fe charge transfer \cite{Pressacco2021}.

Our calculations support this picture: At first glance, Rh minority electrons alone do not supply enough occupation to populate the minority states of Fe, as indicated in Fig.~\ref{fig:TDOcc}(b). However, the primitive cell has two Rh atoms, so the Rh contribution is twice that of one Rh atom. The majority channel of the second Fe (oppositely oriented) is the minority channel of the first Fe. Those electrons follow the reoccupation dynamics shown in Fig.~\ref{fig:TDOcc}(a) and can be transferred to the minority channel of another Fe (and vice versa) without involving spin flips. Charge transfer between the different sites alone can therefore explain the mechanism in this case.

In the FM phase there is no second, oppositely oriented Fe site, so the situation differs in Fig.~\ref{fig:TDOcc}(c,d). Rh and the interstitial region account for only part of the additional occupation of states in the minority channel of Fe, in the spirit of OISTR, see Fig.~\ref{fig:TDOcc}(d). The larger part must come from the majority channel of both elements. This requires spin flips, which may arise from the strong spin-orbit coupling associated with the spin-polarized $4d$ states. Previous DFT work found considerable spin-orbit-induced spin mixing in this material \cite{SandratskiiMavropoulos2011}.

\begin{figure}[!htp]
\includegraphics[width=0.5\textwidth]{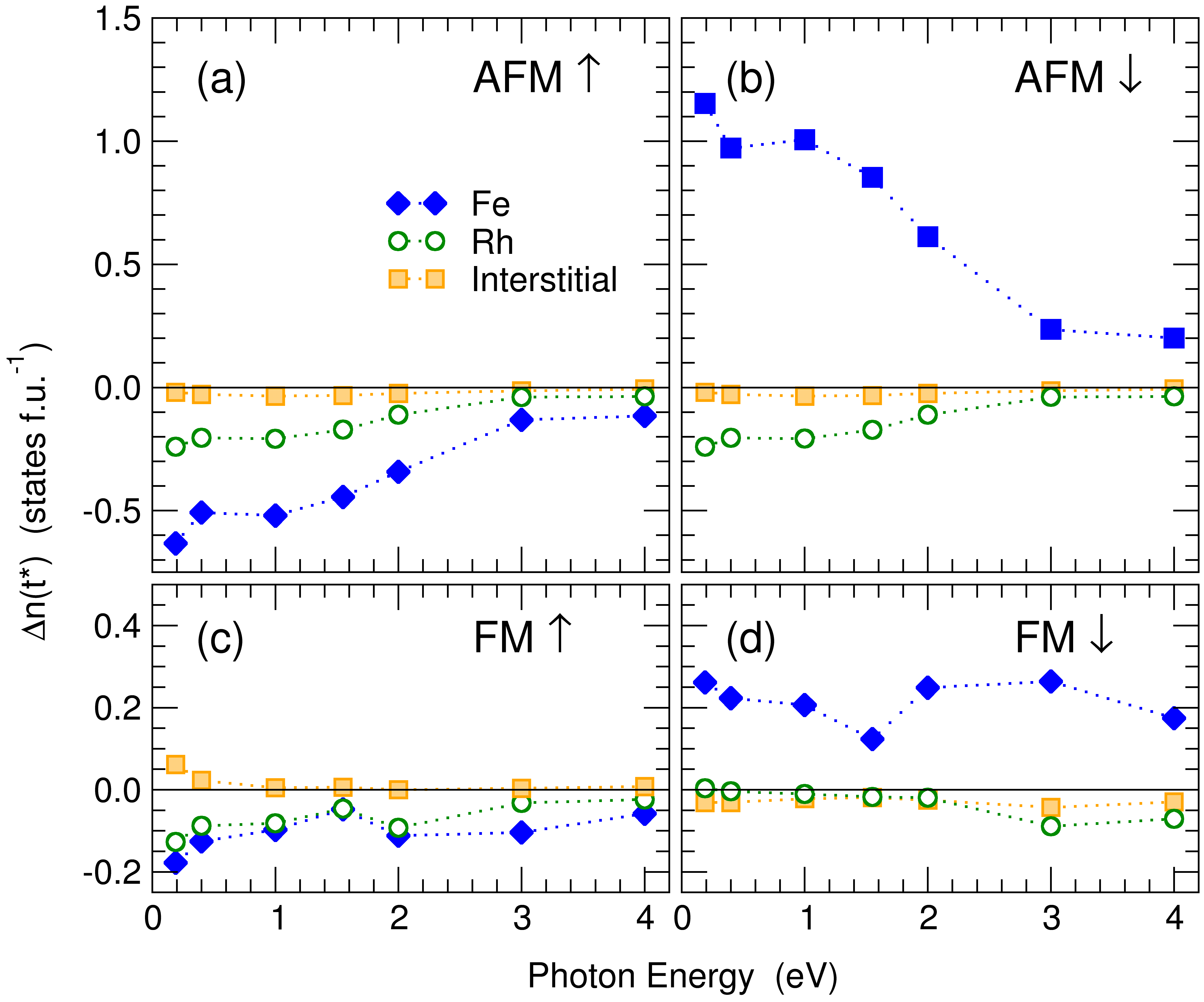}%
\caption{Comparison of transient occupations $\Delta n(t^{*})$ at $t^{*}=50\,\rm fs$ in AFM phase (a,b) and FM phase (c,d). Panels (a) and (c) refer to majority states, (b) and (d) to minority states of the Fe (blue diamonds), Rh (green circles) and the interstitial (orange squares) for selected photon energies from $h\nu = 0.2\,\rm eV$ to $4.0\,\rm eV$ with a pulse duration $\tau_p = 14.9$\,fs. Dotted lines are guides to the eye.}
\label{fig:TDOccstar}
\end{figure}
\begin{figure}[!htp]
\includegraphics[width=\columnwidth]{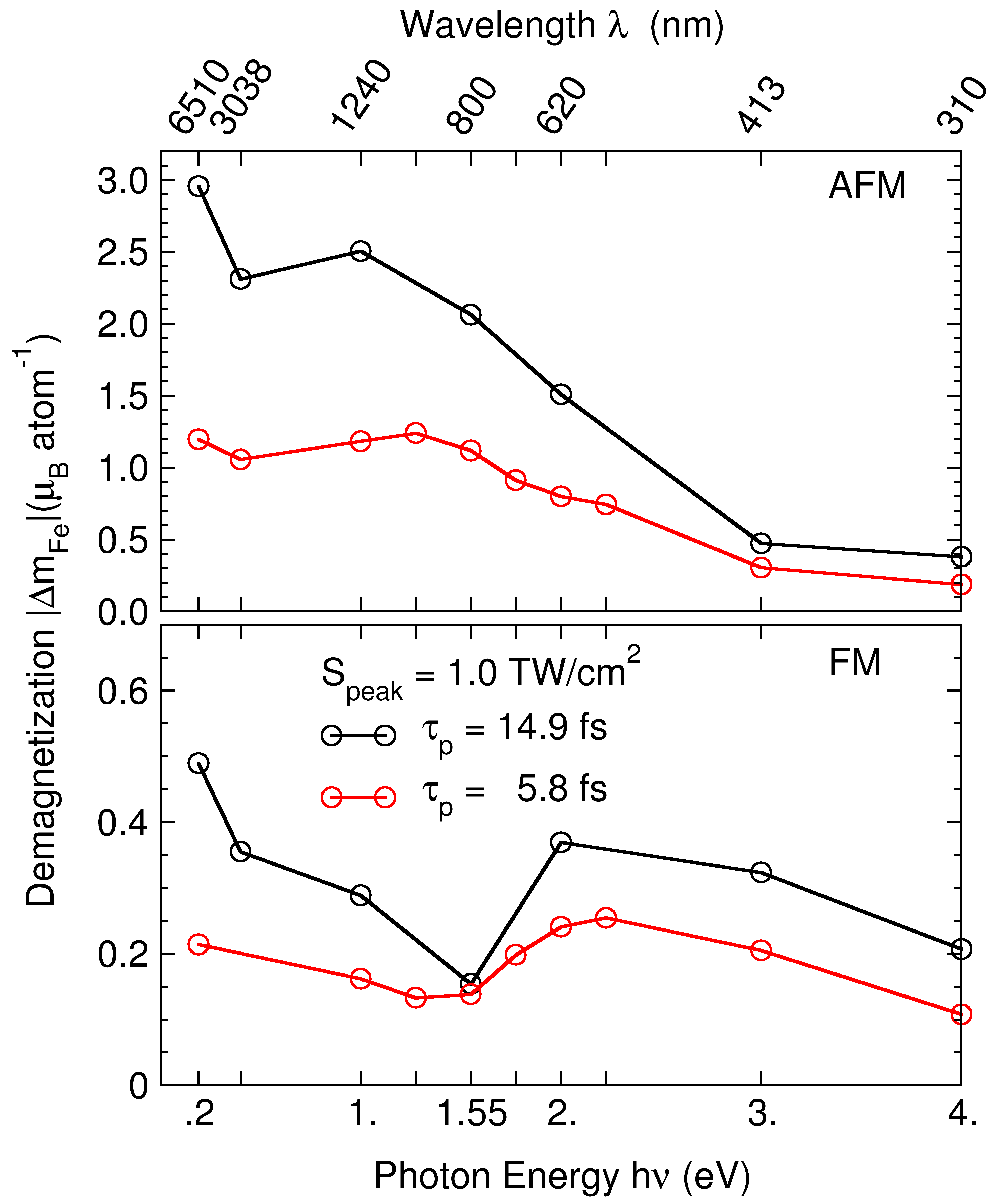}%
\caption{Fe-moment demagnetization $|\Delta m_{\rm Fe}|$ as a function of laser photon energy, in the range from $h\nu = 0.2$\,eV to $4.0\,\rm eV$, at fixed $S_{\rm peak}=1.0$ TW/cm$^2$ (fluence $15.9\,\rm mJ/cm^2$ for $\tau_p=14.9$\,fs, black circles; $6.2\,\rm mJ/cm^2$ for $\tau_p=5.8$\,fs, red circles). Upper panel: AFM phase; lower panel: FM phase.}
\label{fig:PPD_TDmagnetization}
\end{figure}

\subsubsection{\label{sec.3.B.3}Variation of laser parameters}
Next, we examine how spin and charge transfer depend on laser frequency and pulse length. Photon energy selects the initial and final states; pulse length affects whether further excitations can occur in strong pulses.

We use the observation that the time-dependent occupation numbers remain approximately constant during the first $10$-$30$\,fs after the decay of the light pulse for all frequencies studied, which range from infrared to ultraviolet. We therefore compare two points in time, $t=0$ and $t=t^{\ast}$, to characterize the impact of the laser pulse on the electronic subsystem in both phases, as previously done in Fig.~\ref{fig:TDDOS}. The resulting changes in spin- and site-resolved occupation $\Delta n_{\sigma}(t^{\ast})$ are shown in Fig.~\ref{fig:TDOccstar}(a-d). 
In the AFM phase, transfer of charge from Rh to Fe occurs for all frequencies, but it decreases significantly towards the high frequency limit. The intersite transfer of occupation between the majority and minority channels of Fe sites confirms OISTR as the dominant mechanism leading to demagnetization in the entire range of photon energies between 0.19\,eV and 4.0\,eV. It becomes particularly strong for photon energies below $h\nu = 1.5$\,eV, whereas beyond $h\nu = 3.0$\,eV, both the charge transfer from Rh to Fe and the intersite spin transfer between the two Fe sites decrease. The changes in occupation at the Fe sites correspond closely to the demagnetization of Fe shown in the upper panel of Fig.~\ref{fig:PPD_TDmagnetization}. For a pulse length of $\tau_p = 14.9$\,fs and a wavelength in the mid-infrared, we predict a nearly complete quenching of the Fe moments at each site. Above $h\nu = 2$\,eV (visible spectrum), the demagnetization decreases continuously with increasing $h\nu$, in parallel to the laser-induced occupation of the minority channel of Fe in Fig.~\ref{fig:TDOccstar}(b), approaching $0.35\,\mu_{\rm B}$ for $h\nu = 4.0$\,eV.
In the FM phase, the site-resolved changes in occupation and magnetization are substantially smaller in total. Although they become somewhat more pronounced towards the low frequency end, they lack a clear dependence on the wavelength of the light, unlike the AFM phase.
The findings confirm the specific interpretation for $h\nu = 1.55$\,eV in Fig.~\ref{fig:TDOcc}(c,d): the increased occupation of Fe minority states comes from depletion of the majority states of Fe and Rh, which requires a mechanism distinct from OISTR, such as spin-flip scattering via spin-orbit coupling. The demagnetization shown in the lower panel of Fig.~\ref{fig:PPD_TDmagnetization} ranges in a rather narrow window between $0.15\,\mu_{\rm B}$ at $h\nu = 4.0$\,eV and $0.49\,\mu_{\rm B}$ at $h\nu = 0.19$\,eV, again following the trend in the occupation of Fe minority and depletion of majority states in Fig.~\ref{fig:TDOcc}(c,d).

Reducing the pulse duration to $\tau_p = 5.8$\,fs (red data points in Fig.~\ref{fig:PPD_TDmagnetization}) yields a similar picture with consistently lower demagnetization, as expected from the lower laser fluence of $6.2 \rm mJ/cm^2$ in this case. The slight differences in the shape of the frequency dependence may come from fewer multiphoton excitations in the shorter pulse. Multiphoton processes are most efficient at lower photon energies, where $h\nu$ is substantially smaller than the width of the $d$-band. At the low frequency end, the shorter pulse may not contain a full period of the electric field, unlike the longer pulse, which may limit its interaction with the material. Note also that the smaller FWHM of the shorter pulse implies a broader energy spectrum, which reaches approximately 0.6\,eV in this case. This increases the number of available initial and final states for a transition.

For a given wavelength, the AFM and FM responses differ, so some ranges are better suited to one phase than the other. The largest demagnetization in both phases is obtained for the mid-infrared at the border to the THz regime. Violet light around $h\nu = 3$\,eV and beyond may be the choice to address the FM phase in particular, as the response of the AFM becomes smaller in this range. A favorable range to address the AFM phase in particular is the near-infrared range between $1.0$\,eV and $1.5$\,eV as here a nearly complete demagnetization of the AFM is possible while the impact on the FM phase is close to minimum.

\section{\label{sec.4}Discussion and Conclusion}
A controlled initiation of the isostructural metamagnetic phase transition in FeRh is a basic requirement for efficient application scenarios needed for solid-state refrigeration and magnetic data recording. Based on DFT, we show, how a quasi-static magnetic field and ultrafast laser-induced excitation of the electronic subsystem manipulate the AFM and FM phases, and identify the underlying mechanisms.
The quasi-static approach models a magnetic field by constraining the direction and magnitude of the total magnetization. This allows us to follow the intermediate steps along a given path, with the magnetization pointing in the direction of the magnetic field. We consider two cases relevant for the transition from AFM to FM: magnetic field parallel or perpendicular to the orientation of the collinear spin structure in the AFM phase.
With the field parallel to the spins, a net moment appears in a collinear spin structure. This breaks the equivalence of the two Fe species, resulting in different spin moments, and a large energy barrier must be overcome to reach the FM.
The second scenario allows for a nearly monotonic transition path towards the FM, where the collinear local magnetic moments initially perpendicular to the field rotate into the direction of the external field. Thereby the electronic structure changes smoothly, in a way that fits neither a reorientation of fully localized Fe moments nor the evolution of entirely induced itinerant Rh moments, which correspond to the two generic models frequently used to discuss this material.
The energy along this pathway has only a small barrier close to the FM, which we can associate with  $t_{2g}$ %
states crossing the Fermi level. Such a smooth, monotonic total energy landscape at zero temperature may become a flat free energy landscape around the transition temperature, given a continuous variation of the entropy of both phases. This would be beneficial for a field-induced transformation with minimum hysteresis losses, e.g., for magnetocaloric applications.
However, this requires the right orientation of the local Fe moments in the AFM with respect to the magnetic field. In the limiting case that an AFM domain is aligned along the field direction, the gradual evolution of a FM component would be suppressed, as its easy direction would be perpendicular to the field. This hinders the magnetic field to couple to the effective spin moment and start a favorable reorientation process, as the field needs to be substantially larger to overcome magnetic anisotropy or pinning effects arising from bulk defects, interfaces and surfaces.

Moment fluctuations may smooth the transition when spin moments and field are unfavorably aligned. They may be induced thermally, or, in thin films and at surfaces, by deliberate optical excitation, as demonstrated in the second part of the work. The main effect is collinear quenching of the Fe moments, but the recovery process will likely involve a precessional motion of the spin moments. In the AFM, the quench can be almost complete with infrared light of a realistic fluence. This is due to the optical intersite spin transfer (OISTR), which is very efficient because of strong hybridization between Rh and both spin channels of Fe. With decreasing wavelength, the effect diminishes strongly, which offers a possibility to address the impact on the two magnetic phases in particular. In the FM phase, OISTR is not the leading mechanism of demagnetization, while optical pulses have a much weaker impact and wavelength dependence.

A suitable choice of laser parameters may therefore help to nucleate a phase transition or overcome pinned domains in either phase, AFM or FM. Periodic laser heating at 100 kHz has been shown to modulate the FM
fraction by up to 90\% in FeRh films, with hysteresis
depending on quenched disorder \cite{Pecheux2025}. 
Under favorable conditions, appropriately designed laser pulses may shorten the hysteresis loop and reduce dissipation losses, which limit the efficiency of magnetocaloric cycles.
For the AFM phase, mid-infrared pulses give the largest demagnetization, while lasers with the wavelength of $\lambda = 800$ nm may give large demagnetization in the AFM but small demagnetization in the FM. In the violet range around $400$ nm, light-induced demagnetization is similar in both phases and thus more suited to induce the reverse transformation.

In conclusion, non-collinear constrained-moment DFT and real-time time-dependent DFT identify the mechanisms by which two external stimuli manipulate the magnetic phases in the vicinity of the metamagnetic transition.
Static magnetic fields act directly on the spin structure; ultrashort laser pulses act indirectly via electronic occupation and transfer. Both external stimuli induce substantial changes in the magnetic structure and might be combined to design an optimal low-dissipation pathway between the two magnetic phases of this material.

\begin{acknowledgments}
We thank the Deutsche Forschungsgemeinschaft (DFG, German Research Foundation) for funding through the Collaborative Research Center CRC1242 (project number 278162697, subproject C02) and the Collaborative Research Center/Transregio CRC/TRR270 HoMMage (project number 405553726, subproject B06), and the Center for Computational Sciences and Simulation of the University of Duisburg-Essen for time on the supercomputer magnitUDE (DFG grants INST 20876/209-1 FUGG, INST 20876/243-1 FUGG).
\end{acknowledgments}


\begin{thebibliography}{81}%
\makeatletter
\providecommand \@ifxundefined [1]{%
 \@ifx{#1\undefined}
}%
\providecommand \@ifnum [1]{%
 \ifnum #1\expandafter \@firstoftwo
 \else \expandafter \@secondoftwo
 \fi
}%
\providecommand \@ifx [1]{%
 \ifx #1\expandafter \@firstoftwo
 \else \expandafter \@secondoftwo
 \fi
}%
\providecommand \natexlab [1]{#1}%
\providecommand \enquote  [1]{``#1''}%
\providecommand \bibnamefont  [1]{#1}%
\providecommand \bibfnamefont [1]{#1}%
\providecommand \citenamefont [1]{#1}%
\providecommand \href@noop [0]{\@secondoftwo}%
\providecommand \href [0]{\begingroup \@sanitize@url \@href}%
\providecommand \@href[1]{\@@startlink{#1}\@@href}%
\providecommand \@@href[1]{\endgroup#1\@@endlink}%
\providecommand \@sanitize@url [0]{\catcode `\\12\catcode `\$12\catcode
  `\&12\catcode `\#12\catcode `\^12\catcode `\_12\catcode `\%12\relax}%
\providecommand \@@startlink[1]{}%
\providecommand \@@endlink[0]{}%
\providecommand \url  [0]{\begingroup\@sanitize@url \@url }%
\providecommand \@url [1]{\endgroup\@href {#1}{\urlprefix }}%
\providecommand \urlprefix  [0]{URL }%
\providecommand \Eprint [0]{\href }%
\providecommand \doibase [0]{https://doi.org/}%
\providecommand \selectlanguage [0]{\@gobble}%
\providecommand \bibinfo  [0]{\@secondoftwo}%
\providecommand \bibfield  [0]{\@secondoftwo}%
\providecommand \translation [1]{[#1]}%
\providecommand \BibitemOpen [0]{}%
\providecommand \bibitemStop [0]{}%
\providecommand \bibitemNoStop [0]{.\EOS\space}%
\providecommand \EOS [0]{\spacefactor3000\relax}%
\providecommand \BibitemShut  [1]{\csname bibitem#1\endcsname}%
\let\auto@bib@innerbib\@empty
\bibitem [{\citenamefont {DeBergevin}\ and\ \citenamefont
  {Muldawer}(1961)}]{Bergevin1961}%
  \BibitemOpen
  \bibfield  {author} {\bibinfo {author} {\bibfnamefont {F.}~\bibnamefont
  {DeBergevin}}\ and\ \bibinfo {author} {\bibfnamefont {L.}~\bibnamefont
  {Muldawer}},\ }\bibfield  {title} {\bibinfo {title} {Etude cristallographique
  de certains alliages ferrhodium},\ }\href@noop {} {\bibfield  {journal}
  {\bibinfo  {journal} {C. R. Hebd. Seances Acad. Sci.}\ }\textbf {\bibinfo
  {volume} {252}},\ \bibinfo {pages} {1347} (\bibinfo {year}
  {1961})}\BibitemShut {NoStop}%
\bibitem [{\citenamefont {{Fallot}}(1938)}]{Fallot38}%
  \BibitemOpen
  \bibfield  {author} {\bibinfo {author} {\bibfnamefont {M.}~\bibnamefont
  {{Fallot}}},\ }\bibfield  {title} {\bibinfo {title} {{Les alliages du fer
  avec les m{\'e}taux de la famille du platine}},\ }\href
  {https://doi.org/10.1051/anphys/193811100291} {\bibfield  {journal} {\bibinfo
   {journal} {Annales de Physique}\ }\textbf {\bibinfo {volume} {11}},\
  \bibinfo {pages} {291} (\bibinfo {year} {1938})}\BibitemShut {NoStop}%
\bibitem [{\citenamefont {Fallot}\ and\ \citenamefont
  {Hocart}(1939)}]{Fallot39}%
  \BibitemOpen
  \bibfield  {author} {\bibinfo {author} {\bibfnamefont {M.}~\bibnamefont
  {Fallot}}\ and\ \bibinfo {author} {\bibfnamefont {R.}~\bibnamefont
  {Hocart}},\ }\bibfield  {title} {\bibinfo {title} {Sur l’apparition du
  ferromagn{\'e}tisme par {\'e}l{\'e}vation de temp{\'e}rature dans des
  alliages de fer et de rhodium},\ }\href@noop {} {\bibfield  {journal}
  {\bibinfo  {journal} {Rev. Sci}\ }\textbf {\bibinfo {volume} {77}},\ \bibinfo
  {pages} {498} (\bibinfo {year} {1939})}\BibitemShut {NoStop}%
\bibitem [{\citenamefont {Kouvel}\ and\ \citenamefont
  {Hartelius}(1962)}]{KouvelHartelius1962}%
  \BibitemOpen
  \bibfield  {author} {\bibinfo {author} {\bibfnamefont {J.~S.}\ \bibnamefont
  {Kouvel}}\ and\ \bibinfo {author} {\bibfnamefont {C.~C.}\ \bibnamefont
  {Hartelius}},\ }\bibfield  {title} {\bibinfo {title} {{Anomalous Magnetic
  Moments and Transformations in the Ordered Alloy FeRh}},\ }\href
  {https://doi.org/10.1063/1.1728721} {\bibfield  {journal} {\bibinfo
  {journal} {Journal of Applied Physics}\ }\textbf {\bibinfo {volume} {33}},\
  \bibinfo {pages} {1343} (\bibinfo {year} {1962})}\BibitemShut {NoStop}%
\bibitem [{\citenamefont {Kouvel}(1966)}]{Kouvel1966}%
  \BibitemOpen
  \bibfield  {author} {\bibinfo {author} {\bibfnamefont {J.~S.}\ \bibnamefont
  {Kouvel}},\ }\bibfield  {title} {\bibinfo {title} {{Unusual Nature of the
  Abrupt Magnetic Transition in FeRh and Its Pseudobinary Variants}},\ }\href
  {https://doi.org/10.1063/1.1708424} {\bibfield  {journal} {\bibinfo
  {journal} {Journal of Applied Physics}\ }\textbf {\bibinfo {volume} {37}},\
  \bibinfo {pages} {1257} (\bibinfo {year} {1966})}\BibitemShut {NoStop}%
\bibitem [{\citenamefont {Shirane}\ \emph {et~al.}(1964)\citenamefont
  {Shirane}, \citenamefont {Nathans},\ and\ \citenamefont
  {Chen}}]{Shirane1964}%
  \BibitemOpen
  \bibfield  {author} {\bibinfo {author} {\bibfnamefont {G.}~\bibnamefont
  {Shirane}}, \bibinfo {author} {\bibfnamefont {R.}~\bibnamefont {Nathans}},\
  and\ \bibinfo {author} {\bibfnamefont {C.~W.}\ \bibnamefont {Chen}},\
  }\bibfield  {title} {\bibinfo {title} {{Magnetic Moments and Unpaired Spin
  Densities in the Fe-Rh Alloys}},\ }\href
  {https://doi.org/10.1103/PhysRev.134.A1547} {\bibfield  {journal} {\bibinfo
  {journal} {Phys. Rev.}\ }\textbf {\bibinfo {volume} {134}},\ \bibinfo {pages}
  {A1547} (\bibinfo {year} {1964})}\BibitemShut {NoStop}%
\bibitem [{\citenamefont {Kunitomi}\ \emph {et~al.}(1971)\citenamefont
  {Kunitomi}, \citenamefont {Kohgi},\ and\ \citenamefont
  {Nakai}}]{Kunitomi1971}%
  \BibitemOpen
  \bibfield  {author} {\bibinfo {author} {\bibfnamefont {N.}~\bibnamefont
  {Kunitomi}}, \bibinfo {author} {\bibfnamefont {M.}~\bibnamefont {Kohgi}},\
  and\ \bibinfo {author} {\bibfnamefont {Y.}~\bibnamefont {Nakai}},\ }\bibfield
   {title} {\bibinfo {title} {{Diffuse scattering of neutrons in the
  antiferromagnetic phase of FeRh}},\ }\href
  {https://doi.org/https://doi.org/10.1016/0375-9601(71)90695-5} {\bibfield
  {journal} {\bibinfo  {journal} {Physics Letters A}\ }\textbf {\bibinfo
  {volume} {37}},\ \bibinfo {pages} {333} (\bibinfo {year} {1971})}\BibitemShut
  {NoStop}%
\bibitem [{\citenamefont {Shirane}\ \emph {et~al.}(1963)\citenamefont
  {Shirane}, \citenamefont {Chen}, \citenamefont {Flinn},\ and\ \citenamefont
  {Nathans}}]{Shirane1963}%
  \BibitemOpen
  \bibfield  {author} {\bibinfo {author} {\bibfnamefont {G.}~\bibnamefont
  {Shirane}}, \bibinfo {author} {\bibfnamefont {C.~W.}\ \bibnamefont {Chen}},
  \bibinfo {author} {\bibfnamefont {P.~A.}\ \bibnamefont {Flinn}},\ and\
  \bibinfo {author} {\bibfnamefont {R.}~\bibnamefont {Nathans}},\ }\bibfield
  {title} {\bibinfo {title} {{Hyperfine Fields and Magnetic Moments in the
  Fe–Rh System}},\ }\href {https://doi.org/10.1063/1.1729362} {\bibfield
  {journal} {\bibinfo  {journal} {Journal of Applied Physics}\ }\textbf
  {\bibinfo {volume} {34}},\ \bibinfo {pages} {1044} (\bibinfo {year}
  {1963})}\BibitemShut {NoStop}%
\bibitem [{\citenamefont {Maat}\ \emph {et~al.}(2005)\citenamefont {Maat},
  \citenamefont {Thiele},\ and\ \citenamefont {Fullerton}}]{Maat2005}%
  \BibitemOpen
  \bibfield  {author} {\bibinfo {author} {\bibfnamefont {S.}~\bibnamefont
  {Maat}}, \bibinfo {author} {\bibfnamefont {J.-U.}\ \bibnamefont {Thiele}},\
  and\ \bibinfo {author} {\bibfnamefont {E.~E.}\ \bibnamefont {Fullerton}},\
  }\bibfield  {title} {\bibinfo {title} {{Temperature and field hysteresis of
  the antiferromagnetic-to-ferromagnetic phase transition in epitaxial FeRh
  films}},\ }\href {https://doi.org/10.1103/PhysRevB.72.214432} {\bibfield
  {journal} {\bibinfo  {journal} {Phys. Rev. B}\ }\textbf {\bibinfo {volume}
  {72}},\ \bibinfo {pages} {214432} (\bibinfo {year} {2005})}\BibitemShut
  {NoStop}%
\bibitem [{\citenamefont {Baldasseroni}\ \emph {et~al.}(2012)\citenamefont
  {Baldasseroni}, \citenamefont {Bordel}, \citenamefont {Gray}, \citenamefont
  {Kaiser}, \citenamefont {Kronast}, \citenamefont {Herrero-Albillos},
  \citenamefont {Schneider}, \citenamefont {Fadley},\ and\ \citenamefont
  {Hellman}}]{Baldasseroni2012}%
  \BibitemOpen
  \bibfield  {author} {\bibinfo {author} {\bibfnamefont {C.}~\bibnamefont
  {Baldasseroni}}, \bibinfo {author} {\bibfnamefont {C.}~\bibnamefont
  {Bordel}}, \bibinfo {author} {\bibfnamefont {A.~X.}\ \bibnamefont {Gray}},
  \bibinfo {author} {\bibfnamefont {A.~M.}\ \bibnamefont {Kaiser}}, \bibinfo
  {author} {\bibfnamefont {F.}~\bibnamefont {Kronast}}, \bibinfo {author}
  {\bibfnamefont {J.}~\bibnamefont {Herrero-Albillos}}, \bibinfo {author}
  {\bibfnamefont {C.~M.}\ \bibnamefont {Schneider}}, \bibinfo {author}
  {\bibfnamefont {C.~S.}\ \bibnamefont {Fadley}},\ and\ \bibinfo {author}
  {\bibfnamefont {F.}~\bibnamefont {Hellman}},\ }\bibfield  {title} {\bibinfo
  {title} {{Temperature-driven nucleation of ferromagnetic domains in FeRh thin
  films}},\ }\href {https://doi.org/10.1063/1.4730957} {\bibfield  {journal}
  {\bibinfo  {journal} {Applied Physics Letters}\ }\textbf {\bibinfo {volume}
  {100}},\ \bibinfo {pages} {262401} (\bibinfo {year} {2012})}\BibitemShut
  {NoStop}%
\bibitem [{\citenamefont {Uhl{\'i}{\v{r}}}\ \emph {et~al.}(2016)\citenamefont
  {Uhl{\'i}{\v{r}}}, \citenamefont {Arregi},\ and\ \citenamefont
  {Fullerton}}]{Uhlíř2016}%
  \BibitemOpen
  \bibfield  {author} {\bibinfo {author} {\bibfnamefont {V.}~\bibnamefont
  {Uhl{\'i}{\v{r}}}}, \bibinfo {author} {\bibfnamefont {J.~A.}\ \bibnamefont
  {Arregi}},\ and\ \bibinfo {author} {\bibfnamefont {E.~E.}\ \bibnamefont
  {Fullerton}},\ }\bibfield  {title} {\bibinfo {title} {{Colossal magnetic
  phase transition asymmetry in mesoscale FeRh stripes}},\ }\href
  {https://doi.org/10.1038/ncomms13113} {\bibfield  {journal} {\bibinfo
  {journal} {Nature Communications}\ }\textbf {\bibinfo {volume} {7}},\
  \bibinfo {pages} {13113} (\bibinfo {year} {2016})}\BibitemShut {NoStop}%
\bibitem [{\citenamefont {Keavney}\ \emph {et~al.}(2018)\citenamefont
  {Keavney}, \citenamefont {Choi}, \citenamefont {Holt}, \citenamefont
  {Uhl{\'i}{\v{r}}}, \citenamefont {Arena}, \citenamefont {Fullerton},
  \citenamefont {Ryan},\ and\ \citenamefont {Kim}}]{Keavney2018}%
  \BibitemOpen
  \bibfield  {author} {\bibinfo {author} {\bibfnamefont {D.~J.}\ \bibnamefont
  {Keavney}}, \bibinfo {author} {\bibfnamefont {Y.}~\bibnamefont {Choi}},
  \bibinfo {author} {\bibfnamefont {M.~V.}\ \bibnamefont {Holt}}, \bibinfo
  {author} {\bibfnamefont {V.}~\bibnamefont {Uhl{\'i}{\v{r}}}}, \bibinfo
  {author} {\bibfnamefont {D.}~\bibnamefont {Arena}}, \bibinfo {author}
  {\bibfnamefont {E.~E.}\ \bibnamefont {Fullerton}}, \bibinfo {author}
  {\bibfnamefont {P.~J.}\ \bibnamefont {Ryan}},\ and\ \bibinfo {author}
  {\bibfnamefont {J.-W.}\ \bibnamefont {Kim}},\ }\bibfield  {title} {\bibinfo
  {title} {{Phase Coexistence and Kinetic Arrest in the Magnetostructural
  Transition of the Ordered Alloy FeRh}},\ }\href
  {https://doi.org/10.1038/s41598-018-20101-0} {\bibfield  {journal} {\bibinfo
  {journal} {Scientific Reports}\ }\textbf {\bibinfo {volume} {8}},\ \bibinfo
  {pages} {1778} (\bibinfo {year} {2018})}\BibitemShut {NoStop}%
\bibitem [{\citenamefont {Blumenschein}\ \emph {et~al.}(2022)\citenamefont
  {Blumenschein}, \citenamefont {Stephen}, \citenamefont {Cress}, \citenamefont
  {LaGasse}, \citenamefont {Hanbicki}, \citenamefont {Bennett},\ and\
  \citenamefont {Friedman}}]{Blumenschein2022}%
  \BibitemOpen
  \bibfield  {author} {\bibinfo {author} {\bibfnamefont {N.~A.}\ \bibnamefont
  {Blumenschein}}, \bibinfo {author} {\bibfnamefont {G.~M.}\ \bibnamefont
  {Stephen}}, \bibinfo {author} {\bibfnamefont {C.~D.}\ \bibnamefont {Cress}},
  \bibinfo {author} {\bibfnamefont {S.~W.}\ \bibnamefont {LaGasse}}, \bibinfo
  {author} {\bibfnamefont {A.~T.}\ \bibnamefont {Hanbicki}}, \bibinfo {author}
  {\bibfnamefont {S.~P.}\ \bibnamefont {Bennett}},\ and\ \bibinfo {author}
  {\bibfnamefont {A.~L.}\ \bibnamefont {Friedman}},\ }\bibfield  {title}
  {\bibinfo {title} {{High-speed metamagnetic switching of FeRh through Joule
  heating}},\ }\href {https://doi.org/10.1038/s41598-022-26587-z} {\bibfield
  {journal} {\bibinfo  {journal} {Scientific Reports}\ }\textbf {\bibinfo
  {volume} {12}},\ \bibinfo {pages} {22061} (\bibinfo {year}
  {2022})}\BibitemShut {NoStop}%
\bibitem [{\citenamefont {Lewis}\ \emph {et~al.}(2016)\citenamefont {Lewis},
  \citenamefont {Marrows},\ and\ \citenamefont {Langridge}}]{Lewis2016}%
  \BibitemOpen
  \bibfield  {author} {\bibinfo {author} {\bibfnamefont {L.~H.}\ \bibnamefont
  {Lewis}}, \bibinfo {author} {\bibfnamefont {C.~H.}\ \bibnamefont {Marrows}},\
  and\ \bibinfo {author} {\bibfnamefont {S.}~\bibnamefont {Langridge}},\
  }\bibfield  {title} {\bibinfo {title} {{Coupled magnetic, structural, and
  electronic phase transitions in FeRh}},\ }\href
  {https://doi.org/10.1088/0022-3727/49/32/323002} {\bibfield  {journal}
  {\bibinfo  {journal} {Journal of Physics D: Applied Physics}\ }\textbf
  {\bibinfo {volume} {49}},\ \bibinfo {pages} {323002} (\bibinfo {year}
  {2016})}\BibitemShut {NoStop}%
\bibitem [{\citenamefont {Thiele}\ \emph {et~al.}(2004)\citenamefont {Thiele},
  \citenamefont {Buess},\ and\ \citenamefont {Back}}]{Thiele04}%
  \BibitemOpen
  \bibfield  {author} {\bibinfo {author} {\bibfnamefont {J.-U.}\ \bibnamefont
  {Thiele}}, \bibinfo {author} {\bibfnamefont {M.}~\bibnamefont {Buess}},\ and\
  \bibinfo {author} {\bibfnamefont {C.~H.}\ \bibnamefont {Back}},\ }\bibfield
  {title} {\bibinfo {title} {{Spin dynamics of the
  antiferromagnetic-to-ferromagnetic phase transition in FeRh on a
  sub-picosecond time scale}},\ }\href {https://doi.org/10.1063/1.1799244}
  {\bibfield  {journal} {\bibinfo  {journal} {Applied Physics Letters}\
  }\textbf {\bibinfo {volume} {85}},\ \bibinfo {pages} {2857} (\bibinfo {year}
  {2004})}\BibitemShut {NoStop}%
\bibitem [{\citenamefont {Ju}\ \emph {et~al.}(2004)\citenamefont {Ju},
  \citenamefont {Hohlfeld}, \citenamefont {Bergman}, \citenamefont {van~de
  Veerdonk}, \citenamefont {Mryasov}, \citenamefont {Kim}, \citenamefont {Wu},
  \citenamefont {Weller},\ and\ \citenamefont {Koopmans}}]{JuPRL2004}%
  \BibitemOpen
  \bibfield  {author} {\bibinfo {author} {\bibfnamefont {G.}~\bibnamefont
  {Ju}}, \bibinfo {author} {\bibfnamefont {J.}~\bibnamefont {Hohlfeld}},
  \bibinfo {author} {\bibfnamefont {B.}~\bibnamefont {Bergman}}, \bibinfo
  {author} {\bibfnamefont {R.~J.~M.}\ \bibnamefont {van~de Veerdonk}}, \bibinfo
  {author} {\bibfnamefont {O.~N.}\ \bibnamefont {Mryasov}}, \bibinfo {author}
  {\bibfnamefont {J.-Y.}\ \bibnamefont {Kim}}, \bibinfo {author} {\bibfnamefont
  {X.}~\bibnamefont {Wu}}, \bibinfo {author} {\bibfnamefont {D.}~\bibnamefont
  {Weller}},\ and\ \bibinfo {author} {\bibfnamefont {B.}~\bibnamefont
  {Koopmans}},\ }\bibfield  {title} {\bibinfo {title} {{Ultrafast Generation of
  Ferromagnetic Order via a Laser-Induced Phase Transformation in FeRh Thin
  Films}},\ }\href {https://doi.org/10.1103/PhysRevLett.93.197403} {\bibfield
  {journal} {\bibinfo  {journal} {Phys. Rev. Lett.}\ }\textbf {\bibinfo
  {volume} {93}},\ \bibinfo {pages} {197403} (\bibinfo {year}
  {2004})}\BibitemShut {NoStop}%
\bibitem [{\citenamefont {Bergman}\ \emph {et~al.}(2006)\citenamefont
  {Bergman}, \citenamefont {Ju}, \citenamefont {Hohlfeld}, \citenamefont
  {van~de Veerdonk}, \citenamefont {Kim}, \citenamefont {Wu}, \citenamefont
  {Weller},\ and\ \citenamefont {Koopmans}}]{Bergman2006}%
  \BibitemOpen
  \bibfield  {author} {\bibinfo {author} {\bibfnamefont {B.}~\bibnamefont
  {Bergman}}, \bibinfo {author} {\bibfnamefont {G.}~\bibnamefont {Ju}},
  \bibinfo {author} {\bibfnamefont {J.}~\bibnamefont {Hohlfeld}}, \bibinfo
  {author} {\bibfnamefont {R.~J.~M.}\ \bibnamefont {van~de Veerdonk}}, \bibinfo
  {author} {\bibfnamefont {J.-Y.}\ \bibnamefont {Kim}}, \bibinfo {author}
  {\bibfnamefont {X.}~\bibnamefont {Wu}}, \bibinfo {author} {\bibfnamefont
  {D.}~\bibnamefont {Weller}},\ and\ \bibinfo {author} {\bibfnamefont
  {B.}~\bibnamefont {Koopmans}},\ }\bibfield  {title} {\bibinfo {title}
  {{Identifying growth mechanisms for laser-induced magnetization in FeRh}},\
  }\href {https://doi.org/10.1103/PhysRevB.73.060407} {\bibfield  {journal}
  {\bibinfo  {journal} {Phys. Rev. B}\ }\textbf {\bibinfo {volume} {73}},\
  \bibinfo {pages} {060407} (\bibinfo {year} {2006})}\BibitemShut {NoStop}%
\bibitem [{\citenamefont {Radu}\ \emph {et~al.}(2010)\citenamefont {Radu},
  \citenamefont {Stamm}, \citenamefont {Pontius}, \citenamefont {Kachel},
  \citenamefont {Ramm}, \citenamefont {Thiele}, \citenamefont {D\"urr},\ and\
  \citenamefont {Back}}]{Radu2010}%
  \BibitemOpen
  \bibfield  {author} {\bibinfo {author} {\bibfnamefont {I.}~\bibnamefont
  {Radu}}, \bibinfo {author} {\bibfnamefont {C.}~\bibnamefont {Stamm}},
  \bibinfo {author} {\bibfnamefont {N.}~\bibnamefont {Pontius}}, \bibinfo
  {author} {\bibfnamefont {T.}~\bibnamefont {Kachel}}, \bibinfo {author}
  {\bibfnamefont {P.}~\bibnamefont {Ramm}}, \bibinfo {author} {\bibfnamefont
  {J.-U.}\ \bibnamefont {Thiele}}, \bibinfo {author} {\bibfnamefont {H.~A.}\
  \bibnamefont {D\"urr}},\ and\ \bibinfo {author} {\bibfnamefont {C.~H.}\
  \bibnamefont {Back}},\ }\bibfield  {title} {\bibinfo {title} {{Laser-induced
  generation and quenching of magnetization on FeRh studied with time-resolved
  x-ray magnetic circular dichroism}},\ }\href
  {https://doi.org/10.1103/PhysRevB.81.104415} {\bibfield  {journal} {\bibinfo
  {journal} {Phys. Rev. B}\ }\textbf {\bibinfo {volume} {81}},\ \bibinfo
  {pages} {104415} (\bibinfo {year} {2010})}\BibitemShut {NoStop}%
\bibitem [{\citenamefont {Kirilyuk}\ \emph {et~al.}(2010)\citenamefont
  {Kirilyuk}, \citenamefont {Kimel},\ and\ \citenamefont
  {Rasing}}]{Kirilyuk2010}%
  \BibitemOpen
  \bibfield  {author} {\bibinfo {author} {\bibfnamefont {A.}~\bibnamefont
  {Kirilyuk}}, \bibinfo {author} {\bibfnamefont {A.~V.}\ \bibnamefont
  {Kimel}},\ and\ \bibinfo {author} {\bibfnamefont {T.}~\bibnamefont
  {Rasing}},\ }\bibfield  {title} {\bibinfo {title} {Ultrafast optical
  manipulation of magnetic order},\ }\href
  {https://doi.org/10.1103/RevModPhys.82.2731} {\bibfield  {journal} {\bibinfo
  {journal} {Rev. Mod. Phys.}\ }\textbf {\bibinfo {volume} {82}},\ \bibinfo
  {pages} {2731} (\bibinfo {year} {2010})}\BibitemShut {NoStop}%
\bibitem [{\citenamefont {Mariager}\ \emph {et~al.}(2012)\citenamefont
  {Mariager}, \citenamefont {Pressacco}, \citenamefont {Ingold}, \citenamefont
  {Caviezel}, \citenamefont {M\"ohr-Vorobeva}, \citenamefont {Beaud},
  \citenamefont {Johnson}, \citenamefont {Milne}, \citenamefont {Mancini},
  \citenamefont {Moyerman}, \citenamefont {Fullerton}, \citenamefont
  {Feidenhans'l}, \citenamefont {Back},\ and\ \citenamefont
  {Quitmann}}]{Mariager2012}%
  \BibitemOpen
  \bibfield  {author} {\bibinfo {author} {\bibfnamefont {S.~O.}\ \bibnamefont
  {Mariager}}, \bibinfo {author} {\bibfnamefont {F.}~\bibnamefont {Pressacco}},
  \bibinfo {author} {\bibfnamefont {G.}~\bibnamefont {Ingold}}, \bibinfo
  {author} {\bibfnamefont {A.}~\bibnamefont {Caviezel}}, \bibinfo {author}
  {\bibfnamefont {E.}~\bibnamefont {M\"ohr-Vorobeva}}, \bibinfo {author}
  {\bibfnamefont {P.}~\bibnamefont {Beaud}}, \bibinfo {author} {\bibfnamefont
  {S.~L.}\ \bibnamefont {Johnson}}, \bibinfo {author} {\bibfnamefont {C.~J.}\
  \bibnamefont {Milne}}, \bibinfo {author} {\bibfnamefont {E.}~\bibnamefont
  {Mancini}}, \bibinfo {author} {\bibfnamefont {S.}~\bibnamefont {Moyerman}},
  \bibinfo {author} {\bibfnamefont {E.~E.}\ \bibnamefont {Fullerton}}, \bibinfo
  {author} {\bibfnamefont {R.}~\bibnamefont {Feidenhans'l}}, \bibinfo {author}
  {\bibfnamefont {C.~H.}\ \bibnamefont {Back}},\ and\ \bibinfo {author}
  {\bibfnamefont {C.}~\bibnamefont {Quitmann}},\ }\bibfield  {title} {\bibinfo
  {title} {{Structural and Magnetic Dynamics of a Laser Induced Phase
  Transition in FeRh}},\ }\href
  {https://doi.org/10.1103/PhysRevLett.108.087201} {\bibfield  {journal}
  {\bibinfo  {journal} {Phys. Rev. Lett.}\ }\textbf {\bibinfo {volume} {108}},\
  \bibinfo {pages} {087201} (\bibinfo {year} {2012})}\BibitemShut {NoStop}%
\bibitem [{\citenamefont {Quirin}\ \emph {et~al.}(2012)\citenamefont {Quirin},
  \citenamefont {Vattilana}, \citenamefont {Shymanovich}, \citenamefont
  {El-Kamhawy}, \citenamefont {Tarasevitch}, \citenamefont {Hohlfeld},
  \citenamefont {von~der Linde},\ and\ \citenamefont
  {Sokolowski-Tinten}}]{Quirin2012}%
  \BibitemOpen
  \bibfield  {author} {\bibinfo {author} {\bibfnamefont {F.}~\bibnamefont
  {Quirin}}, \bibinfo {author} {\bibfnamefont {M.}~\bibnamefont {Vattilana}},
  \bibinfo {author} {\bibfnamefont {U.}~\bibnamefont {Shymanovich}}, \bibinfo
  {author} {\bibfnamefont {A.-E.}\ \bibnamefont {El-Kamhawy}}, \bibinfo
  {author} {\bibfnamefont {A.}~\bibnamefont {Tarasevitch}}, \bibinfo {author}
  {\bibfnamefont {J.}~\bibnamefont {Hohlfeld}}, \bibinfo {author}
  {\bibfnamefont {D.}~\bibnamefont {von~der Linde}},\ and\ \bibinfo {author}
  {\bibfnamefont {K.}~\bibnamefont {Sokolowski-Tinten}},\ }\bibfield  {title}
  {\bibinfo {title} {{Structural dynamics in FeRh during a laser-induced
  metamagnetic phase transition}},\ }\href
  {https://doi.org/10.1103/PhysRevB.85.020103} {\bibfield  {journal} {\bibinfo
  {journal} {Phys. Rev. B}\ }\textbf {\bibinfo {volume} {85}},\ \bibinfo
  {pages} {020103} (\bibinfo {year} {2012})}\BibitemShut {NoStop}%
\bibitem [{\citenamefont {{\"U}nal}\ \emph {et~al.}(2017)\citenamefont
  {{\"U}nal}, \citenamefont {Parabas}, \citenamefont {Arora}, \citenamefont
  {Ehrler}, \citenamefont {Barton}, \citenamefont {Valencia}, \citenamefont
  {Bali}, \citenamefont {Thomson}, \citenamefont {Yildiz},\ and\ \citenamefont
  {Kronast}}]{Uenal2017}%
  \BibitemOpen
  \bibfield  {author} {\bibinfo {author} {\bibfnamefont {A.}~\bibnamefont
  {{\"U}nal}}, \bibinfo {author} {\bibfnamefont {A.}~\bibnamefont {Parabas}},
  \bibinfo {author} {\bibfnamefont {A.}~\bibnamefont {Arora}}, \bibinfo
  {author} {\bibfnamefont {J.}~\bibnamefont {Ehrler}}, \bibinfo {author}
  {\bibfnamefont {C.}~\bibnamefont {Barton}}, \bibinfo {author} {\bibfnamefont
  {S.}~\bibnamefont {Valencia}}, \bibinfo {author} {\bibfnamefont
  {R.}~\bibnamefont {Bali}}, \bibinfo {author} {\bibfnamefont {T.}~\bibnamefont
  {Thomson}}, \bibinfo {author} {\bibfnamefont {F.}~\bibnamefont {Yildiz}},\
  and\ \bibinfo {author} {\bibfnamefont {F.}~\bibnamefont {Kronast}},\
  }\bibfield  {title} {\bibinfo {title} {{Laser-driven formation of transient
  local ferromagnetism in FeRh thin films}},\ }\href@noop {} {\bibfield
  {journal} {\bibinfo  {journal} {Ultramicroscopy}\ }\textbf {\bibinfo {volume}
  {183}},\ \bibinfo {pages} {104} (\bibinfo {year} {2017})}\BibitemShut
  {NoStop}%
\bibitem [{\citenamefont {Pressacco}\ \emph {et~al.}(2018)\citenamefont
  {Pressacco}, \citenamefont {Uhlíř}, \citenamefont {Gatti}, \citenamefont
  {Nicolaou}, \citenamefont {Bendounan}, \citenamefont {Arregi}, \citenamefont
  {Patel}, \citenamefont {Fullerton}, \citenamefont {Krizmancic},\ and\
  \citenamefont {Sirotti}}]{Pressacco2018}%
  \BibitemOpen
  \bibfield  {author} {\bibinfo {author} {\bibfnamefont {F.}~\bibnamefont
  {Pressacco}}, \bibinfo {author} {\bibfnamefont {V.}~\bibnamefont {Uhlíř}},
  \bibinfo {author} {\bibfnamefont {M.}~\bibnamefont {Gatti}}, \bibinfo
  {author} {\bibfnamefont {A.}~\bibnamefont {Nicolaou}}, \bibinfo {author}
  {\bibfnamefont {A.}~\bibnamefont {Bendounan}}, \bibinfo {author}
  {\bibfnamefont {J.~A.}\ \bibnamefont {Arregi}}, \bibinfo {author}
  {\bibfnamefont {S.~K.~K.}\ \bibnamefont {Patel}}, \bibinfo {author}
  {\bibfnamefont {E.~E.}\ \bibnamefont {Fullerton}}, \bibinfo {author}
  {\bibfnamefont {D.}~\bibnamefont {Krizmancic}},\ and\ \bibinfo {author}
  {\bibfnamefont {F.}~\bibnamefont {Sirotti}},\ }\bibfield  {title} {\bibinfo
  {title} {{Laser induced phase transition in epitaxial FeRh layers studied by
  pump-probe valence band photoemission}},\ }\href
  {https://doi.org/10.1063/1.5027809} {\bibfield  {journal} {\bibinfo
  {journal} {Structural Dynamics}\ }\textbf {\bibinfo {volume} {5}},\ \bibinfo
  {pages} {034501} (\bibinfo {year} {2018})}\BibitemShut {NoStop}%
\bibitem [{\citenamefont {Pressacco}\ \emph {et~al.}(2021)\citenamefont
  {Pressacco}, \citenamefont {Sangalli}, \citenamefont {Uhl{\'i}{\v{r}}},
  \citenamefont {Kutnyakhov}, \citenamefont {Arregi}, \citenamefont
  {Agustsson}, \citenamefont {Brenner}, \citenamefont {Redlin}, \citenamefont
  {Heber}, \citenamefont {Vasilyev}, \citenamefont {Demsar}, \citenamefont
  {Sch{\"o}nhense}, \citenamefont {Gatti}, \citenamefont {Marini},
  \citenamefont {Wurth},\ and\ \citenamefont {Sirotti}}]{Pressacco2021}%
  \BibitemOpen
  \bibfield  {author} {\bibinfo {author} {\bibfnamefont {F.}~\bibnamefont
  {Pressacco}}, \bibinfo {author} {\bibfnamefont {D.}~\bibnamefont {Sangalli}},
  \bibinfo {author} {\bibfnamefont {V.}~\bibnamefont {Uhl{\'i}{\v{r}}}},
  \bibinfo {author} {\bibfnamefont {D.}~\bibnamefont {Kutnyakhov}}, \bibinfo
  {author} {\bibfnamefont {J.~A.}\ \bibnamefont {Arregi}}, \bibinfo {author}
  {\bibfnamefont {S.~Y.}\ \bibnamefont {Agustsson}}, \bibinfo {author}
  {\bibfnamefont {G.}~\bibnamefont {Brenner}}, \bibinfo {author} {\bibfnamefont
  {H.}~\bibnamefont {Redlin}}, \bibinfo {author} {\bibfnamefont
  {M.}~\bibnamefont {Heber}}, \bibinfo {author} {\bibfnamefont
  {D.}~\bibnamefont {Vasilyev}}, \bibinfo {author} {\bibfnamefont
  {J.}~\bibnamefont {Demsar}}, \bibinfo {author} {\bibfnamefont
  {G.}~\bibnamefont {Sch{\"o}nhense}}, \bibinfo {author} {\bibfnamefont
  {M.}~\bibnamefont {Gatti}}, \bibinfo {author} {\bibfnamefont
  {A.}~\bibnamefont {Marini}}, \bibinfo {author} {\bibfnamefont
  {W.}~\bibnamefont {Wurth}},\ and\ \bibinfo {author} {\bibfnamefont
  {F.}~\bibnamefont {Sirotti}},\ }\bibfield  {title} {\bibinfo {title}
  {{Subpicosecond metamagnetic phase transition in FeRh driven by
  non-equilibrium electron dynamics}},\ }\href
  {https://doi.org/10.1038/s41467-021-25347-3} {\bibfield  {journal} {\bibinfo
  {journal} {Nature Communications}\ }\textbf {\bibinfo {volume} {12}},\
  \bibinfo {pages} {5088} (\bibinfo {year} {2021})}\BibitemShut {NoStop}%
\bibitem [{\citenamefont {Li}\ \emph {et~al.}(2022)\citenamefont {Li},
  \citenamefont {Medapalli}, \citenamefont {Mentink}, \citenamefont
  {Mikhaylovskiy}, \citenamefont {Blank}, \citenamefont {Patel}, \citenamefont
  {Zvezdin}, \citenamefont {Rasing}, \citenamefont {Fullerton},\ and\
  \citenamefont {Kimel}}]{Li2022}%
  \BibitemOpen
  \bibfield  {author} {\bibinfo {author} {\bibfnamefont {G.}~\bibnamefont
  {Li}}, \bibinfo {author} {\bibfnamefont {R.}~\bibnamefont {Medapalli}},
  \bibinfo {author} {\bibfnamefont {J.~H.}\ \bibnamefont {Mentink}}, \bibinfo
  {author} {\bibfnamefont {R.~V.}\ \bibnamefont {Mikhaylovskiy}}, \bibinfo
  {author} {\bibfnamefont {T.~G.~H.}\ \bibnamefont {Blank}}, \bibinfo {author}
  {\bibfnamefont {S.~K.~K.}\ \bibnamefont {Patel}}, \bibinfo {author}
  {\bibfnamefont {A.~K.}\ \bibnamefont {Zvezdin}}, \bibinfo {author}
  {\bibfnamefont {T.}~\bibnamefont {Rasing}}, \bibinfo {author} {\bibfnamefont
  {E.~E.}\ \bibnamefont {Fullerton}},\ and\ \bibinfo {author} {\bibfnamefont
  {A.~V.}\ \bibnamefont {Kimel}},\ }\bibfield  {title} {\bibinfo {title}
  {{Ultrafast kinetics of the antiferromagnetic-ferromagnetic phase transition
  in FeRh}},\ }\href {https://doi.org/10.1038/s41467-022-30591-2} {\bibfield
  {journal} {\bibinfo  {journal} {Nature Communications}\ }\textbf {\bibinfo
  {volume} {13}},\ \bibinfo {pages} {2998} (\bibinfo {year}
  {2022})}\BibitemShut {NoStop}%
\bibitem [{\citenamefont {Grimes}\ \emph {et~al.}(2022)\citenamefont {Grimes},
  \citenamefont {Ueda}, \citenamefont {Ozerov}, \citenamefont {Pressacco},
  \citenamefont {Parchenko}, \citenamefont {Apseros}, \citenamefont {Scholz},
  \citenamefont {Kubota}, \citenamefont {Togashi}, \citenamefont {Tanaka},
  \citenamefont {Heyderman}, \citenamefont {Thomson},\ and\ \citenamefont
  {Scagnoli}}]{Grimes2022}%
  \BibitemOpen
  \bibfield  {author} {\bibinfo {author} {\bibfnamefont {M.}~\bibnamefont
  {Grimes}}, \bibinfo {author} {\bibfnamefont {H.}~\bibnamefont {Ueda}},
  \bibinfo {author} {\bibfnamefont {D.}~\bibnamefont {Ozerov}}, \bibinfo
  {author} {\bibfnamefont {F.}~\bibnamefont {Pressacco}}, \bibinfo {author}
  {\bibfnamefont {S.}~\bibnamefont {Parchenko}}, \bibinfo {author}
  {\bibfnamefont {A.}~\bibnamefont {Apseros}}, \bibinfo {author} {\bibfnamefont
  {M.}~\bibnamefont {Scholz}}, \bibinfo {author} {\bibfnamefont
  {Y.}~\bibnamefont {Kubota}}, \bibinfo {author} {\bibfnamefont
  {T.}~\bibnamefont {Togashi}}, \bibinfo {author} {\bibfnamefont
  {Y.}~\bibnamefont {Tanaka}}, \bibinfo {author} {\bibfnamefont
  {L.}~\bibnamefont {Heyderman}}, \bibinfo {author} {\bibfnamefont
  {T.}~\bibnamefont {Thomson}},\ and\ \bibinfo {author} {\bibfnamefont
  {V.}~\bibnamefont {Scagnoli}},\ }\bibfield  {title} {\bibinfo {title}
  {{Determination of sub-ps lattice dynamics in FeRh thin films}},\ }\href
  {https://doi.org/10.1038/s41598-022-12602-w} {\bibfield  {journal} {\bibinfo
  {journal} {Scientific Reports}\ }\textbf {\bibinfo {volume} {12}},\ \bibinfo
  {pages} {8584} (\bibinfo {year} {2022})}\BibitemShut {NoStop}%
\bibitem [{\citenamefont {Kang}\ \emph {et~al.}(2023)\citenamefont {Kang},
  \citenamefont {Omura}, \citenamefont {Yesudas}, \citenamefont {Lee},
  \citenamefont {Lee}, \citenamefont {Lee}, \citenamefont {Taniyama},\ and\
  \citenamefont {Choi}}]{Kang2023}%
  \BibitemOpen
  \bibfield  {author} {\bibinfo {author} {\bibfnamefont {K.}~\bibnamefont
  {Kang}}, \bibinfo {author} {\bibfnamefont {H.}~\bibnamefont {Omura}},
  \bibinfo {author} {\bibfnamefont {D.}~\bibnamefont {Yesudas}}, \bibinfo
  {author} {\bibfnamefont {O.}~\bibnamefont {Lee}}, \bibinfo {author}
  {\bibfnamefont {K.-J.}\ \bibnamefont {Lee}}, \bibinfo {author} {\bibfnamefont
  {H.-W.}\ \bibnamefont {Lee}}, \bibinfo {author} {\bibfnamefont
  {T.}~\bibnamefont {Taniyama}},\ and\ \bibinfo {author} {\bibfnamefont
  {G.-M.}\ \bibnamefont {Choi}},\ }\bibfield  {title} {\bibinfo {title} {{Spin
  current driven by ultrafast magnetization of FeRh}},\ }\href
  {https://doi.org/10.1038/s41467-023-39103-2} {\bibfield  {journal} {\bibinfo
  {journal} {Nature Communications}\ }\textbf {\bibinfo {volume} {14}},\
  \bibinfo {pages} {3619} (\bibinfo {year} {2023})}\BibitemShut {NoStop}%
\bibitem [{\citenamefont {Kimel}\ \emph {et~al.}(2004)\citenamefont {Kimel},
  \citenamefont {Kirilyuk}, \citenamefont {Tsvetkov}, \citenamefont {Pisarev},\
  and\ \citenamefont {Rasing}}]{Kimel2004}%
  \BibitemOpen
  \bibfield  {author} {\bibinfo {author} {\bibfnamefont {A.~V.}\ \bibnamefont
  {Kimel}}, \bibinfo {author} {\bibfnamefont {A.}~\bibnamefont {Kirilyuk}},
  \bibinfo {author} {\bibfnamefont {A.}~\bibnamefont {Tsvetkov}}, \bibinfo
  {author} {\bibfnamefont {R.~V.}\ \bibnamefont {Pisarev}},\ and\ \bibinfo
  {author} {\bibfnamefont {T.}~\bibnamefont {Rasing}},\ }\bibfield  {title}
  {\bibinfo {title} {{Laser-induced ultrafast spin reorientation in the
  antiferromagnet TmFeO3}},\ }\href {https://doi.org/10.1038/nature02659}
  {\bibfield  {journal} {\bibinfo  {journal} {Nature}\ }\textbf {\bibinfo
  {volume} {429}},\ \bibinfo {pages} {850} (\bibinfo {year}
  {2004})}\BibitemShut {NoStop}%
\bibitem [{\citenamefont {Kanda}\ \emph {et~al.}(2011)\citenamefont {Kanda},
  \citenamefont {Higuchi}, \citenamefont {Shimizu}, \citenamefont {Konishi},
  \citenamefont {Yoshioka},\ and\ \citenamefont {Kuwata-Gonokami}}]{Kanda2011}%
  \BibitemOpen
  \bibfield  {author} {\bibinfo {author} {\bibfnamefont {N.}~\bibnamefont
  {Kanda}}, \bibinfo {author} {\bibfnamefont {T.}~\bibnamefont {Higuchi}},
  \bibinfo {author} {\bibfnamefont {H.}~\bibnamefont {Shimizu}}, \bibinfo
  {author} {\bibfnamefont {K.}~\bibnamefont {Konishi}}, \bibinfo {author}
  {\bibfnamefont {K.}~\bibnamefont {Yoshioka}},\ and\ \bibinfo {author}
  {\bibfnamefont {M.}~\bibnamefont {Kuwata-Gonokami}},\ }\bibfield  {title}
  {\bibinfo {title} {The vectorial control of magnetization by light},\ }\href
  {https://doi.org/10.1038/ncomms1366} {\bibfield  {journal} {\bibinfo
  {journal} {Nature Communications}\ }\textbf {\bibinfo {volume} {2}},\
  \bibinfo {pages} {362} (\bibinfo {year} {2011})}\BibitemShut {NoStop}%
\bibitem [{\citenamefont {Bordel}\ \emph {et~al.}(2012)\citenamefont {Bordel},
  \citenamefont {Juraszek}, \citenamefont {Cooke}, \citenamefont
  {Baldasseroni}, \citenamefont {Mankovsky}, \citenamefont {Min\'ar},
  \citenamefont {Ebert}, \citenamefont {Moyerman}, \citenamefont {Fullerton},\
  and\ \citenamefont {Hellman}}]{Bordel2012}%
  \BibitemOpen
  \bibfield  {author} {\bibinfo {author} {\bibfnamefont {C.}~\bibnamefont
  {Bordel}}, \bibinfo {author} {\bibfnamefont {J.}~\bibnamefont {Juraszek}},
  \bibinfo {author} {\bibfnamefont {D.~W.}\ \bibnamefont {Cooke}}, \bibinfo
  {author} {\bibfnamefont {C.}~\bibnamefont {Baldasseroni}}, \bibinfo {author}
  {\bibfnamefont {S.}~\bibnamefont {Mankovsky}}, \bibinfo {author}
  {\bibfnamefont {J.}~\bibnamefont {Min\'ar}}, \bibinfo {author} {\bibfnamefont
  {H.}~\bibnamefont {Ebert}}, \bibinfo {author} {\bibfnamefont
  {S.}~\bibnamefont {Moyerman}}, \bibinfo {author} {\bibfnamefont {E.~E.}\
  \bibnamefont {Fullerton}},\ and\ \bibinfo {author} {\bibfnamefont
  {F.}~\bibnamefont {Hellman}},\ }\bibfield  {title} {\bibinfo {title} {{Fe
  Spin Reorientation across the Metamagnetic Transition in Strained FeRh Thin
  Films}},\ }\href {https://doi.org/10.1103/PhysRevLett.109.117201} {\bibfield
  {journal} {\bibinfo  {journal} {Phys. Rev. Lett.}\ }\textbf {\bibinfo
  {volume} {109}},\ \bibinfo {pages} {117201} (\bibinfo {year}
  {2012})}\BibitemShut {NoStop}%
\bibitem [{\citenamefont {Marti}\ \emph {et~al.}(2014)\citenamefont {Marti},
  \citenamefont {Fina}, \citenamefont {Frontera}, \citenamefont {Liu},
  \citenamefont {Wadley}, \citenamefont {He}, \citenamefont {Paull},
  \citenamefont {Clarkson}, \citenamefont {Kudrnovsk{\'y}}, \citenamefont
  {Turek}, \citenamefont {Kune{\v{s}}}, \citenamefont {Yi}, \citenamefont
  {Chu}, \citenamefont {Nelson}, \citenamefont {You}, \citenamefont {Arenholz},
  \citenamefont {Salahuddin}, \citenamefont {Fontcuberta}, \citenamefont
  {Jungwirth},\ and\ \citenamefont {Ramesh}}]{Marti2014}%
  \BibitemOpen
  \bibfield  {author} {\bibinfo {author} {\bibfnamefont {X.}~\bibnamefont
  {Marti}}, \bibinfo {author} {\bibfnamefont {I.}~\bibnamefont {Fina}},
  \bibinfo {author} {\bibfnamefont {C.}~\bibnamefont {Frontera}}, \bibinfo
  {author} {\bibfnamefont {J.}~\bibnamefont {Liu}}, \bibinfo {author}
  {\bibfnamefont {P.}~\bibnamefont {Wadley}}, \bibinfo {author} {\bibfnamefont
  {Q.}~\bibnamefont {He}}, \bibinfo {author} {\bibfnamefont {R.~J.}\
  \bibnamefont {Paull}}, \bibinfo {author} {\bibfnamefont {J.~D.}\ \bibnamefont
  {Clarkson}}, \bibinfo {author} {\bibfnamefont {J.}~\bibnamefont
  {Kudrnovsk{\'y}}}, \bibinfo {author} {\bibfnamefont {I.}~\bibnamefont
  {Turek}}, \bibinfo {author} {\bibfnamefont {J.}~\bibnamefont {Kune{\v{s}}}},
  \bibinfo {author} {\bibfnamefont {D.}~\bibnamefont {Yi}}, \bibinfo {author}
  {\bibfnamefont {J.-H.}\ \bibnamefont {Chu}}, \bibinfo {author} {\bibfnamefont
  {C.~T.}\ \bibnamefont {Nelson}}, \bibinfo {author} {\bibfnamefont
  {L.}~\bibnamefont {You}}, \bibinfo {author} {\bibfnamefont {E.}~\bibnamefont
  {Arenholz}}, \bibinfo {author} {\bibfnamefont {S.}~\bibnamefont
  {Salahuddin}}, \bibinfo {author} {\bibfnamefont {J.}~\bibnamefont
  {Fontcuberta}}, \bibinfo {author} {\bibfnamefont {T.}~\bibnamefont
  {Jungwirth}},\ and\ \bibinfo {author} {\bibfnamefont {R.}~\bibnamefont
  {Ramesh}},\ }\bibfield  {title} {\bibinfo {title} {Room-temperature
  antiferromagnetic memory resistor},\ }\href
  {https://doi.org/10.1038/nmat3861} {\bibfield  {journal} {\bibinfo  {journal}
  {Nature Materials}\ }\textbf {\bibinfo {volume} {13}},\ \bibinfo {pages}
  {367} (\bibinfo {year} {2014})}\BibitemShut {NoStop}%
\bibitem [{\citenamefont {Cherifi}\ \emph {et~al.}(2014)\citenamefont
  {Cherifi}, \citenamefont {Ivanovskaya}, \citenamefont {Phillips},
  \citenamefont {Zobelli}, \citenamefont {Infante}, \citenamefont {Jacquet},
  \citenamefont {Garcia}, \citenamefont {Fusil}, \citenamefont {Briddon},
  \citenamefont {Guiblin}, \citenamefont {Mougin}, \citenamefont {{\"U}nal},
  \citenamefont {Kronast}, \citenamefont {Valencia}, \citenamefont {Dkhil},
  \citenamefont {Barth{\'e}l{\'e}my},\ and\ \citenamefont
  {Bibes}}]{Cherifi2014}%
  \BibitemOpen
  \bibfield  {author} {\bibinfo {author} {\bibfnamefont {R.~O.}\ \bibnamefont
  {Cherifi}}, \bibinfo {author} {\bibfnamefont {V.}~\bibnamefont
  {Ivanovskaya}}, \bibinfo {author} {\bibfnamefont {L.~C.}\ \bibnamefont
  {Phillips}}, \bibinfo {author} {\bibfnamefont {A.}~\bibnamefont {Zobelli}},
  \bibinfo {author} {\bibfnamefont {I.~C.}\ \bibnamefont {Infante}}, \bibinfo
  {author} {\bibfnamefont {E.}~\bibnamefont {Jacquet}}, \bibinfo {author}
  {\bibfnamefont {V.}~\bibnamefont {Garcia}}, \bibinfo {author} {\bibfnamefont
  {S.}~\bibnamefont {Fusil}}, \bibinfo {author} {\bibfnamefont {P.~R.}\
  \bibnamefont {Briddon}}, \bibinfo {author} {\bibfnamefont {N.}~\bibnamefont
  {Guiblin}}, \bibinfo {author} {\bibfnamefont {A.}~\bibnamefont {Mougin}},
  \bibinfo {author} {\bibfnamefont {A.~A.}\ \bibnamefont {{\"U}nal}}, \bibinfo
  {author} {\bibfnamefont {F.}~\bibnamefont {Kronast}}, \bibinfo {author}
  {\bibfnamefont {S.}~\bibnamefont {Valencia}}, \bibinfo {author}
  {\bibfnamefont {B.}~\bibnamefont {Dkhil}}, \bibinfo {author} {\bibfnamefont
  {A.}~\bibnamefont {Barth{\'e}l{\'e}my}},\ and\ \bibinfo {author}
  {\bibfnamefont {M.}~\bibnamefont {Bibes}},\ }\bibfield  {title} {\bibinfo
  {title} {Electric-field control of magnetic order above room temperature},\
  }\href {https://doi.org/10.1038/nmat3870} {\bibfield  {journal} {\bibinfo
  {journal} {Nature Materials}\ }\textbf {\bibinfo {volume} {13}},\ \bibinfo
  {pages} {345} (\bibinfo {year} {2014})}\BibitemShut {NoStop}%
\bibitem [{\citenamefont {Jungwirth}\ \emph {et~al.}(2016)\citenamefont
  {Jungwirth}, \citenamefont {Marti}, \citenamefont {Wadley},\ and\
  \citenamefont {Wunderlich}}]{Jungwirth2016}%
  \BibitemOpen
  \bibfield  {author} {\bibinfo {author} {\bibfnamefont {T.}~\bibnamefont
  {Jungwirth}}, \bibinfo {author} {\bibfnamefont {X.}~\bibnamefont {Marti}},
  \bibinfo {author} {\bibfnamefont {P.}~\bibnamefont {Wadley}},\ and\ \bibinfo
  {author} {\bibfnamefont {J.}~\bibnamefont {Wunderlich}},\ }\bibfield  {title}
  {\bibinfo {title} {Antiferromagnetic spintronics},\ }\href
  {https://doi.org/10.1038/nnano.2016.18} {\bibfield  {journal} {\bibinfo
  {journal} {Nature Nanotechnology}\ }\textbf {\bibinfo {volume} {11}},\
  \bibinfo {pages} {231} (\bibinfo {year} {2016})}\BibitemShut {NoStop}%
\bibitem [{\citenamefont {N{\v{e}}mec}\ \emph {et~al.}(2018)\citenamefont
  {N{\v{e}}mec}, \citenamefont {Fiebig}, \citenamefont {Kampfrath},\ and\
  \citenamefont {Kimel}}]{Nemec2018}%
  \BibitemOpen
  \bibfield  {author} {\bibinfo {author} {\bibfnamefont {P.}~\bibnamefont
  {N{\v{e}}mec}}, \bibinfo {author} {\bibfnamefont {M.}~\bibnamefont {Fiebig}},
  \bibinfo {author} {\bibfnamefont {T.}~\bibnamefont {Kampfrath}},\ and\
  \bibinfo {author} {\bibfnamefont {A.~V.}\ \bibnamefont {Kimel}},\ }\bibfield
  {title} {\bibinfo {title} {Antiferromagnetic opto-spintronics},\ }\href
  {https://doi.org/10.1038/s41567-018-0051-x} {\bibfield  {journal} {\bibinfo
  {journal} {Nature Physics}\ }\textbf {\bibinfo {volume} {14}},\ \bibinfo
  {pages} {229} (\bibinfo {year} {2018})}\BibitemShut {NoStop}%
\bibitem [{\citenamefont {Wang}\ \emph {et~al.}(2020)\citenamefont {Wang},
  \citenamefont {Decker}, \citenamefont {Meier}, \citenamefont {Chen},
  \citenamefont {Song}, \citenamefont {Gr{\"u}nbaum}, \citenamefont {Zhao},
  \citenamefont {Zhang}, \citenamefont {Chen},\ and\ \citenamefont
  {Back}}]{Wang2020}%
  \BibitemOpen
  \bibfield  {author} {\bibinfo {author} {\bibfnamefont {Y.}~\bibnamefont
  {Wang}}, \bibinfo {author} {\bibfnamefont {M.~M.}\ \bibnamefont {Decker}},
  \bibinfo {author} {\bibfnamefont {T.~N.~G.}\ \bibnamefont {Meier}}, \bibinfo
  {author} {\bibfnamefont {X.}~\bibnamefont {Chen}}, \bibinfo {author}
  {\bibfnamefont {C.}~\bibnamefont {Song}}, \bibinfo {author} {\bibfnamefont
  {T.}~\bibnamefont {Gr{\"u}nbaum}}, \bibinfo {author} {\bibfnamefont
  {W.}~\bibnamefont {Zhao}}, \bibinfo {author} {\bibfnamefont {J.}~\bibnamefont
  {Zhang}}, \bibinfo {author} {\bibfnamefont {L.}~\bibnamefont {Chen}},\ and\
  \bibinfo {author} {\bibfnamefont {C.~H.}\ \bibnamefont {Back}},\ }\bibfield
  {title} {\bibinfo {title} {Spin pumping during the
  antiferromagnetic--ferromagnetic phase transition of iron--rhodium},\ }\href
  {https://doi.org/10.1038/s41467-019-14061-w} {\bibfield  {journal} {\bibinfo
  {journal} {Nature Communications}\ }\textbf {\bibinfo {volume} {11}},\
  \bibinfo {pages} {275} (\bibinfo {year} {2020})}\BibitemShut {NoStop}%
\bibitem [{\citenamefont {Han}\ \emph {et~al.}(2023)\citenamefont {Han},
  \citenamefont {Cheng}, \citenamefont {Liu}, \citenamefont {Ohno},\ and\
  \citenamefont {Fukami}}]{Han2023}%
  \BibitemOpen
  \bibfield  {author} {\bibinfo {author} {\bibfnamefont {J.}~\bibnamefont
  {Han}}, \bibinfo {author} {\bibfnamefont {R.}~\bibnamefont {Cheng}}, \bibinfo
  {author} {\bibfnamefont {L.}~\bibnamefont {Liu}}, \bibinfo {author}
  {\bibfnamefont {H.}~\bibnamefont {Ohno}},\ and\ \bibinfo {author}
  {\bibfnamefont {S.}~\bibnamefont {Fukami}},\ }\bibfield  {title} {\bibinfo
  {title} {Coherent antiferromagnetic spintronics},\ }\href
  {https://doi.org/10.1038/s41563-023-01492-6} {\bibfield  {journal} {\bibinfo
  {journal} {Nature Materials}\ }\textbf {\bibinfo {volume} {22}},\ \bibinfo
  {pages} {684} (\bibinfo {year} {2023})}\BibitemShut {NoStop}%
\bibitem [{\citenamefont {Meer}\ \emph {et~al.}(2023)\citenamefont {Meer},
  \citenamefont {Wust}, \citenamefont {Schmitt}, \citenamefont {Herrgen},
  \citenamefont {Fuhrmann}, \citenamefont {Hirtle}, \citenamefont {Bednarz},
  \citenamefont {Rajan}, \citenamefont {Ramos}, \citenamefont {Niño},
  \citenamefont {Foerster}, \citenamefont {Kronast}, \citenamefont {Kleibert},
  \citenamefont {Rethfeld}, \citenamefont {Saitoh}, \citenamefont
  {Stadtmüller}, \citenamefont {Aeschlimann},\ and\ \citenamefont
  {Kläui}}]{Meer2023}%
  \BibitemOpen
  \bibfield  {author} {\bibinfo {author} {\bibfnamefont {H.}~\bibnamefont
  {Meer}}, \bibinfo {author} {\bibfnamefont {S.}~\bibnamefont {Wust}}, \bibinfo
  {author} {\bibfnamefont {C.}~\bibnamefont {Schmitt}}, \bibinfo {author}
  {\bibfnamefont {P.}~\bibnamefont {Herrgen}}, \bibinfo {author} {\bibfnamefont
  {F.}~\bibnamefont {Fuhrmann}}, \bibinfo {author} {\bibfnamefont
  {S.}~\bibnamefont {Hirtle}}, \bibinfo {author} {\bibfnamefont
  {B.}~\bibnamefont {Bednarz}}, \bibinfo {author} {\bibfnamefont
  {A.}~\bibnamefont {Rajan}}, \bibinfo {author} {\bibfnamefont
  {R.}~\bibnamefont {Ramos}}, \bibinfo {author} {\bibfnamefont {M.~A.}\
  \bibnamefont {Niño}}, \bibinfo {author} {\bibfnamefont {M.}~\bibnamefont
  {Foerster}}, \bibinfo {author} {\bibfnamefont {F.}~\bibnamefont {Kronast}},
  \bibinfo {author} {\bibfnamefont {A.}~\bibnamefont {Kleibert}}, \bibinfo
  {author} {\bibfnamefont {B.}~\bibnamefont {Rethfeld}}, \bibinfo {author}
  {\bibfnamefont {E.}~\bibnamefont {Saitoh}}, \bibinfo {author} {\bibfnamefont
  {B.}~\bibnamefont {Stadtmüller}}, \bibinfo {author} {\bibfnamefont
  {M.}~\bibnamefont {Aeschlimann}},\ and\ \bibinfo {author} {\bibfnamefont
  {M.}~\bibnamefont {Kläui}},\ }\bibfield  {title} {\bibinfo {title}
  {{Laser-Induced Creation of Antiferromagnetic 180-Degree Domains in NiO/Pt
  Bilayers}},\ }\href {https://doi.org/https://doi.org/10.1002/adfm.202213536}
  {\bibfield  {journal} {\bibinfo  {journal} {Advanced Functional Materials}\
  }\textbf {\bibinfo {volume} {33}},\ \bibinfo {pages} {2213536} (\bibinfo
  {year} {2023})}\BibitemShut {NoStop}%
\bibitem [{\citenamefont {Thiele}\ \emph {et~al.}(2003)\citenamefont {Thiele},
  \citenamefont {Maat},\ and\ \citenamefont {Fullerton}}]{Thiele2003}%
  \BibitemOpen
  \bibfield  {author} {\bibinfo {author} {\bibfnamefont {J.-U.}\ \bibnamefont
  {Thiele}}, \bibinfo {author} {\bibfnamefont {S.}~\bibnamefont {Maat}},\ and\
  \bibinfo {author} {\bibfnamefont {E.~E.}\ \bibnamefont {Fullerton}},\
  }\bibfield  {title} {\bibinfo {title} {{FeRh/FePt exchange spring films for
  thermally assisted magnetic recording media}},\ }\href@noop {} {\bibfield
  {journal} {\bibinfo  {journal} {Applied Physics Letters}\ }\textbf {\bibinfo
  {volume} {82}},\ \bibinfo {pages} {2859} (\bibinfo {year}
  {2003})}\BibitemShut {NoStop}%
\bibitem [{\citenamefont {Kryder}\ \emph {et~al.}(2008)\citenamefont {Kryder},
  \citenamefont {Gage}, \citenamefont {McDaniel}, \citenamefont {Challener},
  \citenamefont {Rottmayer}, \citenamefont {Ju}, \citenamefont {Hsia},\ and\
  \citenamefont {Erden}}]{Kryder2008}%
  \BibitemOpen
  \bibfield  {author} {\bibinfo {author} {\bibfnamefont {M.~H.}\ \bibnamefont
  {Kryder}}, \bibinfo {author} {\bibfnamefont {E.~C.}\ \bibnamefont {Gage}},
  \bibinfo {author} {\bibfnamefont {T.~W.}\ \bibnamefont {McDaniel}}, \bibinfo
  {author} {\bibfnamefont {W.~A.}\ \bibnamefont {Challener}}, \bibinfo {author}
  {\bibfnamefont {R.~E.}\ \bibnamefont {Rottmayer}}, \bibinfo {author}
  {\bibfnamefont {G.}~\bibnamefont {Ju}}, \bibinfo {author} {\bibfnamefont
  {Y.-T.}\ \bibnamefont {Hsia}},\ and\ \bibinfo {author} {\bibfnamefont
  {M.~F.}\ \bibnamefont {Erden}},\ }\bibfield  {title} {\bibinfo {title} {Heat
  assisted magnetic recording},\ }\href@noop {} {\bibfield  {journal} {\bibinfo
   {journal} {Proceedings of the IEEE}\ }\textbf {\bibinfo {volume} {96}},\
  \bibinfo {pages} {1810} (\bibinfo {year} {2008})}\BibitemShut {NoStop}%
\bibitem [{\citenamefont {Annaorazov}\ \emph {et~al.}(1996)\citenamefont
  {Annaorazov}, \citenamefont {Nikitin}, \citenamefont {Tyurin}, \citenamefont
  {Asatryan},\ and\ \citenamefont {Dovletov}}]{Annaorazov1996}%
  \BibitemOpen
  \bibfield  {author} {\bibinfo {author} {\bibfnamefont {M.~P.}\ \bibnamefont
  {Annaorazov}}, \bibinfo {author} {\bibfnamefont {S.~A.}\ \bibnamefont
  {Nikitin}}, \bibinfo {author} {\bibfnamefont {A.~L.}\ \bibnamefont {Tyurin}},
  \bibinfo {author} {\bibfnamefont {K.~A.}\ \bibnamefont {Asatryan}},\ and\
  \bibinfo {author} {\bibfnamefont {A.~K.}\ \bibnamefont {Dovletov}},\
  }\bibfield  {title} {\bibinfo {title} {{Anomalously high entropy change in
  FeRh alloy}},\ }\href {https://doi.org/10.1063/1.360955} {\bibfield
  {journal} {\bibinfo  {journal} {Journal of Applied Physics}\ }\textbf
  {\bibinfo {volume} {79}},\ \bibinfo {pages} {1689} (\bibinfo {year}
  {1996})}\BibitemShut {NoStop}%
\bibitem [{\citenamefont {Sharma}\ \emph {et~al.}(2011)\citenamefont {Sharma},
  \citenamefont {Aarbogh}, \citenamefont {Thiele}, \citenamefont {Maat},
  \citenamefont {Fullerton},\ and\ \citenamefont {Leighton}}]{Sharma2011}%
  \BibitemOpen
  \bibfield  {author} {\bibinfo {author} {\bibfnamefont {M.}~\bibnamefont
  {Sharma}}, \bibinfo {author} {\bibfnamefont {H.~M.}\ \bibnamefont {Aarbogh}},
  \bibinfo {author} {\bibfnamefont {J.-U.}\ \bibnamefont {Thiele}}, \bibinfo
  {author} {\bibfnamefont {S.}~\bibnamefont {Maat}}, \bibinfo {author}
  {\bibfnamefont {E.~E.}\ \bibnamefont {Fullerton}},\ and\ \bibinfo {author}
  {\bibfnamefont {C.}~\bibnamefont {Leighton}},\ }\bibfield  {title} {\bibinfo
  {title} {{Magnetotransport properties of epitaxial MgO(001)/FeRh films across
  the antiferromagnet to ferromagnet transition}},\ }\href
  {https://doi.org/10.1063/1.3573503} {\bibfield  {journal} {\bibinfo
  {journal} {Journal of Applied Physics}\ }\textbf {\bibinfo {volume} {109}},\
  \bibinfo {pages} {083913} (\bibinfo {year} {2011})}\BibitemShut {NoStop}%
\bibitem [{\citenamefont {Gutfleisch}\ \emph {et~al.}(2016)\citenamefont
  {Gutfleisch}, \citenamefont {Gottschall}, \citenamefont {Fries},
  \citenamefont {Benke}, \citenamefont {Radulov}, \citenamefont {Skokov},
  \citenamefont {Wende}, \citenamefont {Gruner}, \citenamefont {Acet},
  \citenamefont {Entel},\ and\ \citenamefont {Farle}}]{Gutfleisch2016}%
  \BibitemOpen
  \bibfield  {author} {\bibinfo {author} {\bibfnamefont {O.}~\bibnamefont
  {Gutfleisch}}, \bibinfo {author} {\bibfnamefont {T.}~\bibnamefont
  {Gottschall}}, \bibinfo {author} {\bibfnamefont {M.}~\bibnamefont {Fries}},
  \bibinfo {author} {\bibfnamefont {D.}~\bibnamefont {Benke}}, \bibinfo
  {author} {\bibfnamefont {I.}~\bibnamefont {Radulov}}, \bibinfo {author}
  {\bibfnamefont {K.~P.}\ \bibnamefont {Skokov}}, \bibinfo {author}
  {\bibfnamefont {H.}~\bibnamefont {Wende}}, \bibinfo {author} {\bibfnamefont
  {M.}~\bibnamefont {Gruner}}, \bibinfo {author} {\bibfnamefont
  {M.}~\bibnamefont {Acet}}, \bibinfo {author} {\bibfnamefont {P.}~\bibnamefont
  {Entel}},\ and\ \bibinfo {author} {\bibfnamefont {M.}~\bibnamefont {Farle}},\
  }\bibfield  {title} {\bibinfo {title} {Mastering hysteresis in magnetocaloric
  materials},\ }\href {https://doi.org/10.1098/rsta.2015.0308} {\bibfield
  {journal} {\bibinfo  {journal} {Philosophical Transactions of the Royal
  Society A: Mathematical, Physical and Engineering Sciences}\ }\textbf
  {\bibinfo {volume} {374}},\ \bibinfo {pages} {20150308} (\bibinfo {year}
  {2016})}\BibitemShut {NoStop}%
\bibitem [{\citenamefont {Waske}\ \emph {et~al.}(2018)\citenamefont {Waske},
  \citenamefont {Gruner}, \citenamefont {Gottschall},\ and\ \citenamefont
  {Gutfleisch}}]{Waske2018}%
  \BibitemOpen
  \bibfield  {author} {\bibinfo {author} {\bibfnamefont {A.}~\bibnamefont
  {Waske}}, \bibinfo {author} {\bibfnamefont {M.~E.}\ \bibnamefont {Gruner}},
  \bibinfo {author} {\bibfnamefont {T.}~\bibnamefont {Gottschall}},\ and\
  \bibinfo {author} {\bibfnamefont {O.}~\bibnamefont {Gutfleisch}},\ }\bibfield
   {title} {\bibinfo {title} {Magnetocaloric materials for refrigeration near
  room temperature},\ }\href {https://doi.org/10.1557/mrs.2018.69} {\bibfield
  {journal} {\bibinfo  {journal} {MRS Bulletin}\ }\textbf {\bibinfo {volume}
  {43}},\ \bibinfo {pages} {269–273} (\bibinfo {year} {2018})}\BibitemShut
  {NoStop}%
\bibitem [{\citenamefont {Scheibel}\ \emph {et~al.}(2018)\citenamefont
  {Scheibel}, \citenamefont {Gottschall}, \citenamefont {Taubel}, \citenamefont
  {Fries}, \citenamefont {Skokov}, \citenamefont {Terwey}, \citenamefont
  {Keune}, \citenamefont {Ollefs}, \citenamefont {Wende}, \citenamefont
  {Farle}, \citenamefont {Acet}, \citenamefont {Gutfleisch},\ and\
  \citenamefont {Gruner}}]{Scheibel2018}%
  \BibitemOpen
  \bibfield  {author} {\bibinfo {author} {\bibfnamefont {F.}~\bibnamefont
  {Scheibel}}, \bibinfo {author} {\bibfnamefont {T.}~\bibnamefont
  {Gottschall}}, \bibinfo {author} {\bibfnamefont {A.}~\bibnamefont {Taubel}},
  \bibinfo {author} {\bibfnamefont {M.}~\bibnamefont {Fries}}, \bibinfo
  {author} {\bibfnamefont {K.~P.}\ \bibnamefont {Skokov}}, \bibinfo {author}
  {\bibfnamefont {A.}~\bibnamefont {Terwey}}, \bibinfo {author} {\bibfnamefont
  {W.}~\bibnamefont {Keune}}, \bibinfo {author} {\bibfnamefont
  {K.}~\bibnamefont {Ollefs}}, \bibinfo {author} {\bibfnamefont
  {H.}~\bibnamefont {Wende}}, \bibinfo {author} {\bibfnamefont
  {M.}~\bibnamefont {Farle}}, \bibinfo {author} {\bibfnamefont
  {M.}~\bibnamefont {Acet}}, \bibinfo {author} {\bibfnamefont {O.}~\bibnamefont
  {Gutfleisch}},\ and\ \bibinfo {author} {\bibfnamefont {M.~E.}\ \bibnamefont
  {Gruner}},\ }\bibfield  {title} {\bibinfo {title} {Hysteresis design of
  magnetocaloric materials—from basic mechanisms to applications},\ }\href
  {https://doi.org/https://doi.org/10.1002/ente.201800264} {\bibfield
  {journal} {\bibinfo  {journal} {Energy Technology}\ }\textbf {\bibinfo
  {volume} {6}},\ \bibinfo {pages} {1397} (\bibinfo {year} {2018})}\BibitemShut
  {NoStop}%
\bibitem [{\citenamefont {Nikitin}\ \emph {et~al.}(1990)\citenamefont
  {Nikitin}, \citenamefont {Myalikgulyev}, \citenamefont {Tishin},
  \citenamefont {Annaorazov}, \citenamefont {Asatryan},\ and\ \citenamefont
  {Tyurin}}]{Nikitin1990}%
  \BibitemOpen
  \bibfield  {author} {\bibinfo {author} {\bibfnamefont {S.}~\bibnamefont
  {Nikitin}}, \bibinfo {author} {\bibfnamefont {G.}~\bibnamefont
  {Myalikgulyev}}, \bibinfo {author} {\bibfnamefont {A.}~\bibnamefont
  {Tishin}}, \bibinfo {author} {\bibfnamefont {M.}~\bibnamefont {Annaorazov}},
  \bibinfo {author} {\bibfnamefont {K.}~\bibnamefont {Asatryan}},\ and\
  \bibinfo {author} {\bibfnamefont {A.}~\bibnamefont {Tyurin}},\ }\bibfield
  {title} {\bibinfo {title} {{The magnetocaloric effect in Fe49Rh51
  compound}},\ }\href
  {https://doi.org/https://doi.org/10.1016/0375-9601(90)90819-A} {\bibfield
  {journal} {\bibinfo  {journal} {Physics Letters A}\ }\textbf {\bibinfo
  {volume} {148}},\ \bibinfo {pages} {363} (\bibinfo {year}
  {1990})}\BibitemShut {NoStop}%
\bibitem [{\citenamefont {Cooke}\ \emph {et~al.}(2012)\citenamefont {Cooke},
  \citenamefont {Hellman}, \citenamefont {Baldasseroni}, \citenamefont
  {Bordel}, \citenamefont {Moyerman},\ and\ \citenamefont
  {Fullerton}}]{Cooke2012}%
  \BibitemOpen
  \bibfield  {author} {\bibinfo {author} {\bibfnamefont {D.~W.}\ \bibnamefont
  {Cooke}}, \bibinfo {author} {\bibfnamefont {F.}~\bibnamefont {Hellman}},
  \bibinfo {author} {\bibfnamefont {C.}~\bibnamefont {Baldasseroni}}, \bibinfo
  {author} {\bibfnamefont {C.}~\bibnamefont {Bordel}}, \bibinfo {author}
  {\bibfnamefont {S.}~\bibnamefont {Moyerman}},\ and\ \bibinfo {author}
  {\bibfnamefont {E.~E.}\ \bibnamefont {Fullerton}},\ }\bibfield  {title}
  {\bibinfo {title} {{Thermodynamic Measurements of Fe-Rh Alloys}},\ }\href
  {https://doi.org/10.1103/PhysRevLett.109.255901} {\bibfield  {journal}
  {\bibinfo  {journal} {Phys. Rev. Lett.}\ }\textbf {\bibinfo {volume} {109}},\
  \bibinfo {pages} {255901} (\bibinfo {year} {2012})}\BibitemShut {NoStop}%
\bibitem [{\citenamefont {Liu}\ \emph {et~al.}(2016)\citenamefont {Liu},
  \citenamefont {Phillips}, \citenamefont {Mattana}, \citenamefont {Bibes},
  \citenamefont {Barth{\'e}l{\'e}my},\ and\ \citenamefont {Dkhil}}]{Yang2016}%
  \BibitemOpen
  \bibfield  {author} {\bibinfo {author} {\bibfnamefont {Y.}~\bibnamefont
  {Liu}}, \bibinfo {author} {\bibfnamefont {L.~C.}\ \bibnamefont {Phillips}},
  \bibinfo {author} {\bibfnamefont {R.}~\bibnamefont {Mattana}}, \bibinfo
  {author} {\bibfnamefont {M.}~\bibnamefont {Bibes}}, \bibinfo {author}
  {\bibfnamefont {A.}~\bibnamefont {Barth{\'e}l{\'e}my}},\ and\ \bibinfo
  {author} {\bibfnamefont {B.}~\bibnamefont {Dkhil}},\ }\bibfield  {title}
  {\bibinfo {title} {{Large reversible caloric effect in FeRh thin films via a
  dual-stimulus multicaloric cycle}},\ }\href
  {https://doi.org/10.1038/ncomms11614} {\bibfield  {journal} {\bibinfo
  {journal} {Nature Communications}\ }\textbf {\bibinfo {volume} {7}},\
  \bibinfo {pages} {11614} (\bibinfo {year} {2016})}\BibitemShut {NoStop}%
\bibitem [{\citenamefont {Tran}\ \emph {et~al.}(2022)\citenamefont {Tran},
  \citenamefont {Fukushima}, \citenamefont {Momida}, \citenamefont {Sato},
  \citenamefont {Makino},\ and\ \citenamefont {Oguchi}}]{Tran2022}%
  \BibitemOpen
  \bibfield  {author} {\bibinfo {author} {\bibfnamefont {H.~B.}\ \bibnamefont
  {Tran}}, \bibinfo {author} {\bibfnamefont {T.}~\bibnamefont {Fukushima}},
  \bibinfo {author} {\bibfnamefont {H.}~\bibnamefont {Momida}}, \bibinfo
  {author} {\bibfnamefont {K.}~\bibnamefont {Sato}}, \bibinfo {author}
  {\bibfnamefont {Y.}~\bibnamefont {Makino}},\ and\ \bibinfo {author}
  {\bibfnamefont {T.}~\bibnamefont {Oguchi}},\ }\bibfield  {title} {\bibinfo
  {title} {{Direct and inverse magnetocaloric effects in FeRh alloy}},\ }\href
  {https://doi.org/https://doi.org/10.1016/j.jallcom.2022.166718} {\bibfield
  {journal} {\bibinfo  {journal} {Journal of Alloys and Compounds}\ }\textbf
  {\bibinfo {volume} {926}},\ \bibinfo {pages} {166718} (\bibinfo {year}
  {2022})}\BibitemShut {NoStop}%
\bibitem [{\citenamefont {Sokolovskiy}\ \emph {et~al.}(2022)\citenamefont
  {Sokolovskiy}, \citenamefont {Miroshkina},\ and\ \citenamefont
  {Buchelnikov}}]{Sokolovskiy2022}%
  \BibitemOpen
  \bibfield  {author} {\bibinfo {author} {\bibfnamefont {V.~V.}\ \bibnamefont
  {Sokolovskiy}}, \bibinfo {author} {\bibfnamefont {O.~N.}\ \bibnamefont
  {Miroshkina}},\ and\ \bibinfo {author} {\bibfnamefont {V.~D.}\ \bibnamefont
  {Buchelnikov}},\ }\bibfield  {title} {\bibinfo {title} {Review of modern
  theoretical approaches for study of magnetocaloric materials},\ }\href
  {https://doi.org/10.1134/S0031918X22040111} {\bibfield  {journal} {\bibinfo
  {journal} {Physics of Metals and Metallography}\ }\textbf {\bibinfo {volume}
  {123}},\ \bibinfo {pages} {319} (\bibinfo {year} {2022})}\BibitemShut
  {NoStop}%
\bibitem [{\citenamefont {Komlev}\ \emph {et~al.}(2023)\citenamefont {Komlev},
  \citenamefont {Makarin}, \citenamefont {Skokov}, \citenamefont {Chirkova},
  \citenamefont {Gimaev}, \citenamefont {Zverev}, \citenamefont {Baranov},\
  and\ \citenamefont {Perov}}]{Komlev2023}%
  \BibitemOpen
  \bibfield  {author} {\bibinfo {author} {\bibfnamefont {A.~S.}\ \bibnamefont
  {Komlev}}, \bibinfo {author} {\bibfnamefont {R.~A.}\ \bibnamefont {Makarin}},
  \bibinfo {author} {\bibfnamefont {K.~P.}\ \bibnamefont {Skokov}}, \bibinfo
  {author} {\bibfnamefont {A.~M.}\ \bibnamefont {Chirkova}}, \bibinfo {author}
  {\bibfnamefont {R.~R.}\ \bibnamefont {Gimaev}}, \bibinfo {author}
  {\bibfnamefont {V.~I.}\ \bibnamefont {Zverev}}, \bibinfo {author}
  {\bibfnamefont {N.~V.}\ \bibnamefont {Baranov}},\ and\ \bibinfo {author}
  {\bibfnamefont {N.~S.}\ \bibnamefont {Perov}},\ }\bibfield  {title} {\bibinfo
  {title} {{Tuning Magnetocaloric Effect in Ternary FeRh-Based Alloys by Slight
  Doping}},\ }\bibfield  {journal} {\bibinfo  {journal} {Metallurgical and
  Materials Transactions A}\ }\href
  {https://doi.org/10.1007/s11661-023-07138-1} {10.1007/s11661-023-07138-1}
  (\bibinfo {year} {2023})\BibitemShut {NoStop}%
\bibitem [{\citenamefont {Beaurepaire}\ \emph {et~al.}(1996)\citenamefont
  {Beaurepaire}, \citenamefont {Merle}, \citenamefont {Daunois},\ and\
  \citenamefont {Bigot}}]{BeaurepaireBigot1996}%
  \BibitemOpen
  \bibfield  {author} {\bibinfo {author} {\bibfnamefont {E.}~\bibnamefont
  {Beaurepaire}}, \bibinfo {author} {\bibfnamefont {J.-C.}\ \bibnamefont
  {Merle}}, \bibinfo {author} {\bibfnamefont {A.}~\bibnamefont {Daunois}},\
  and\ \bibinfo {author} {\bibfnamefont {J.-Y.}\ \bibnamefont {Bigot}},\
  }\bibfield  {title} {\bibinfo {title} {Ultrafast spin dynamics in
  ferromagnetic nickel},\ }\href {https://doi.org/10.1103/PhysRevLett.76.4250}
  {\bibfield  {journal} {\bibinfo  {journal} {Phys. Rev. Lett.}\ }\textbf
  {\bibinfo {volume} {76}},\ \bibinfo {pages} {4250} (\bibinfo {year}
  {1996})}\BibitemShut {NoStop}%
\bibitem [{\citenamefont {Bigot}\ \emph {et~al.}(2009)\citenamefont {Bigot},
  \citenamefont {Vomir},\ and\ \citenamefont {Beaurepaire}}]{Bigot2009}%
  \BibitemOpen
  \bibfield  {author} {\bibinfo {author} {\bibfnamefont {J.-Y.}\ \bibnamefont
  {Bigot}}, \bibinfo {author} {\bibfnamefont {M.}~\bibnamefont {Vomir}},\ and\
  \bibinfo {author} {\bibfnamefont {E.}~\bibnamefont {Beaurepaire}},\
  }\bibfield  {title} {\bibinfo {title} {Coherent ultrafast magnetism induced
  by femtosecond laser pulses},\ }\href {https://doi.org/10.1038/nphys1285}
  {\bibfield  {journal} {\bibinfo  {journal} {Nature Physics}\ }\textbf
  {\bibinfo {volume} {5}},\ \bibinfo {pages} {515} (\bibinfo {year}
  {2009})}\BibitemShut {NoStop}%
\bibitem [{\citenamefont {Bovensiepen}(2009)}]{Bovensiepen2009}%
  \BibitemOpen
  \bibfield  {author} {\bibinfo {author} {\bibfnamefont {U.}~\bibnamefont
  {Bovensiepen}},\ }\bibfield  {title} {\bibinfo {title} {Magnetism in step
  with light},\ }\href {https://doi.org/10.1038/nphys1322} {\bibfield
  {journal} {\bibinfo  {journal} {Nature Physics}\ }\textbf {\bibinfo {volume}
  {5}},\ \bibinfo {pages} {461} (\bibinfo {year} {2009})}\BibitemShut {NoStop}%
\bibitem [{\citenamefont {Boeglin}\ \emph {et~al.}(2010)\citenamefont
  {Boeglin}, \citenamefont {Beaurepaire}, \citenamefont {Halt{\'e}},
  \citenamefont {L{\'o}pez-Flores}, \citenamefont {Stamm}, \citenamefont
  {Pontius}, \citenamefont {D{\"u}rr},\ and\ \citenamefont
  {Bigot}}]{Boeglin2010}%
  \BibitemOpen
  \bibfield  {author} {\bibinfo {author} {\bibfnamefont {C.}~\bibnamefont
  {Boeglin}}, \bibinfo {author} {\bibfnamefont {E.}~\bibnamefont
  {Beaurepaire}}, \bibinfo {author} {\bibfnamefont {V.}~\bibnamefont
  {Halt{\'e}}}, \bibinfo {author} {\bibfnamefont {V.}~\bibnamefont
  {L{\'o}pez-Flores}}, \bibinfo {author} {\bibfnamefont {C.}~\bibnamefont
  {Stamm}}, \bibinfo {author} {\bibfnamefont {N.}~\bibnamefont {Pontius}},
  \bibinfo {author} {\bibfnamefont {H.~A.}\ \bibnamefont {D{\"u}rr}},\ and\
  \bibinfo {author} {\bibfnamefont {J.-Y.}\ \bibnamefont {Bigot}},\ }\bibfield
  {title} {\bibinfo {title} {Distinguishing the ultrafast dynamics of spin and
  orbital moments in solids},\ }\href {https://doi.org/10.1038/nature09070}
  {\bibfield  {journal} {\bibinfo  {journal} {Nature}\ }\textbf {\bibinfo
  {volume} {465}},\ \bibinfo {pages} {458} (\bibinfo {year}
  {2010})}\BibitemShut {NoStop}%
\bibitem [{\citenamefont {Koopmans}\ \emph {et~al.}(2010)\citenamefont
  {Koopmans}, \citenamefont {Malinowski}, \citenamefont {Dalla~Longa},
  \citenamefont {Steiauf}, \citenamefont {F{\"a}hnle}, \citenamefont {Roth},
  \citenamefont {Cinchetti},\ and\ \citenamefont {Aeschlimann}}]{Koopmans2010}%
  \BibitemOpen
  \bibfield  {author} {\bibinfo {author} {\bibfnamefont {B.}~\bibnamefont
  {Koopmans}}, \bibinfo {author} {\bibfnamefont {G.}~\bibnamefont
  {Malinowski}}, \bibinfo {author} {\bibfnamefont {F.}~\bibnamefont
  {Dalla~Longa}}, \bibinfo {author} {\bibfnamefont {D.}~\bibnamefont
  {Steiauf}}, \bibinfo {author} {\bibfnamefont {M.}~\bibnamefont {F{\"a}hnle}},
  \bibinfo {author} {\bibfnamefont {T.}~\bibnamefont {Roth}}, \bibinfo {author}
  {\bibfnamefont {M.}~\bibnamefont {Cinchetti}},\ and\ \bibinfo {author}
  {\bibfnamefont {M.}~\bibnamefont {Aeschlimann}},\ }\bibfield  {title}
  {\bibinfo {title} {Explaining the paradoxical diversity of ultrafast
  laser-induced demagnetization},\ }\href {https://doi.org/10.1038/nmat2593}
  {\bibfield  {journal} {\bibinfo  {journal} {Nature Materials}\ }\textbf
  {\bibinfo {volume} {9}},\ \bibinfo {pages} {259} (\bibinfo {year}
  {2010})}\BibitemShut {NoStop}%
\bibitem [{\citenamefont {Eich}\ \emph {et~al.}(2017)\citenamefont {Eich},
  \citenamefont {Plötzing}, \citenamefont {Rollinger}, \citenamefont
  {Emmerich}, \citenamefont {Adam}, \citenamefont {Chen}, \citenamefont
  {Kapteyn}, \citenamefont {Murnane}, \citenamefont {Plucinski}, \citenamefont
  {Steil}, \citenamefont {Stadtmüller}, \citenamefont {Cinchetti},
  \citenamefont {Aeschlimann}, \citenamefont {Schneider},\ and\ \citenamefont
  {Mathias}}]{Eich2017}%
  \BibitemOpen
  \bibfield  {author} {\bibinfo {author} {\bibfnamefont {S.}~\bibnamefont
  {Eich}}, \bibinfo {author} {\bibfnamefont {M.}~\bibnamefont {Plötzing}},
  \bibinfo {author} {\bibfnamefont {M.}~\bibnamefont {Rollinger}}, \bibinfo
  {author} {\bibfnamefont {S.}~\bibnamefont {Emmerich}}, \bibinfo {author}
  {\bibfnamefont {R.}~\bibnamefont {Adam}}, \bibinfo {author} {\bibfnamefont
  {C.}~\bibnamefont {Chen}}, \bibinfo {author} {\bibfnamefont {H.~C.}\
  \bibnamefont {Kapteyn}}, \bibinfo {author} {\bibfnamefont {M.~M.}\
  \bibnamefont {Murnane}}, \bibinfo {author} {\bibfnamefont {L.}~\bibnamefont
  {Plucinski}}, \bibinfo {author} {\bibfnamefont {D.}~\bibnamefont {Steil}},
  \bibinfo {author} {\bibfnamefont {B.}~\bibnamefont {Stadtmüller}}, \bibinfo
  {author} {\bibfnamefont {M.}~\bibnamefont {Cinchetti}}, \bibinfo {author}
  {\bibfnamefont {M.}~\bibnamefont {Aeschlimann}}, \bibinfo {author}
  {\bibfnamefont {C.~M.}\ \bibnamefont {Schneider}},\ and\ \bibinfo {author}
  {\bibfnamefont {S.}~\bibnamefont {Mathias}},\ }\bibfield  {title} {\bibinfo
  {title} {Band structure evolution during the ultrafast
  ferromagnetic-paramagnetic phase transition in cobalt},\ }\href
  {https://doi.org/10.1126/sciadv.1602094} {\bibfield  {journal} {\bibinfo
  {journal} {Science Advances}\ }\textbf {\bibinfo {volume} {3}},\ \bibinfo
  {pages} {e1602094} (\bibinfo {year} {2017})}\BibitemShut {NoStop}%
\bibitem [{\citenamefont {Tengdin}\ \emph {et~al.}(2018)\citenamefont
  {Tengdin}, \citenamefont {You}, \citenamefont {Chen}, \citenamefont {Shi},
  \citenamefont {Zusin}, \citenamefont {Zhang}, \citenamefont {Gentry},
  \citenamefont {Blonsky}, \citenamefont {Keller}, \citenamefont {Oppeneer},
  \citenamefont {Kapteyn}, \citenamefont {Tao},\ and\ \citenamefont
  {Murnane}}]{Tengdin2018}%
  \BibitemOpen
  \bibfield  {author} {\bibinfo {author} {\bibfnamefont {P.}~\bibnamefont
  {Tengdin}}, \bibinfo {author} {\bibfnamefont {W.}~\bibnamefont {You}},
  \bibinfo {author} {\bibfnamefont {C.}~\bibnamefont {Chen}}, \bibinfo {author}
  {\bibfnamefont {X.}~\bibnamefont {Shi}}, \bibinfo {author} {\bibfnamefont
  {D.}~\bibnamefont {Zusin}}, \bibinfo {author} {\bibfnamefont
  {Y.}~\bibnamefont {Zhang}}, \bibinfo {author} {\bibfnamefont
  {C.}~\bibnamefont {Gentry}}, \bibinfo {author} {\bibfnamefont
  {A.}~\bibnamefont {Blonsky}}, \bibinfo {author} {\bibfnamefont
  {M.}~\bibnamefont {Keller}}, \bibinfo {author} {\bibfnamefont {P.~M.}\
  \bibnamefont {Oppeneer}}, \bibinfo {author} {\bibfnamefont {H.~C.}\
  \bibnamefont {Kapteyn}}, \bibinfo {author} {\bibfnamefont {Z.}~\bibnamefont
  {Tao}},\ and\ \bibinfo {author} {\bibfnamefont {M.~M.}\ \bibnamefont
  {Murnane}},\ }\bibfield  {title} {\bibinfo {title} {Critical behavior within
  20 fs drives the out-of-equilibrium laser-induced magnetic phase transition
  in nickel},\ }\href {https://doi.org/10.1126/sciadv.aap9744} {\bibfield
  {journal} {\bibinfo  {journal} {Science Advances}\ }\textbf {\bibinfo
  {volume} {4}},\ \bibinfo {pages} {eaap9744} (\bibinfo {year}
  {2018})}\BibitemShut {NoStop}%
\bibitem [{\citenamefont {Gort}\ \emph {et~al.}(2018)\citenamefont {Gort},
  \citenamefont {B\"uhlmann}, \citenamefont {D\"aster}, \citenamefont
  {Salvatella}, \citenamefont {Hartmann}, \citenamefont {Zemp}, \citenamefont
  {Holenstein}, \citenamefont {Stieger}, \citenamefont {Fognini}, \citenamefont
  {Michlmayr}, \citenamefont {B\"ahler}, \citenamefont {Vaterlaus},\ and\
  \citenamefont {Acremann}}]{Gort2018}%
  \BibitemOpen
  \bibfield  {author} {\bibinfo {author} {\bibfnamefont {R.}~\bibnamefont
  {Gort}}, \bibinfo {author} {\bibfnamefont {K.}~\bibnamefont {B\"uhlmann}},
  \bibinfo {author} {\bibfnamefont {S.}~\bibnamefont {D\"aster}}, \bibinfo
  {author} {\bibfnamefont {G.}~\bibnamefont {Salvatella}}, \bibinfo {author}
  {\bibfnamefont {N.}~\bibnamefont {Hartmann}}, \bibinfo {author}
  {\bibfnamefont {Y.}~\bibnamefont {Zemp}}, \bibinfo {author} {\bibfnamefont
  {S.}~\bibnamefont {Holenstein}}, \bibinfo {author} {\bibfnamefont
  {C.}~\bibnamefont {Stieger}}, \bibinfo {author} {\bibfnamefont
  {A.}~\bibnamefont {Fognini}}, \bibinfo {author} {\bibfnamefont {T.~U.}\
  \bibnamefont {Michlmayr}}, \bibinfo {author} {\bibfnamefont {T.}~\bibnamefont
  {B\"ahler}}, \bibinfo {author} {\bibfnamefont {A.}~\bibnamefont
  {Vaterlaus}},\ and\ \bibinfo {author} {\bibfnamefont {Y.}~\bibnamefont
  {Acremann}},\ }\bibfield  {title} {\bibinfo {title} {Early stages of
  ultrafast spin dynamics in a $3d$ ferromagnet},\ }\href
  {https://doi.org/10.1103/PhysRevLett.121.087206} {\bibfield  {journal}
  {\bibinfo  {journal} {Phys. Rev. Lett.}\ }\textbf {\bibinfo {volume} {121}},\
  \bibinfo {pages} {087206} (\bibinfo {year} {2018})}\BibitemShut {NoStop}%
\bibitem [{\citenamefont {Andres}\ and\ \citenamefont
  {Weinelt}(2020)}]{Andres2020}%
  \BibitemOpen
  \bibfield  {author} {\bibinfo {author} {\bibfnamefont {B.}~\bibnamefont
  {Andres}}\ and\ \bibinfo {author} {\bibfnamefont {M.}~\bibnamefont
  {Weinelt}},\ }\bibfield  {title} {\bibinfo {title} {Spin-resolved electronic
  structure of 3d transition metals during ultrafast demagnetization},\ }\href
  {https://doi.org/https://doi.org/10.1016/j.jmmm.2020.166475} {\bibfield
  {journal} {\bibinfo  {journal} {Journal of Magnetism and Magnetic Materials}\
  }\textbf {\bibinfo {volume} {501}},\ \bibinfo {pages} {166475} (\bibinfo
  {year} {2020})}\BibitemShut {NoStop}%
\bibitem [{\citenamefont {Dewhurst}\ \emph {et~al.}(2018)\citenamefont
  {Dewhurst}, \citenamefont {Elliott}, \citenamefont {Shallcross},
  \citenamefont {Gross},\ and\ \citenamefont {Sharma}}]{OISTR2018}%
  \BibitemOpen
  \bibfield  {author} {\bibinfo {author} {\bibfnamefont {J.~K.}\ \bibnamefont
  {Dewhurst}}, \bibinfo {author} {\bibfnamefont {P.}~\bibnamefont {Elliott}},
  \bibinfo {author} {\bibfnamefont {S.}~\bibnamefont {Shallcross}}, \bibinfo
  {author} {\bibfnamefont {E.~K.~U.}\ \bibnamefont {Gross}},\ and\ \bibinfo
  {author} {\bibfnamefont {S.}~\bibnamefont {Sharma}},\ }\bibfield  {title}
  {\bibinfo {title} {Laser-induced intersite spin transfer},\ }\href
  {https://doi.org/10.1021/acs.nanolett.7b05118} {\bibfield  {journal}
  {\bibinfo  {journal} {Nano Letters}\ }\textbf {\bibinfo {volume} {18}},\
  \bibinfo {pages} {1842} (\bibinfo {year} {2018})}\BibitemShut {NoStop}%
\bibitem [{\citenamefont {Elliott}\ \emph {et~al.}(2016)\citenamefont
  {Elliott}, \citenamefont {M{\"u}ller}, \citenamefont {Dewhurst},
  \citenamefont {Sharma},\ and\ \citenamefont {Gross}}]{Elliott2016}%
  \BibitemOpen
  \bibfield  {author} {\bibinfo {author} {\bibfnamefont {P.}~\bibnamefont
  {Elliott}}, \bibinfo {author} {\bibfnamefont {T.}~\bibnamefont {M{\"u}ller}},
  \bibinfo {author} {\bibfnamefont {J.~K.}\ \bibnamefont {Dewhurst}}, \bibinfo
  {author} {\bibfnamefont {S.}~\bibnamefont {Sharma}},\ and\ \bibinfo {author}
  {\bibfnamefont {E.~K.~U.}\ \bibnamefont {Gross}},\ }\bibfield  {title}
  {\bibinfo {title} {Ultrafast laser induced local magnetization dynamics in
  heusler compounds},\ }\href {https://doi.org/10.1038/srep38911} {\bibfield
  {journal} {\bibinfo  {journal} {Scientific Reports}\ }\textbf {\bibinfo
  {volume} {6}},\ \bibinfo {pages} {38911} (\bibinfo {year}
  {2016})}\BibitemShut {NoStop}%
\bibitem [{\citenamefont {Siegrist}\ \emph {et~al.}(2019)\citenamefont
  {Siegrist}, \citenamefont {Gessner}, \citenamefont {Ossiander}, \citenamefont
  {Denker}, \citenamefont {Chang}, \citenamefont {Schr{\"o}der}, \citenamefont
  {Guggenmos}, \citenamefont {Cui}, \citenamefont {Walowski}, \citenamefont
  {Martens}, \citenamefont {Dewhurst}, \citenamefont {Kleineberg},
  \citenamefont {M{\"u}nzenberg}, \citenamefont {Sharma},\ and\ \citenamefont
  {Schultze}}]{OISTR-Siegrist2019}%
  \BibitemOpen
  \bibfield  {author} {\bibinfo {author} {\bibfnamefont {F.}~\bibnamefont
  {Siegrist}}, \bibinfo {author} {\bibfnamefont {J.~A.}\ \bibnamefont
  {Gessner}}, \bibinfo {author} {\bibfnamefont {M.}~\bibnamefont {Ossiander}},
  \bibinfo {author} {\bibfnamefont {C.}~\bibnamefont {Denker}}, \bibinfo
  {author} {\bibfnamefont {Y.-P.}\ \bibnamefont {Chang}}, \bibinfo {author}
  {\bibfnamefont {M.~C.}\ \bibnamefont {Schr{\"o}der}}, \bibinfo {author}
  {\bibfnamefont {A.}~\bibnamefont {Guggenmos}}, \bibinfo {author}
  {\bibfnamefont {Y.}~\bibnamefont {Cui}}, \bibinfo {author} {\bibfnamefont
  {J.}~\bibnamefont {Walowski}}, \bibinfo {author} {\bibfnamefont
  {U.}~\bibnamefont {Martens}}, \bibinfo {author} {\bibfnamefont {J.~K.}\
  \bibnamefont {Dewhurst}}, \bibinfo {author} {\bibfnamefont {U.}~\bibnamefont
  {Kleineberg}}, \bibinfo {author} {\bibfnamefont {M.}~\bibnamefont
  {M{\"u}nzenberg}}, \bibinfo {author} {\bibfnamefont {S.}~\bibnamefont
  {Sharma}},\ and\ \bibinfo {author} {\bibfnamefont {M.}~\bibnamefont
  {Schultze}},\ }\bibfield  {title} {\bibinfo {title} {Light-wave dynamic
  control of magnetism},\ }\href {https://doi.org/10.1038/s41586-019-1333-x}
  {\bibfield  {journal} {\bibinfo  {journal} {Nature}\ }\textbf {\bibinfo
  {volume} {571}},\ \bibinfo {pages} {240} (\bibinfo {year}
  {2019})}\BibitemShut {NoStop}%
\bibitem [{\citenamefont {Hofherr}\ \emph {et~al.}(2020)\citenamefont
  {Hofherr}, \citenamefont {Häuser}, \citenamefont {Dewhurst}, \citenamefont
  {Tengdin}, \citenamefont {Sakshath}, \citenamefont {Nembach}, \citenamefont
  {Weber}, \citenamefont {Shaw}, \citenamefont {Silva}, \citenamefont
  {Kapteyn}, \citenamefont {Cinchetti}, \citenamefont {Rethfeld}, \citenamefont
  {Murnane}, \citenamefont {Steil}, \citenamefont {Stadtmüller}, \citenamefont
  {Sharma}, \citenamefont {Aeschlimann},\ and\ \citenamefont
  {Mathias}}]{OISTR-Hofherr2020}%
  \BibitemOpen
  \bibfield  {author} {\bibinfo {author} {\bibfnamefont {M.}~\bibnamefont
  {Hofherr}}, \bibinfo {author} {\bibfnamefont {S.}~\bibnamefont {Häuser}},
  \bibinfo {author} {\bibfnamefont {J.~K.}\ \bibnamefont {Dewhurst}}, \bibinfo
  {author} {\bibfnamefont {P.}~\bibnamefont {Tengdin}}, \bibinfo {author}
  {\bibfnamefont {S.}~\bibnamefont {Sakshath}}, \bibinfo {author}
  {\bibfnamefont {H.~T.}\ \bibnamefont {Nembach}}, \bibinfo {author}
  {\bibfnamefont {S.~T.}\ \bibnamefont {Weber}}, \bibinfo {author}
  {\bibfnamefont {J.~M.}\ \bibnamefont {Shaw}}, \bibinfo {author}
  {\bibfnamefont {T.~J.}\ \bibnamefont {Silva}}, \bibinfo {author}
  {\bibfnamefont {H.~C.}\ \bibnamefont {Kapteyn}}, \bibinfo {author}
  {\bibfnamefont {M.}~\bibnamefont {Cinchetti}}, \bibinfo {author}
  {\bibfnamefont {B.}~\bibnamefont {Rethfeld}}, \bibinfo {author}
  {\bibfnamefont {M.~M.}\ \bibnamefont {Murnane}}, \bibinfo {author}
  {\bibfnamefont {D.}~\bibnamefont {Steil}}, \bibinfo {author} {\bibfnamefont
  {B.}~\bibnamefont {Stadtmüller}}, \bibinfo {author} {\bibfnamefont
  {S.}~\bibnamefont {Sharma}}, \bibinfo {author} {\bibfnamefont
  {M.}~\bibnamefont {Aeschlimann}},\ and\ \bibinfo {author} {\bibfnamefont
  {S.}~\bibnamefont {Mathias}},\ }\bibfield  {title} {\bibinfo {title}
  {Ultrafast optically induced spin transfer in ferromagnetic alloys},\ }\href
  {https://doi.org/10.1126/sciadv.aay8717} {\bibfield  {journal} {\bibinfo
  {journal} {Science Advances}\ }\textbf {\bibinfo {volume} {6}},\ \bibinfo
  {pages} {eaay8717} (\bibinfo {year} {2020})}\BibitemShut {NoStop}%
\bibitem [{\citenamefont {M\"oller}\ \emph {et~al.}(2024)\citenamefont
  {M\"oller}, \citenamefont {Probst}, \citenamefont {Jansen}, \citenamefont
  {Schumacher}, \citenamefont {Brede}, \citenamefont {Dewhurst}, \citenamefont
  {Reutzel}, \citenamefont {Steil}, \citenamefont {Sharma},\ and\ \citenamefont
  {Mathias}}]{OISTR-Möller2023}%
  \BibitemOpen
  \bibfield  {author} {\bibinfo {author} {\bibfnamefont {C.}~\bibnamefont
  {M\"oller}}, \bibinfo {author} {\bibfnamefont {H.}~\bibnamefont {Probst}},
  \bibinfo {author} {\bibfnamefont {G.~S.~M.}\ \bibnamefont {Jansen}}, \bibinfo
  {author} {\bibfnamefont {M.}~\bibnamefont {Schumacher}}, \bibinfo {author}
  {\bibfnamefont {M.}~\bibnamefont {Brede}}, \bibinfo {author} {\bibfnamefont
  {J.~K.}\ \bibnamefont {Dewhurst}}, \bibinfo {author} {\bibfnamefont
  {M.}~\bibnamefont {Reutzel}}, \bibinfo {author} {\bibfnamefont
  {D.}~\bibnamefont {Steil}}, \bibinfo {author} {\bibfnamefont
  {S.}~\bibnamefont {Sharma}},\ and\ \bibinfo {author} {\bibfnamefont
  {S.}~\bibnamefont {Mathias}},\ }\href {https://doi.org/s42005-024-01555-3}
  {\bibinfo {title} {{Verification of ultrafast spin transfer effects in FeNi
  alloys}}} (\bibinfo {year} {2024})\BibitemShut {NoStop}%
\bibitem [{\citenamefont {Steil}\ \emph {et~al.}(2020)\citenamefont {Steil},
  \citenamefont {Walowski}, \citenamefont {Gerhard}, \citenamefont {Kiessling},
  \citenamefont {Ebke}, \citenamefont {Thomas}, \citenamefont {Kubota},
  \citenamefont {Oogane}, \citenamefont {Ando}, \citenamefont {Otto},
  \citenamefont {Mann}, \citenamefont {Hofherr}, \citenamefont {Elliott},
  \citenamefont {Dewhurst}, \citenamefont {Reiss}, \citenamefont {Molenkamp},
  \citenamefont {Aeschlimann}, \citenamefont {Cinchetti}, \citenamefont
  {M\"unzenberg}, \citenamefont {Sharma},\ and\ \citenamefont
  {Mathias}}]{OISTR-Steil2020}%
  \BibitemOpen
  \bibfield  {author} {\bibinfo {author} {\bibfnamefont {D.}~\bibnamefont
  {Steil}}, \bibinfo {author} {\bibfnamefont {J.}~\bibnamefont {Walowski}},
  \bibinfo {author} {\bibfnamefont {F.}~\bibnamefont {Gerhard}}, \bibinfo
  {author} {\bibfnamefont {T.}~\bibnamefont {Kiessling}}, \bibinfo {author}
  {\bibfnamefont {D.}~\bibnamefont {Ebke}}, \bibinfo {author} {\bibfnamefont
  {A.}~\bibnamefont {Thomas}}, \bibinfo {author} {\bibfnamefont
  {T.}~\bibnamefont {Kubota}}, \bibinfo {author} {\bibfnamefont
  {M.}~\bibnamefont {Oogane}}, \bibinfo {author} {\bibfnamefont
  {Y.}~\bibnamefont {Ando}}, \bibinfo {author} {\bibfnamefont {J.}~\bibnamefont
  {Otto}}, \bibinfo {author} {\bibfnamefont {A.}~\bibnamefont {Mann}}, \bibinfo
  {author} {\bibfnamefont {M.}~\bibnamefont {Hofherr}}, \bibinfo {author}
  {\bibfnamefont {P.}~\bibnamefont {Elliott}}, \bibinfo {author} {\bibfnamefont
  {J.~K.}\ \bibnamefont {Dewhurst}}, \bibinfo {author} {\bibfnamefont
  {G.}~\bibnamefont {Reiss}}, \bibinfo {author} {\bibfnamefont
  {L.}~\bibnamefont {Molenkamp}}, \bibinfo {author} {\bibfnamefont
  {M.}~\bibnamefont {Aeschlimann}}, \bibinfo {author} {\bibfnamefont
  {M.}~\bibnamefont {Cinchetti}}, \bibinfo {author} {\bibfnamefont
  {M.}~\bibnamefont {M\"unzenberg}}, \bibinfo {author} {\bibfnamefont
  {S.}~\bibnamefont {Sharma}},\ and\ \bibinfo {author} {\bibfnamefont
  {S.}~\bibnamefont {Mathias}},\ }\bibfield  {title} {\bibinfo {title}
  {Efficiency of ultrafast optically induced spin transfer in heusler
  compounds},\ }\href {https://doi.org/10.1103/PhysRevResearch.2.023199}
  {\bibfield  {journal} {\bibinfo  {journal} {Phys. Rev. Res.}\ }\textbf
  {\bibinfo {volume} {2}},\ \bibinfo {pages} {023199} (\bibinfo {year}
  {2020})}\BibitemShut {NoStop}%
\bibitem [{\citenamefont {Tengdin}\ \emph {et~al.}(2020)\citenamefont
  {Tengdin}, \citenamefont {Gentry}, \citenamefont {Blonsky}, \citenamefont
  {Zusin}, \citenamefont {Gerrity}, \citenamefont {Hellbrück}, \citenamefont
  {Hofherr}, \citenamefont {Shaw}, \citenamefont {Kvashnin}, \citenamefont
  {Delczeg-Czirjak}, \citenamefont {Arora}, \citenamefont {Nembach},
  \citenamefont {Silva}, \citenamefont {Mathias}, \citenamefont {Aeschlimann},
  \citenamefont {Kapteyn}, \citenamefont {Thonig}, \citenamefont {Koumpouras},
  \citenamefont {Eriksson},\ and\ \citenamefont {Murnane}}]{OISTR-Tengdin2020}%
  \BibitemOpen
  \bibfield  {author} {\bibinfo {author} {\bibfnamefont {P.}~\bibnamefont
  {Tengdin}}, \bibinfo {author} {\bibfnamefont {C.}~\bibnamefont {Gentry}},
  \bibinfo {author} {\bibfnamefont {A.}~\bibnamefont {Blonsky}}, \bibinfo
  {author} {\bibfnamefont {D.}~\bibnamefont {Zusin}}, \bibinfo {author}
  {\bibfnamefont {M.}~\bibnamefont {Gerrity}}, \bibinfo {author} {\bibfnamefont
  {L.}~\bibnamefont {Hellbrück}}, \bibinfo {author} {\bibfnamefont
  {M.}~\bibnamefont {Hofherr}}, \bibinfo {author} {\bibfnamefont
  {J.}~\bibnamefont {Shaw}}, \bibinfo {author} {\bibfnamefont {Y.}~\bibnamefont
  {Kvashnin}}, \bibinfo {author} {\bibfnamefont {E.~K.}\ \bibnamefont
  {Delczeg-Czirjak}}, \bibinfo {author} {\bibfnamefont {M.}~\bibnamefont
  {Arora}}, \bibinfo {author} {\bibfnamefont {H.}~\bibnamefont {Nembach}},
  \bibinfo {author} {\bibfnamefont {T.~J.}\ \bibnamefont {Silva}}, \bibinfo
  {author} {\bibfnamefont {S.}~\bibnamefont {Mathias}}, \bibinfo {author}
  {\bibfnamefont {M.}~\bibnamefont {Aeschlimann}}, \bibinfo {author}
  {\bibfnamefont {H.~C.}\ \bibnamefont {Kapteyn}}, \bibinfo {author}
  {\bibfnamefont {D.}~\bibnamefont {Thonig}}, \bibinfo {author} {\bibfnamefont
  {K.}~\bibnamefont {Koumpouras}}, \bibinfo {author} {\bibfnamefont
  {O.}~\bibnamefont {Eriksson}},\ and\ \bibinfo {author} {\bibfnamefont
  {M.~M.}\ \bibnamefont {Murnane}},\ }\bibfield  {title} {\bibinfo {title}
  {Direct light–induced spin transfer between different elements in a
  spintronic heusler material via femtosecond laser excitation},\ }\href
  {https://doi.org/10.1126/sciadv.aaz1100} {\bibfield  {journal} {\bibinfo
  {journal} {Science Advances}\ }\textbf {\bibinfo {volume} {6}},\ \bibinfo
  {pages} {eaaz1100} (\bibinfo {year} {2020})}\BibitemShut {NoStop}%
\bibitem [{\citenamefont {Ryan}\ \emph {et~al.}(2023)\citenamefont {Ryan},
  \citenamefont {Johnsen}, \citenamefont {Elhanoty}, \citenamefont {Grafov},
  \citenamefont {Li}, \citenamefont {Delin}, \citenamefont {Markou},
  \citenamefont {Lesne}, \citenamefont {Felser}, \citenamefont {Eriksson},
  \citenamefont {Kapteyn}, \citenamefont {Grånäs},\ and\ \citenamefont
  {Murnane}}]{OISTR-Ryan2023}%
  \BibitemOpen
  \bibfield  {author} {\bibinfo {author} {\bibfnamefont {S.~A.}\ \bibnamefont
  {Ryan}}, \bibinfo {author} {\bibfnamefont {P.~C.}\ \bibnamefont {Johnsen}},
  \bibinfo {author} {\bibfnamefont {M.~F.}\ \bibnamefont {Elhanoty}}, \bibinfo
  {author} {\bibfnamefont {A.}~\bibnamefont {Grafov}}, \bibinfo {author}
  {\bibfnamefont {N.}~\bibnamefont {Li}}, \bibinfo {author} {\bibfnamefont
  {A.}~\bibnamefont {Delin}}, \bibinfo {author} {\bibfnamefont
  {A.}~\bibnamefont {Markou}}, \bibinfo {author} {\bibfnamefont
  {E.}~\bibnamefont {Lesne}}, \bibinfo {author} {\bibfnamefont
  {C.}~\bibnamefont {Felser}}, \bibinfo {author} {\bibfnamefont
  {O.}~\bibnamefont {Eriksson}}, \bibinfo {author} {\bibfnamefont {H.~C.}\
  \bibnamefont {Kapteyn}}, \bibinfo {author} {\bibfnamefont {O.}~\bibnamefont
  {Grånäs}},\ and\ \bibinfo {author} {\bibfnamefont {M.~M.}\ \bibnamefont
  {Murnane}},\ }\bibfield  {title} {\bibinfo {title} {{Optically controlling
  the competition between spin flips and intersite spin transfer in a Heusler
  half-metal on sub–100-fs time scales}},\ }\href
  {https://doi.org/10.1126/sciadv.adi1428} {\bibfield  {journal} {\bibinfo
  {journal} {Science Advances}\ }\textbf {\bibinfo {volume} {9}},\ \bibinfo
  {pages} {eadi1428} (\bibinfo {year} {2023})}\BibitemShut {NoStop}%
\bibitem [{\citenamefont {Polesya}\ \emph {et~al.}(2016)\citenamefont
  {Polesya}, \citenamefont {Mankovsky}, \citenamefont {K\"odderitzsch},
  \citenamefont {Min\'ar},\ and\ \citenamefont {Ebert}}]{Polesya2016}%
  \BibitemOpen
  \bibfield  {author} {\bibinfo {author} {\bibfnamefont {S.}~\bibnamefont
  {Polesya}}, \bibinfo {author} {\bibfnamefont {S.}~\bibnamefont {Mankovsky}},
  \bibinfo {author} {\bibfnamefont {D.}~\bibnamefont {K\"odderitzsch}},
  \bibinfo {author} {\bibfnamefont {J.}~\bibnamefont {Min\'ar}},\ and\ \bibinfo
  {author} {\bibfnamefont {H.}~\bibnamefont {Ebert}},\ }\bibfield  {title}
  {\bibinfo {title} {{Finite-temperature magnetism of FeRh compounds}},\ }\href
  {https://doi.org/10.1103/PhysRevB.93.024423} {\bibfield  {journal} {\bibinfo
  {journal} {Phys. Rev. B}\ }\textbf {\bibinfo {volume} {93}},\ \bibinfo
  {pages} {024423} (\bibinfo {year} {2016})}\BibitemShut {NoStop}%
\bibitem [{elk()}]{elk}%
  \BibitemOpen
  \href@noop {} {\bibinfo {title} {{The Elk Code}}},\ \bibinfo {howpublished}
  {\url{http://elk.sourceforge.net/}}\BibitemShut {NoStop}%
\bibitem [{\citenamefont {K\"ubler}\ \emph {et~al.}(1988)\citenamefont
  {K\"ubler}, \citenamefont {Hock}, \citenamefont {Sticht},\ and\ \citenamefont
  {Williams}}]{KueblerNonColl1988}%
  \BibitemOpen
  \bibfield  {author} {\bibinfo {author} {\bibfnamefont {J.}~\bibnamefont
  {K\"ubler}}, \bibinfo {author} {\bibfnamefont {K.~H.}\ \bibnamefont {Hock}},
  \bibinfo {author} {\bibfnamefont {J.}~\bibnamefont {Sticht}},\ and\ \bibinfo
  {author} {\bibfnamefont {A.~R.}\ \bibnamefont {Williams}},\ }\bibfield
  {title} {\bibinfo {title} {Density functional theory of non-collinear
  magnetism},\ }\href {https://doi.org/10.1088/0305-4608/18/3/018} {\bibfield
  {journal} {\bibinfo  {journal} {Journal of Physics F: Metal Physics}\
  }\textbf {\bibinfo {volume} {18}},\ \bibinfo {pages} {469} (\bibinfo {year}
  {1988})}\BibitemShut {NoStop}%
\bibitem [{\citenamefont {Perdew}\ \emph {et~al.}(1996)\citenamefont {Perdew},
  \citenamefont {Burke},\ and\ \citenamefont {Ernzerhof}}]{PBE96}%
  \BibitemOpen
  \bibfield  {author} {\bibinfo {author} {\bibfnamefont {J.~P.}\ \bibnamefont
  {Perdew}}, \bibinfo {author} {\bibfnamefont {K.}~\bibnamefont {Burke}},\ and\
  \bibinfo {author} {\bibfnamefont {M.}~\bibnamefont {Ernzerhof}},\ }\bibfield
  {title} {\bibinfo {title} {Generalized gradient approximation made simple},\
  }\href {https://doi.org/10.1103/PhysRevLett.77.3865} {\bibfield  {journal}
  {\bibinfo  {journal} {Phys. Rev. Lett.}\ }\textbf {\bibinfo {volume} {77}},\
  \bibinfo {pages} {3865} (\bibinfo {year} {1996})}\BibitemShut {NoStop}%
\bibitem [{\citenamefont {Krieger}\ \emph {et~al.}(2015)\citenamefont
  {Krieger}, \citenamefont {Dewhurst}, \citenamefont {Elliott}, \citenamefont
  {Sharma},\ and\ \citenamefont {Gross}}]{Krieger-ELK2015}%
  \BibitemOpen
  \bibfield  {author} {\bibinfo {author} {\bibfnamefont {K.}~\bibnamefont
  {Krieger}}, \bibinfo {author} {\bibfnamefont {J.~K.}\ \bibnamefont
  {Dewhurst}}, \bibinfo {author} {\bibfnamefont {P.}~\bibnamefont {Elliott}},
  \bibinfo {author} {\bibfnamefont {S.}~\bibnamefont {Sharma}},\ and\ \bibinfo
  {author} {\bibfnamefont {E.~K.~U.}\ \bibnamefont {Gross}},\ }\bibfield
  {title} {\bibinfo {title} {{Laser-Induced Demagnetization at Ultrashort Time
  Scales: Predictions of TDDFT}},\ }\href
  {https://doi.org/10.1021/acs.jctc.5b00621} {\bibfield  {journal} {\bibinfo
  {journal} {Journal of Chemical Theory and Computation}\ }\textbf {\bibinfo
  {volume} {11}},\ \bibinfo {pages} {4870} (\bibinfo {year}
  {2015})}\BibitemShut {NoStop}%
\bibitem [{\citenamefont {Sandratskii}\ and\ \citenamefont
  {Mavropoulos}(2011)}]{SandratskiiMavropoulos2011}%
  \BibitemOpen
  \bibfield  {author} {\bibinfo {author} {\bibfnamefont {L.~M.}\ \bibnamefont
  {Sandratskii}}\ and\ \bibinfo {author} {\bibfnamefont {P.}~\bibnamefont
  {Mavropoulos}},\ }\bibfield  {title} {\bibinfo {title} {{Magnetic excitations
  and femtomagnetism of $\rm FeRh$: A first-principles study}},\ }\href
  {https://doi.org/10.1103/PhysRevB.83.174408} {\bibfield  {journal} {\bibinfo
  {journal} {Phys. Rev. B}\ }\textbf {\bibinfo {volume} {83}},\ \bibinfo
  {pages} {174408} (\bibinfo {year} {2011})}\BibitemShut {NoStop}%
\bibitem [{\citenamefont {Murnaghan}(1944)}]{Murnaghan1944}%
  \BibitemOpen
  \bibfield  {author} {\bibinfo {author} {\bibfnamefont {F.~D.}\ \bibnamefont
  {Murnaghan}},\ }\bibfield  {title} {\bibinfo {title} {The compressibility of
  media under extreme pressures},\ }\href
  {https://doi.org/10.1073/pnas.30.9.244} {\bibfield  {journal} {\bibinfo
  {journal} {Proceedings of the National Academy of Sciences}\ }\textbf
  {\bibinfo {volume} {30}},\ \bibinfo {pages} {244} (\bibinfo {year}
  {1944})}\BibitemShut {NoStop}%
\bibitem [{\citenamefont {Mattern}\ \emph
  {et~al.}(2024{\natexlab{a}})\citenamefont {Mattern}, \citenamefont {Jarecki},
  \citenamefont {Arregi}, \citenamefont {Uhlíř}, \citenamefont {Rössle},\
  and\ \citenamefont {Bargheer}}]{Mattern2024-2}%
  \BibitemOpen
  \bibfield  {author} {\bibinfo {author} {\bibfnamefont {M.}~\bibnamefont
  {Mattern}}, \bibinfo {author} {\bibfnamefont {J.}~\bibnamefont {Jarecki}},
  \bibinfo {author} {\bibfnamefont {J.~A.}\ \bibnamefont {Arregi}}, \bibinfo
  {author} {\bibfnamefont {V.}~\bibnamefont {Uhlíř}}, \bibinfo {author}
  {\bibfnamefont {M.}~\bibnamefont {Rössle}},\ and\ \bibinfo {author}
  {\bibfnamefont {M.}~\bibnamefont {Bargheer}},\ }\bibfield  {title} {\bibinfo
  {title} {{Speed limits of the laser-induced phase transition in FeRh}},\
  }\href {https://doi.org/10.1063/5.0206095} {\bibfield  {journal} {\bibinfo
  {journal} {APL Materials}\ }\textbf {\bibinfo {volume} {12}},\ \bibinfo
  {pages} {051124} (\bibinfo {year} {2024}{\natexlab{a}})}\BibitemShut
  {NoStop}%
\bibitem [{\citenamefont {Mattern}\ \emph
  {et~al.}(2024{\natexlab{b}})\citenamefont {Mattern}, \citenamefont {Pudell},
  \citenamefont {Arregi}, \citenamefont {Zlámal}, \citenamefont {Kalousek},
  \citenamefont {Uhlíř}, \citenamefont {Rössle},\ and\ \citenamefont
  {Bargheer}}]{Mattern2024-3}%
  \BibitemOpen
  \bibfield  {author} {\bibinfo {author} {\bibfnamefont {M.}~\bibnamefont
  {Mattern}}, \bibinfo {author} {\bibfnamefont {J.-E.}\ \bibnamefont {Pudell}},
  \bibinfo {author} {\bibfnamefont {J.~A.}\ \bibnamefont {Arregi}}, \bibinfo
  {author} {\bibfnamefont {J.}~\bibnamefont {Zlámal}}, \bibinfo {author}
  {\bibfnamefont {R.}~\bibnamefont {Kalousek}}, \bibinfo {author}
  {\bibfnamefont {V.}~\bibnamefont {Uhlíř}}, \bibinfo {author} {\bibfnamefont
  {M.}~\bibnamefont {Rössle}},\ and\ \bibinfo {author} {\bibfnamefont
  {M.}~\bibnamefont {Bargheer}},\ }\bibfield  {title} {\bibinfo {title}
  {{Accelerating the Laser-Induced Phase Transition in Nanostructured FeRh via
  Plasmonic Absorption}},\ }\href
  {https://doi.org/https://doi.org/10.1002/adfm.202313014} {\bibfield
  {journal} {\bibinfo  {journal} {Advanced Functional Materials}\ }\textbf
  {\bibinfo {volume} {34}},\ \bibinfo {pages} {2313014} (\bibinfo {year}
  {2024}{\natexlab{b}})}\BibitemShut {NoStop}%
\bibitem [{\citenamefont {Mattern}\ \emph
  {et~al.}(2024{\natexlab{c}})\citenamefont {Mattern}, \citenamefont {Rössle},
  \citenamefont {Arregi}, \citenamefont {Uhlíř},\ and\ \citenamefont
  {Bargheer}}]{Mattern2024-1}%
  \BibitemOpen
  \bibfield  {author} {\bibinfo {author} {\bibfnamefont {M.}~\bibnamefont
  {Mattern}}, \bibinfo {author} {\bibfnamefont {S.~P. Z.~M.}\ \bibnamefont
  {Rössle}}, \bibinfo {author} {\bibfnamefont {J.~A.}\ \bibnamefont {Arregi}},
  \bibinfo {author} {\bibfnamefont {V.}~\bibnamefont {Uhlíř}},\ and\ \bibinfo
  {author} {\bibfnamefont {M.}~\bibnamefont {Bargheer}},\ }\href
  {https://doi.org/10.1038/s42005-025-02066-5} {\bibinfo {title} {{Non-thermal
  electrons open the non-equilibrium pathway of the phase transition in FeRh}}}
  (\bibinfo {year} {2024}{\natexlab{c}})\BibitemShut {NoStop}%
\bibitem [{\citenamefont {Hamara}\ \emph {et~al.}(2024)\citenamefont {Hamara},
  \citenamefont {Strungaru}, \citenamefont {Massey}, \citenamefont {Remy},
  \citenamefont {Chen}, \citenamefont {Nava~Antonio}, \citenamefont
  {Alves~Santos}, \citenamefont {Hehn}, \citenamefont {Evans}, \citenamefont
  {Chantrell}, \citenamefont {Mangin}, \citenamefont {Ducati}, \citenamefont
  {Marrows}, \citenamefont {Barker},\ and\ \citenamefont
  {Ciccarelli}}]{Hamara2024}%
  \BibitemOpen
  \bibfield  {author} {\bibinfo {author} {\bibfnamefont {D.}~\bibnamefont
  {Hamara}}, \bibinfo {author} {\bibfnamefont {M.}~\bibnamefont {Strungaru}},
  \bibinfo {author} {\bibfnamefont {J.~R.}\ \bibnamefont {Massey}}, \bibinfo
  {author} {\bibfnamefont {Q.}~\bibnamefont {Remy}}, \bibinfo {author}
  {\bibfnamefont {X.}~\bibnamefont {Chen}}, \bibinfo {author} {\bibfnamefont
  {G.}~\bibnamefont {Nava~Antonio}}, \bibinfo {author} {\bibfnamefont
  {O.}~\bibnamefont {Alves~Santos}}, \bibinfo {author} {\bibfnamefont
  {M.}~\bibnamefont {Hehn}}, \bibinfo {author} {\bibfnamefont {R.~F.~L.}\
  \bibnamefont {Evans}}, \bibinfo {author} {\bibfnamefont {R.~W.}\ \bibnamefont
  {Chantrell}}, \bibinfo {author} {\bibfnamefont {S.}~\bibnamefont {Mangin}},
  \bibinfo {author} {\bibfnamefont {C.}~\bibnamefont {Ducati}}, \bibinfo
  {author} {\bibfnamefont {C.~H.}\ \bibnamefont {Marrows}}, \bibinfo {author}
  {\bibfnamefont {J.}~\bibnamefont {Barker}},\ and\ \bibinfo {author}
  {\bibfnamefont {C.}~\bibnamefont {Ciccarelli}},\ }\bibfield  {title}
  {\bibinfo {title} {{Ultra-high spin emission from antiferromagnetic FeRh}},\
  }\href {https://doi.org/10.1038/s41467-024-48795-z} {\bibfield  {journal}
  {\bibinfo  {journal} {Nature Communications}\ }\textbf {\bibinfo {volume}
  {15}},\ \bibinfo {pages} {4958} (\bibinfo {year} {2024})}\BibitemShut
  {NoStop}%
\bibitem [{\citenamefont {Kim}\ \emph {et~al.}(2026)\citenamefont {Kim},
  \citenamefont {Song}, \citenamefont {Choi}, \citenamefont {Kim},
  \citenamefont {Kim}, \citenamefont {Shin}, \citenamefont {Kang},
  \citenamefont {Park},\ and\ \citenamefont {Lee}}]{Kim2026}%
  \BibitemOpen
  \bibfield  {author} {\bibinfo {author} {\bibfnamefont {H.~S.}\ \bibnamefont
  {Kim}}, \bibinfo {author} {\bibfnamefont {S.}~\bibnamefont {Song}}, \bibinfo
  {author} {\bibfnamefont {I.~H.}\ \bibnamefont {Choi}}, \bibinfo {author}
  {\bibfnamefont {M.~S.}\ \bibnamefont {Kim}}, \bibinfo {author} {\bibfnamefont
  {H.}~\bibnamefont {Kim}}, \bibinfo {author} {\bibfnamefont {H.~J.}\
  \bibnamefont {Shin}}, \bibinfo {author} {\bibfnamefont {C.}~\bibnamefont
  {Kang}}, \bibinfo {author} {\bibfnamefont {S.}~\bibnamefont {Park}},\ and\
  \bibinfo {author} {\bibfnamefont {J.~S.}\ \bibnamefont {Lee}},\ }\bibfield
  {title} {\bibinfo {title} {{Multiple Ultrafast Pathways of Photo-Induced
  Magnetic Phase Transition in FeRh Thin Films}},\ }\href
  {https://doi.org/10.1002/smll.75771} {\bibfield  {journal} {\bibinfo
  {journal} {Small}\ }\textbf {\bibinfo {volume} {22}},\ \bibinfo {pages}
  {e75771} (\bibinfo {year} {2026})}\BibitemShut {NoStop}%
\bibitem [{\citenamefont {Willems}\ \emph {et~al.}(2020)\citenamefont
  {Willems}, \citenamefont {von Korff~Schmising}, \citenamefont {Str{\"u}ber},
  \citenamefont {Schick}, \citenamefont {Engel}, \citenamefont {Dewhurst},
  \citenamefont {Elliott}, \citenamefont {Sharma},\ and\ \citenamefont
  {Eisebitt}}]{OISTR-Willems2020}%
  \BibitemOpen
  \bibfield  {author} {\bibinfo {author} {\bibfnamefont {F.}~\bibnamefont
  {Willems}}, \bibinfo {author} {\bibfnamefont {C.}~\bibnamefont {von
  Korff~Schmising}}, \bibinfo {author} {\bibfnamefont {C.}~\bibnamefont
  {Str{\"u}ber}}, \bibinfo {author} {\bibfnamefont {D.}~\bibnamefont {Schick}},
  \bibinfo {author} {\bibfnamefont {D.~W.}\ \bibnamefont {Engel}}, \bibinfo
  {author} {\bibfnamefont {J.~K.}\ \bibnamefont {Dewhurst}}, \bibinfo {author}
  {\bibfnamefont {P.}~\bibnamefont {Elliott}}, \bibinfo {author} {\bibfnamefont
  {S.}~\bibnamefont {Sharma}},\ and\ \bibinfo {author} {\bibfnamefont
  {S.}~\bibnamefont {Eisebitt}},\ }\bibfield  {title} {\bibinfo {title}
  {Optical inter-site spin transfer probed by energy and spin-resolved
  transient absorption spectroscopy},\ }\href
  {https://doi.org/10.1038/s41467-020-14691-5} {\bibfield  {journal} {\bibinfo
  {journal} {Nature Communications}\ }\textbf {\bibinfo {volume} {11}},\
  \bibinfo {pages} {871} (\bibinfo {year} {2020})}\BibitemShut {NoStop}%
\bibitem [{\citenamefont {Pecheux}\ \emph {et~al.}(2025)\citenamefont
  {Pecheux}, \citenamefont {Salvatore}, \citenamefont {Thevenard},
  \citenamefont {Arregi}, \citenamefont {Uhlíř}, \citenamefont {Almanza},
  \citenamefont {Fournier}, \citenamefont {Gourdon},\ and\ \citenamefont
  {LoBue}}]{Pecheux2025}%
  \BibitemOpen
  \bibfield  {author} {\bibinfo {author} {\bibfnamefont {A.}~\bibnamefont
  {Pecheux}}, \bibinfo {author} {\bibfnamefont {R.}~\bibnamefont {Salvatore}},
  \bibinfo {author} {\bibfnamefont {L.}~\bibnamefont {Thevenard}}, \bibinfo
  {author} {\bibfnamefont {J.~A.}\ \bibnamefont {Arregi}}, \bibinfo {author}
  {\bibfnamefont {V.}~\bibnamefont {Uhlíř}}, \bibinfo {author} {\bibfnamefont
  {M.}~\bibnamefont {Almanza}}, \bibinfo {author} {\bibfnamefont
  {D.}~\bibnamefont {Fournier}}, \bibinfo {author} {\bibfnamefont
  {C.}~\bibnamefont {Gourdon}},\ and\ \bibinfo {author} {\bibfnamefont
  {M.}~\bibnamefont {LoBue}},\ }\bibfield  {title} {\bibinfo {title} {Near
  complete laser-induced modulation of the ferromagnetic-antiferromagnetic
  phase fraction in ferh films},\ }\href {https://doi.org/10.1103/fytj-vy5c}
  {\bibfield  {journal} {\bibinfo  {journal} {Physical Review B}\ }\textbf
  {\bibinfo {volume} {112}},\ \bibinfo {pages} {1 } (\bibinfo {year} {2025})},\
  \bibinfo {note} {cited by: 1; All Open Access; Green Open Access}\BibitemShut
  {NoStop}%
\end{thebibliography}
\end{document}